\documentclass[aps,prb,reprint,superscriptaddress,longbibliography]{revtex4-2}
\usepackage[T1]{fontenc}
\usepackage{lmodern}
\usepackage{hyperref}
\usepackage{latexsym,amsmath,amssymb,slashed}
\usepackage{graphicx,color,pstricks}
\usepackage{epsfig,epsf,bm}
\hypersetup{colorlinks=true,linkcolor=blue,citecolor=blue,urlcolor=blue}
\begin{document}

\title{Nonlinear Competition between Ferromagnetic and Altermagnetic orders in Itinerant Multiorbital Systems}
\author{Yu-Li Lee}
\email{yllee@cc.ncue.edu.tw}
\affiliation{Department of Physics, National Changhua University of Education, Changhua, Taiwan}
\author{Yu-Wen Lee}
\email{ywlee@thu.edu.tw}
\affiliation{Department of Applied Physics, Tunghai University, Taichung, Taiwan}
\date{\today}

\begin{abstract}
 We investigate the nonlinear competition between uniform ferromagnetic and orbital-staggered altermagnetic 
 orders using a multicomponent Ginzburg–Landau theory developed through the quartic order. We show that the 
 mixed quartic couplings govern whether the two orders exclude one another or form stable coexistence 
 phases, thereby determining the occurrence of bicritical and tetracritical phase-diagram structures. The 
 vector character of the magnetic order parameters further permits distinct coexistence phases, which can be 
 either a noncollinear magnet or collinear, uncompensated magnetic configurations with ferromagnetic or 
 ferrimagnetic characteristics. We further examine how weak spin–orbit coupling and crystalline symmetry 
 modify the magnetic competition, including the splitting of noncollinear magnets and the symmetry-allowed 
 mixing of ferromagnetic and altermagnetic fluctuations. Our results demonstrate that the quadratic response 
 criteria alone, including those based on quantum geometric susceptibility diagnostics, are insufficient to 
 establish the thermodynamically stable magnetic phases in competing-order systems. They highlight the 
 essential role of nonlinear couplings in determining the magnetic structures and phase transitions of 
 itinerant multiorbital materials.
\end{abstract}

\maketitle

\section{Introduction}
\label{sec:introduction}

Altermagnetism has recently emerged as a distinct class of collinear magnetic orders which combines the 
characteristic features of conventional ferromagnets and antiferromagnets\cite{Smejkal,SmejkalII,Krempasky,Jungwirth,Song}. 
Although altermagnets exhibit compensated magnetic moments and vanishing net magnetization, their electronic 
bands display momentum-dependent spin splitting even in the absence of spin-orbit coupling (SOC). This unusual 
phenomenon originates from the interplay between magnetic ordering and crystalline symmetries\cite{Liu,Xiao,Chen,Jiang}, 
and has stimulated extensive investigations of unconventional spin dynamics\cite{mag1,mag2}, anomalous 
thermal and electronic responses\cite{thermal,Hall}, unconventional and topological superconductivity\cite{SC1,SC2}, 
and spintronic applications\cite{spin1,spin2}. In addition to identifying candidate materials and characterizing 
the properties of established altermagnetic (AM) phases, an important fundamental question concerns the 
microscopic origin of altermagnetism in correlated itinerant electron systems. In particular, understanding how 
the AM order emerges from electron-electron interactions, and how it competes or coexists with conventional 
magnetic orders, has become an important problem in the theory of itinerant magnetism.

An important development along this direction was reported by Lu \emph{et al.}\cite{Lu}, who investigated the 
competition between Stoner ferromagnetism and intrinsic altermagnetism in a two-orbital Hubbard model. Using 
the random-phase approximation (RPA), they demonstrated that an AM instability can dominate over the 
conventional ferromagnetic (FM) instability even when the magnetic susceptibility exhibits its strongest 
enhancement at zero ordering wavevector, thereby challenging the conventional identification of a uniform 
magnetic instability with Stoner ferromagnetism. Their calculations showed that orbital-resolved magnetic 
fluctuations, enhanced by interorbital hopping near van Hove singularities, can favor altermagnetism, whereas 
increasing Hund's coupling promotes FM ordering. A change in the leading magnetic instability between AM 
and FM was consequently identified, together with distinct spin-transport signatures associated with the 
competing orders. These results established altermagnetism as an intrinsic competitor to itinerant 
ferromagnetism. However, the RPA analysis primarily identifies the leading instability of the paramagnetic (PM) 
state and does not, by itself, determine the complete thermodynamic phase diagram once competing magnetic 
orders develop.

Meanwhile, quantum geometry has attracted increasing attention as an essential ingredient in the electronic 
properties of multiband systems, since the momentum dependence of Bloch wavefunctions can influence physical 
responses beyond what is encoded in the energy dispersion alone\cite{Resta,Xiao2,Torma}. In particular, the 
quantum metric has been argued to provide useful criteria for enhancing FM and AM fluctuations in correlated 
electron systems\cite{Kitamura,Heinsdorf}. These developments suggest a connection between the quantum geometry 
of noninteracting Bloch states and interaction-driven magnetic instabilities. Recently, Yang\cite{Yang} 
critically reexamined the general validity of such quantum-geometric criteria by formulating the magnetic 
instability problem in a multichannel representation. Within the Hartree-Fock and RPA frameworks, it was 
demonstrated that the leading instability is determined by the combined effects of the bare susceptibility 
matrix and the spin-channel interaction matrix, rather than by the quantum-geometric properties of an isolated 
susceptibility component. A single-channel criterion is therefore justified only when the relevant magnetic 
channels are decoupled. Nevertheless, even a complete matrix-based susceptibility analysis remains equivalent 
to determining the quadratic coefficients of a Ginzburg--Landau (GL) free-energy function. Consequently, while 
it correctly characterizes continuous instabilities of the PM phase within the approximation employed, it does 
not generally determine the relative thermodynamic stability of competing ordered phases or reveal all possible 
secondary transitions within the magnetically ordered regime.

Motivated by these considerations, in the present work, we investigate the competition between itinerant 
ferromagnetism and altermagnetism beyond the quadratic-instability analysis by constructing and analyzing a 
multicomponent GL function through quartic order. We consider two-orbital models both in the absence and in 
the presence of SOC, explicitly retaining the nonlinear couplings between the FM and AM vector order parameters. 
We find that the mixed quartic interactions play a decisive role in determining the equilibrium magnetic 
phases and their phase boundaries, which cannot generally be inferred from the leading RPA instability alone. 
Depending on the strength and sign of the mixed quartic couplings, the system can exhibit either a direct 
first-order transition between FM and AM states or intermediate coexistence phases associated with tetracritical 
phase-diagram structures. Remarkably, the vector nature of the order parameters permits qualitatively distinct 
magnetic configurations: coexisting FM and AM order parameters can produce noncollinear magnetic states with 
canted sublattice moments or collinear, uncompensated states with ferrimagnetic-like characteristics, even 
without SOC. We further investigate how weak SOC and crystalline symmetry modify these competing orders, 
including the possible splitting of coexistence phases and symmetry-allowed mixing between magnetic channels. 
These results demonstrate that the magnetic phase structure of itinerant multiorbital systems is substantially 
richer than that suggested by quadratic response alone. More broadly, our study establishes the importance of 
nonlinear magnetic interactions in determining the actual ordered phases and demonstrates the limitations of 
susceptibility-based and quantum-geometric instability criteria as predictors of the complete thermodynamic 
phase diagram.

The rest of this work is organized as follows: We introduce the lattice model and perform its mean-field 
analysis in Sec. \ref{mo}. The GL analyses for zero and weak SOC are presented in Secs. \ref{GL0soc} and 
\ref{GLnsoc}. The last section is devoted to a concluding discussion. Five appendices provide the mathematical 
details and more detailed information. 

\section{The model}
\label{mo}
\subsection{The Hamiltonian}

Let us start with the description of our model. In practice, the minimal (lattice) models to realize 
altermagnetism require two orbitals, in which each primitive unit cell (PUC) contains two magnetic atoms\cite{Roig}. 
We will use $\tau_0$ and $\bm{\tau}$ to denote the identity and vector Pauli matrices in the orbital space. 
Then, the Hamiltonian of the two-orbital model for altermagnetism is of the form
\begin{equation}
 H=\! \sum_{\bm{k}}c^{\dagger}_{\bm{k}}h_0(\bm{k})c_{\bm{k}}+H_S \ , \label{mih11}
\end{equation}
where $c_{\bm{k}}=[c_{\bm{k}A+},c_{\bm{k}A-},c_{\bm{k}B+},c_{\bm{k}B-}]^t$,
\begin{equation}
 h_0(\bm{k})=\epsilon_0(\bm{k})-\mu+t_x(\bm{k})\tau_x+t_z(\bm{k})\tau_z+\tau_y\bm{\lambda}_{\bm{k}}\cdot
 \bm{\sigma} \ , \label{mih14}
\end{equation}
and $H_S$ denotes the four-fermion interactions in the spin channel. Here $\bm{\sigma}$ is the vector Pauli 
matrix in the spin space, $\mu$ denotes the chemical potential, A, B are orbital labels, and $+$, $-$ 
correspond to spin-up and -down, respectively. The hermiticity of $h_0(\bm{k})$ requires that all $\bm{k}$-dependent 
coefficient functions are real. The $\bm{\lambda}_{\bm{k}}$ term denotes the SOC. When it is absent, $h_0(\bm{k})$ 
is required to display the spin-group symmetry. For the later construction of the GL function, we first briefly 
review the crystalline symmetry analysis in Ref. \onlinecite{Roig}.

Let $G$ be the space group of the crystal, $P$ be the associated point-group symmetry, and $S$ be the site 
symmetry of magnetic atoms. Since the AM states are typically inversion invariant, we will consider groups $P$ 
and $S$ to contain the space inversion symmetry $i$. For the minimal model containing only two orbitals, $G$ 
must contain Wyckoff positions of multiplicity $2$ that are inversion symmetric. In terms of $S$, $P$ has the 
coset decomposition $P=S+hS$, where $h\in P$ but $h\notin S$. The action of $h$ switches the two Wyckoff 
positions, i.e., $h|A\rangle=|B\rangle$ and $h|B\rangle=|A\rangle$, where $|A\rangle$ and $|B\rangle$ denote 
the two basis states in the orbital space. This coset decomposition classifies the elements of $P$ into two 
categories: switching or not switching the two Wyckoff positions.

It is clear that $h\sim\tau_x$ in the orbital space. Hence, the sublattice operators $\tau_0$ and $\tau_x$ are 
invariant under $P$. It follows that the coefficient functions $\epsilon_0(\bm{k})$ and $t_x(\bm{k})$ must be 
invariant under $P$. That is, $\epsilon_0(\bm{k}),t_x(\bm{k})\sim\Gamma_1$, where $\Gamma_1$ denotes the trivial 
irreducible representation (irrep) of $P$, which is usually $A_{1g}$. Moreover, all $\bm{k}$-dependent 
coefficient functions in $h_0(\bm{k})$ are even under the action of any element in $S$. In particular, they are 
even under $\bm{k}\rightarrow -\bm{k}$, since $i\in S$.

Let $\Gamma_N$ be the irrep of $P$ that has character $+1$ for all elements in $S$ and $-1$ for all elements in 
$hS$. Under $P$, $\tau_y,\tau_z\sim\Gamma_N$, since they anticommute with $\tau_x$. As a result, $t_z(\bm{k})$ 
and $\bm{\lambda}_{\bm{k}}$ must be chosen such that $t_z(\bm{k})\tau_z$ and $\tau_y\bm{\lambda}_{\bm{k}}\cdot\bm{\sigma}$ 
are both invariant under $P$. Since $\tau_z\sim\Gamma_N$ under $P$, we conclude that $t_z(\bm{k})\sim\Gamma_N$ 
under $P$.

We further require $h_0(\bm{k})$ to be time-reversal (T) invariant. In the present case, time reversal is 
implemented by the anti-unitary operator $\hat{\Theta}=i\tau_0\sigma_yK$, where $K$ implements the complex 
conjugation. It is clear that the T symmetry of $h_0(\bm{k})$ is automatically preserved because all the 
coefficient functions are real and even functions of $\bm{k}$. In particular, the term $t_y(\bm{k})\tau_y$ is 
forbidden because $\tau_y\bm{\sigma}$ is the only T-invariant combination involving $\tau_y$.

To write down $H_S$, we introduce the fermion bilinear operators
\begin{equation}
 \hat{\bm{O}}_{\mu}(\bm{q})=\! \sum_{\bm{k}}c^{\dagger}_{\bm{k}-\bm{q}/2}\tau_{\mu}\otimes\bm{\sigma}
 c_{\bm{k}+\bm{q}/2} \ , \label{amop1}
\end{equation}
where $\mu=0,x,y,z$. The four operators $\hat{\bm{O}}_{\mu}(\bm{q})$ transform as vectors under spin rotations, 
denoted by SO($3$)$_s$. From the previous analysis on the crystalline symmetry, we have
$\hat{\bm{O}}_0(\bm{q}),\hat{\bm{O}}_x(\bm{q})\sim\Gamma_1$ and 
$\hat{\bm{O}}_y(\bm{q}), \hat{\bm{O}}_z(\bm{q})\sim\Gamma_N$ under P. Under T, $\hat{\bm{O}}_{\mu}$ transform 
as $\hat{\Theta}\hat{\bm{O}}_{\mu}(\bm{q})\hat{\Theta}^{-1}=\eta_T\hat{\bm{O}}_{\mu}(-\bm{q})$, where $\eta_T=1$ 
for $\mu=y$ and $\eta_T=-1$ for $\mu=0,x,z$, respectively. Since $H_S$ is invariant under both SO($3$)$_s$ and 
$P$, and $\Gamma_N\otimes\Gamma_N\sim\Gamma_1+\cdots$ where $\cdots$ denotes the other possible irreps of $P$, 
the most general form of $H_S$ is
\begin{eqnarray}
 H_S \! \! &=& \! \! \frac{1}{2V} \! \sum_{\bm{q}} \! \left\{f_0(\bm{q})\hat{\bm{O}}_0(\bm{q})\cdot
 \hat{\bm{O}}_0(-\bm{q})\right. \nonumber \\
 \! \! & & \! \! +\! \sum_{a=x,y,z}f_a(\bm{q})\hat{\bm{O}}_a(\bm{q})\cdot\hat{\bm{O}}_a(-\bm{q}) \nonumber \\
 \! \! & & \! \! \! \left.+ \! \left[\tilde{f}(\bm{q})\hat{\bm{O}}_0(\bm{q})\cdot\hat{\bm{O}}_x(-\bm{q})
 +\mathrm{H.c.}\right]\right\} , \label{mih12}
\end{eqnarray}
where $V$ is the volume of the system. Since $\hat{\bm{O}}^{\dagger}_{\mu}(\bm{q})=\hat{\bm{O}}_{\mu}(-\bm{q})$,
the hermiticity of $H_S$ requires that the coupling functions $f_{\mu}(\bm{q})$ are all real. We require $H_S$ 
to preserve the T symmetry, so that a term of the form
\begin{eqnarray*}
 \hat{\bm{O}}_y(\bm{q})\cdot\hat{\bm{O}}_z(-\bm{q})+\mathrm{H.c.} \ ,
\end{eqnarray*}
is excluded. The T symmetry further requires $f_{\mu}(\bm{q})$ and $\tilde{f}(\bm{q})$ to be even functions of 
$\bm{q}$. Umklapp scattering processes have been neglected because our focus is on the competition between the 
FM and AM instabilities, both of which occur at $\bm{q}=0$. We emphasize that $H_S$ consists of only the 
interactions in the spin channel, not the full four-fermion interactions. This is because what we would like 
to study in the present work is the magnetic instabilities which occur in the spin channel.

Instead of treating $H_S$ as a microscopic interaction between electrons, we regard it as part of a low-energy 
effective theory. Following the spirit of Landau's Fermi-liquid theory, we will assume that $f_{\mu}(\bm{q})$ 
take the form\cite{FL,FL2}
\begin{equation}
 f_{\mu}(\bm{q})=\frac{f_{\mu}}{1+\kappa_{\mu}|f_{\mu}|\bm{q}^2} \ , \label{mih13}
\end{equation}
for $\bm{q}\rightarrow 0$ and a similar expression for $\tilde{f}(\bm{q})$, where $\kappa_{\mu}$ are nonuniversal 
positive constants. The real constants $f_{\mu}$ and $\tilde{f}$ then play the roles of Landau parameters.

To see how the constants $f_{\mu}$ and $\tilde{f}$ are related to the couplings in the microscopic model, we 
consider the following microscopic on-site interacting Hamiltonian of the Kanamori type:\cite{Kanamori,Georges} 
$H_{\text{int}}=\sum_j\mathcal{H}_j$ where $j$ is the site index and 
\begin{eqnarray}
 \mathcal{H}_j &=& U \! \sum_mn_{jm\uparrow}n_{jm\downarrow}+U^{\prime} \! \sum_{m^{\prime}\neq m}
 n_{jm\uparrow}n_{jm^{\prime}\downarrow} \nonumber \\
 & & +\frac{U^{\prime}-J_X}{2} \! \sum_{m^{\prime}\neq m,\sigma}n_{jm\sigma}n_{jm^{\prime}\sigma} \nonumber \\
 & & -J_X \! \sum_{m^{\prime}\neq m}c^{\dagger}_{jm\uparrow}c_{jm\downarrow}c^{\dagger}_{jm^{\prime}\downarrow}
 c_{jm^{\prime}\uparrow} \nonumber \\
 & & +J_P \! \sum_{m^{\prime}\neq m}c^{\dagger}_{jm\uparrow}c^{\dagger}_{jm\downarrow}c_{jm^{\prime}\downarrow}
 c_{jm^{\prime}\uparrow} \ . \label{amh18}
\end{eqnarray}
In Eq. (\ref{amh18}), $m=A,B$ is the orbital index and $n_{jm\sigma}=c^{\dagger}_{jm\sigma}c_{jm\sigma}$. Since 
the two orbitals in the same PUC may not be the $e_g$ orbitals, the coupling constants $U$, $U^{\prime}$, $J_X$,
and $J_P$ are in general independent of each other. Within the mean-field approximation, one may find that 
$\tilde{f}=0$,
\begin{eqnarray}
 f_0=-\frac{\bar{v}}{4}(U+J_X) \ , \! \! & & \! \! f_z=-\frac{\bar{v}}{4}(U-J_X)  \ , \nonumber \\
 f_x=-\frac{\bar{v}}{4}(U^{\prime}+J_P) \ , \! \! & & \! \! f_y=-\frac{\bar{v}}{4}(U^{\prime}-J_P) \ , 
\label{amh26}
\end{eqnarray}
where $\bar{v}$ is the volume of the PUC. The details of the derivation are left to App. \ref{LL}. Note that 
the relations in Eq. (\ref{amh26}) hold only in the weak-coupling regime, i.e., $|U|/D,|U^{\prime}|/D,|J_X|/D,|J_P|/D\ll 1$, 
where $D$ denotes the bandwidth, and they arise only from the tree-level diagrams. A nonzero $\tilde{f}$ can 
be obtained only beyond the tree level within the perturbation theory or in the strong coupling regime.

\subsection{The mean-field theory}

Let us consider the uniform order parameters
\begin{equation}
 \bm{\Phi}_{\mu}=-\frac{f_{\mu}}{V} \! \sum_{\bm{k}}\langle c^{\dagger}_{\bm{k}}\tau_{\mu}\otimes\bm{\sigma}
 c_{\bm{k}}\rangle \ . \label{ammf1}
\end{equation}
Under $P$, the order parameters $\bm{\Phi}_0,\bm{\Phi}_x\sim\Gamma_1$ and $\bm{\Phi}_y,\bm{\Phi}_z\sim\Gamma_N$.
The single-particle Hamiltonian in the mean-field approximation with the ansatz $\bm{\Phi}_0\neq 0$ and 
$\bm{\Phi}_a=0$ where $a=x,y,z$ is given by
\begin{equation}
 h(\bm{k})=h_0(\bm{k})-\tau_0\bm{J}\cdot\bm{\sigma} \ , \label{ammf14}
\end{equation}
with $\bm{J}=\bm{\Phi}_0$. In the absence of the SOC, the band structure of this Hamiltonian is given by
\begin{equation}
 \mathcal{E}_{\alpha\sigma}(\bm{k})=\epsilon_0(\bm{k})-\sigma J+\alpha\sqrt{[t_x(\bm{k})]^2+[t_z(\bm{k})]^2} \ ,
 \label{amm17}
\end{equation}
where $\bm{J}=J\bm{n}$ with $J=|\bm{J}|$ and $\alpha=\pm$ is the band label. The unit vector $\bm{n}$ dictates 
the spin quantization axis, so that $\sigma=+,-$ correspond to spin-up and -down, respectively, where $\sigma$ 
is the eigenvalue of $\bm{\sigma}\cdot\bm{n}$. It is clear that there is no symmetry to relate the spin-up and 
-down bands. Further, the degeneracy of the spin-up and -down bands in the paramagnetic (PM) phase is removed 
in this ordered phase. Consequently, the ground state will exhibit a nonzero magnetization, leading to the long 
range FM order. This is an FM phase.

On the other hand, the single-particle Hamiltonian in the mean-field approximation with the ansatz $\bm{\Phi}_z\neq 0$ 
and $\bm{\Phi}_{\mu}=0$ where $\mu=0,x,y$ is given by
\begin{equation}
 h(\bm{k})=h_0(\bm{k})-\tau_z\bm{J}\cdot\bm{\sigma} \ , \label{ammf15}
\end{equation}
with $\bm{J}=\bm{\Phi}_z$. In the absence of the SOC term, the band structure of this Hamiltonian is given by
\begin{equation}
 \mathcal{E}_{\alpha\sigma}(\bm{k})=\epsilon_0(\bm{k})+\alpha\sqrt{[t_x(\bm{k})]^2+[t_z(\bm{k})-\sigma J]^2} \ . 
 \label{amm15}
\end{equation}
As we have discussed before, $t_z(\bm{k})$ transforms nontrivially under $P$. Suppose that $t_z(\bm{k})$ 
exhibits the $l$-wave nature, i.e., $t_z(C_{2l}\bm{k})=-t_z(\bm{k})$ where $C_n$ denotes the rotation about the 
$z$-axis by an angle $2\pi/n$, then the band structure in the ordered phase ($J\neq 0$) will display the feature 
of an $l$-wave altermagnet, i.e.,
\begin{equation}
 \mathcal{E}_{\alpha\sigma}(C_{2l}\bm{k})=\mathcal{E}_{\alpha-\sigma}(\bm{k}) \ . \label{amm16}
\end{equation}
Hence, this is an AM phase. 

The nature of the FM and AM phases can also be understood by considering the sublattice moments given by
\begin{eqnarray}
 \bm{S}_A &\equiv&-\frac{\bm{\Phi}_0/f_0+\bm{\Phi}_z/f_z}{2} \ , \nonumber \\ 
 \bm{S}_B &\equiv& -\frac{\bm{\Phi}_0/f_0-\bm{\Phi}_z/f_z}{2} \ . \label{amop11}
\end{eqnarray}
When $\bm{\Phi}_0\neq 0$ and $\bm{\Phi}_z=0$, we have $\bm{S}_A=-\bm{\Phi}_0/(2f_0)=\bm{S}_B$. This is the FM 
phase. By contrast, for $\bm{\Phi}_0=0$ and $\bm{\Phi}_z\neq 0$, we have $\bm{S}_A=-\bm{\Phi}_z/(2f_z)=-\bm{S}_B$. 
This ordered phase has an alternating spin arrangement, like an antiferromagnet. Together with Eq. (\ref{amm16}), 
this shows that it is an altermagnet\cite{McClarty}.

Two remarks are in order. First of all, if we take the mean-field ansatz $\bm{\Phi}_x\neq 0$ and $\bm{\Phi}_{\mu}=0$ 
where $\mu=0,y,z$, then the resulting band structure is 
\begin{eqnarray*}
 \mathcal{E}_{\alpha\sigma}(\bm{k})=\epsilon_0(\bm{k})+\alpha\sqrt{[t_z(\bm{k})]^2+[t_x(\bm{k})-\sigma J]^2} \ ,
\end{eqnarray*}
where $\bm{J}=\bm{\Phi}_x$. Since $t_x(\bm{k})\sim\Gamma_1$ under $P$, similar to the FM phase produced by 
$\bm{\Phi}_0\neq 0$, there is no symmetry to relate the spin-up and -down bands, and the degeneracy of the 
spin-up and -down bands in the PM phase is removed in this ordered phase. Consequently, the net magnetization 
at zero temperature does not vanish. This is a kind of FM phase, which we will not discuss in this work. Next, 
if we take the mean-field ansatz $\bm{\Phi}_y\neq 0$ and $\bm{\Phi}_{\mu}=0$ where $\mu=0,x,z$, then the 
resulting band structure becomes 
\begin{eqnarray*}
 \mathcal{E}_{\alpha\sigma}(\bm{k})=\epsilon_0(\bm{k})+\alpha\sqrt{[t_z(\bm{k})]^2+[t_x(\bm{k})]^2+J^2} \ ,
\end{eqnarray*}
where $\bm{J}=\bm{\Phi}_y$. Since the spin-up and -down bands are degenerate, this is a compensated magnet. 
Furthermore, the T symmetry is preserved because $\tau_y\bm{\sigma}$ is T-invariant.

According to the above mean-field analysis, the FM and AM phases are driven by the $f_0$ and $f_z$ terms, 
respectively. To study the competition between the two phases, we shall keep only the $f_0$ and $f_z$ terms 
from now on.

\section{The Ginzburg-Landau theory at zero SOC}
\label{GL0soc}
\subsection{Topology of the phase diagram}

Equipped with the understanding of the symmetries of the microscopic model, we may perform a GL analysis of 
the competition between the FM and AM instabilities. We first consider the case without SOC in which the spin 
rotations and crystalline symmetry transformations can be performed independently. In this case, the GL 
function is a scalar under both $P$ and spin SO($3$)$_s$. For the uniform order parameters, the GL function 
describing the competition between the FM and AM phases is of the form
\begin{eqnarray}
 L &=& \frac{1}{2}r_0\bm{\Phi}_0^2+\frac{b_1}{4}|\bm{\Phi}_0|^4+\frac{1}{2}r_z\bm{\Phi}_z^2+\frac{b_2}{4}
 |\bm{\Phi}_z|^4 \nonumber \\
 & & +\frac{g_1}{2}\bm{\Phi}_0^2\bm{\Phi}_z^2+\frac{g_2}{2}(\bm{\Phi}_0\cdot\bm{\Phi}_z)^2 \ , \label{amgl1}
\end{eqnarray}
up to the quartic terms, where $r_0$, $r_z$, $b_1$, $b_2$, $g_1$, and $g_2$ are all constants. In order that 
$L$ given by Eq. (\ref{amgl1}) is stable at large field strengths, one may verify that the following conditions 
must be satisfied
\begin{equation}
 b_1,b_2>0 \ , \quad g>-\sqrt{b_1b_2} \ , \label{amgl11}
\end{equation}
where $g=g_1$ and $g_1+g_2$ for $g_2>0$ and $g_2<0$, respectively. In the following, we will assume that the 
three inequalities in Eq. (\ref{amgl11}) are satisfied. When at least one of them is violated, higher-order 
terms must be included and a more sophisticated phase diagram is possible.

Two further points should be emphasized. First, from Eq. (\ref{amgl1}), it is clear that when $g_2>0$, $L$ is 
minimized for $\bm{\Phi}_0\cdot\bm{\Phi}_z=0$, while when $g_2<0$, $L$ is minimized for $\bm{\Phi}_z\parallel\bm{\Phi}_0$.
Next, uniform order parameters do not necessarily imply a collinear magnet, in particular, in the regime where 
both the FM and AM orders coexist. From Eq. (\ref{amop11}), we have
\begin{eqnarray*}
 \bm{S}_A\times\bm{S}_B=-\frac{\bm{\Phi}_0\times\bm{\Phi}_z}{2f_0f_z} \ .
\end{eqnarray*}
For $g_2<0$, since $L$ is minimized by the configurations with $\bm{\Phi}_z\parallel\bm{\Phi}_0$, the ground 
state has $\bm{S}_A\times\bm{S}_B=0$ and describes a collinear magnet. In contrast, for $g_2>0$, since the 
ground-state configurations have $\bm{\Phi}_0\cdot\bm{\Phi}_z=0$, we have $\bm{S}_A\times\bm{S}_B\neq 0$. This 
corresponds to a noncollinear magnet.

The ground state is given by the absolute minimum of $L$, which is determined by the equations 
$\partial L/\partial\bm{\Phi}_0=0=\partial L/\partial\bm{\Phi}_z$, yielding
\begin{eqnarray}
 0 \! \! &=& \! \! r_0\bm{\Phi}_0+b_1|\bm{\Phi}_0|^2\bm{\Phi}_0+g_1|\bm{\Phi}_z|^2\bm{\Phi}_0 \nonumber \\
 \! \! & & \! \! +g_2(\bm{\Phi}_0\cdot\bm{\Phi}_z)\bm{\Phi}_z \ , \label{amgl12} \\
 0 \! \! &=& \! \! r_z\bm{\Phi}_z+b_2|\bm{\Phi}_z|^2\bm{\Phi}_z+g_1|\bm{\Phi}_0|^2\bm{\Phi}_z \nonumber \\
 \! \! & & \! \! +g_2(\bm{\Phi}_0\cdot\bm{\Phi}_z)\bm{\Phi}_0 \ . \label{amgl13}
\end{eqnarray}
It is straightforward to see that Eqs. (\ref{amgl12}) and (\ref{amgl13}) have at least three types of solutions: 
(i) $\bm{\Phi}_0=0=\bm{\Phi}_z$ with free energy density $f_N=0$. This is the normal state and will be denoted 
by $N$. (ii) $|\bm{\Phi}_0|=\sqrt{-r_0/b_1}$ and $\bm{\Phi}_z=0$ with free energy density $f_{\text{FM}}=-r_0^2/(4b_1)$. 
This is the FM state, which is allowed only when $r_0<0$. (iii) $\bm{\Phi}_0=0$ and $|\bm{\Phi}_z|=\sqrt{-r_z/b_2}$ 
with free energy density $f_{\text{AM}}=-r_z^2/(4b_2)$. This is the AM state, which is allowed only when $r_z<0$.

The solutions with $\bm{\Phi}_0,\bm{\Phi}_z\neq 0$, corresponding to the coexistence of the FM and AM orders 
and denoted by $C$, depend on the sign of $g_2$. For $g_2>0$, the ground-state configurations have 
$\bm{\Phi}_0\cdot\bm{\Phi}_z=0$, so that Eqs. (\ref{amgl12}) and (\ref{amgl13}) reduce to 
\begin{eqnarray}
 r_0+b_1|\bm{\Phi}_0|^2+g_1|\bm{\Phi}_z|^2 &=& 0 \ , \label{amgl14} \\
 r_z+b_2|\bm{\Phi}_z|^2+g_1|\bm{\Phi}_0|^2 &=& 0 \ . \label{amgl15}
\end{eqnarray}
When $g_1\neq\sqrt{b_1b_2}$, Eqs. (\ref{amgl14}) and (\ref{amgl15}) have a unique solution given by
\begin{eqnarray}
 |\bm{\Phi}_0|^2=\frac{g_1r_z-b_2r_0}{b_1b_2-g_1^2} \ , \! \! & & \! \!  
 |\bm{\Phi}_z|^2=\frac{g_1r_0-b_1r_z}{b_1b_2-g_1^2} \ . ~~~~\label{amgl16}
\end{eqnarray}
The corresponding free energy density is
\begin{equation}
 f_c=-\frac{b_2r_0^2+b_1r_z^2-2g_1r_0r_z}{4(b_1b_2-g_1^2)} \ . \label{amgl18}
\end{equation}
This solution is allowed only when $|\bm{\Phi}_0|^2$ and $|\bm{\Phi}_z|^2$ given by Eq. (\ref{amgl16}) are 
both positive. On the other hand, when $g_1=\sqrt{b_1b_2}$, Eqs. (\ref{amgl14}) and (\ref{amgl15}) have no 
isolated solutions\cite{foot2}.

For $g_2<0$, the ground-state configurations have $\bm{\Phi}_z\parallel\bm{\Phi}_0$. Hence, we may write 
$\bm{\Phi}_0$ and $\bm{\Phi}_z$ as
\begin{eqnarray*}
 \bm{\Phi}_0=\Phi_0\bm{n} \ , & & \bm{\Phi}_z=\Phi_z\bm{n} \ ,
\end{eqnarray*}
where $\Phi_0\geq 0$ and $\bm{n}$ is a unit vector. Substituting these expressions into Eqs. (\ref{amgl12}) 
and (\ref{amgl13}) yields
\begin{eqnarray}
 0 \! \! &=& \! \! r_0+b_1\Phi_0^2+(g_1+g_2)\Phi_z^2 \ , \label{amgl22} \\
 0 \! \! &=& \! \! r_z+b_2\Phi_z^2+(g_1+g_2)\Phi_0^2 \ , \label{amgl23}
\end{eqnarray}
provided that $\Phi_0,\Phi_z\neq 0$. By comparing Eqs. (\ref{amgl22}) and (\ref{amgl23}) with Eqs. (\ref{amgl14}) 
and (\ref{amgl15}), it is clear that the solutions of the former can be obtained from those of the latter with 
the replacement $g_1+g_2\rightarrow g_1$.

\begin{figure}
\begin{center}
\includegraphics[width=0.99\columnwidth]{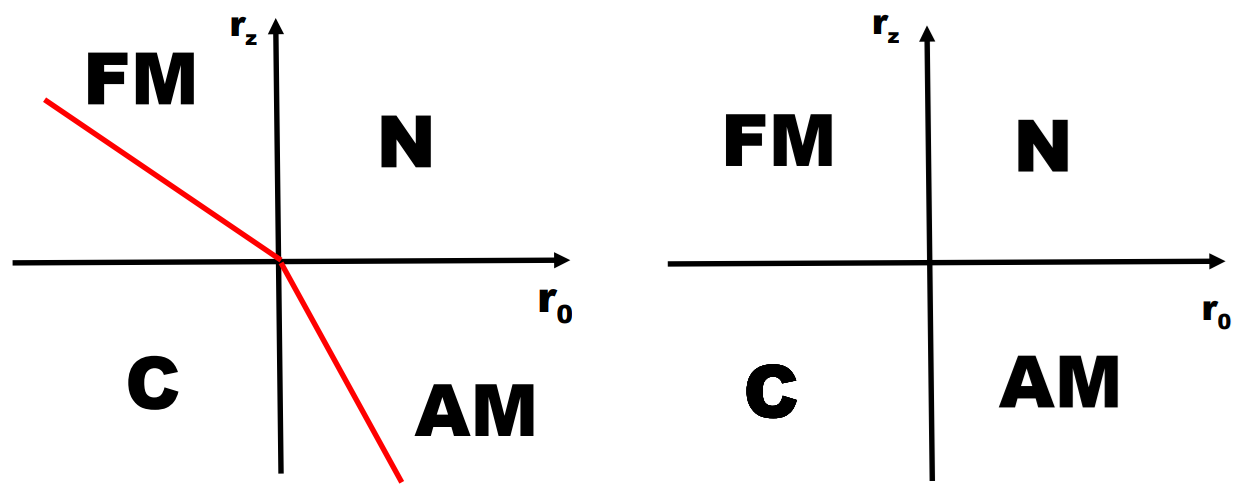}
\includegraphics[width=0.99\columnwidth]{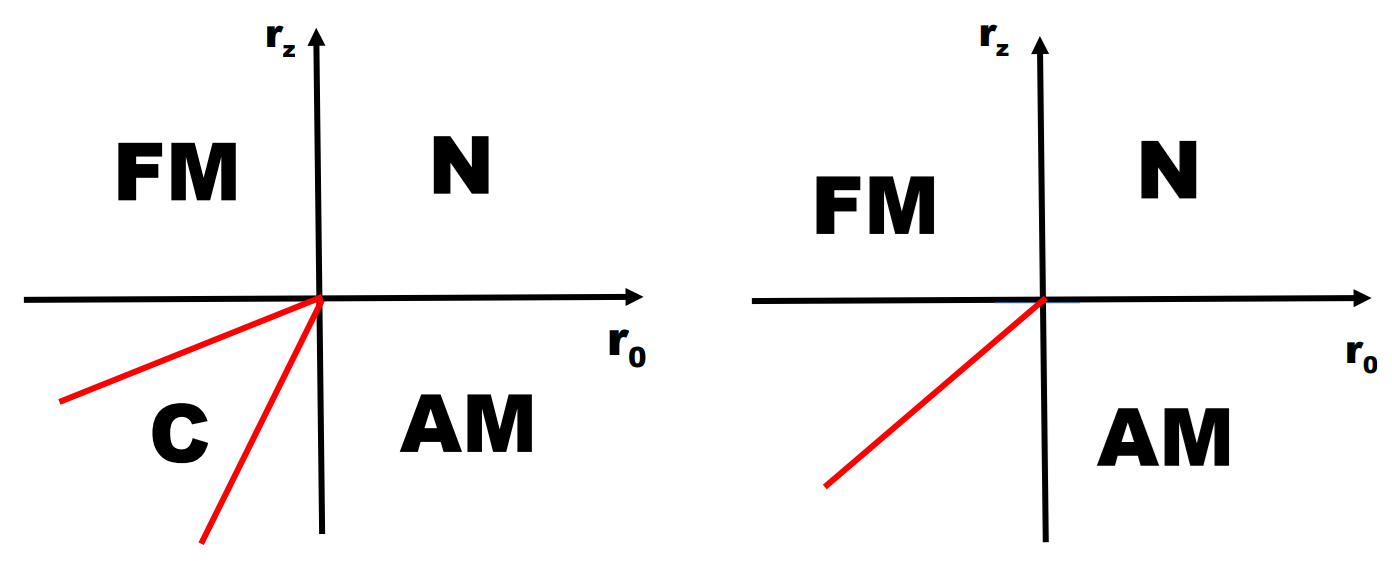}
\caption{The phase diagrams at zero SOC for $-\sqrt{b_1b_2}<g<0$ (upper left), $g=0$ (upper right), 
$0<g<\sqrt{b_1b_2}$ (lower left), and $g>\sqrt{b_1b_2}$ (lower right), where the mixed quartic coupling $g=g_1$ 
($g_2>0$) or $g_1+g_2$ ($g_2<0$). Here N, FM, AM, and C denote the normal phase, the FM phase, the AM phase, 
and the FM-AM coexistence region, respectively. The region occupied by the $C$ phase shrinks with an increasing 
value of $g$. When the mixed quartic coupling $g$ is strong enough, there is no coexistence region and the FM 
and AM phases are separated by a first-order transition line. For $g_2<0$, the two order parameters $\bm{\Phi}_0$ 
and $\bm{\Phi}_z$ are parallel to each other, so that the $C$ phase exhibits a long range FM order with two 
sublattices and the sublattice magnetization has the characteristics of an altermagnet. It can be either a 
ferromagnet or a ferrimagnet, depending on the relative direction of the two sublattice magnetizations. In 
contrast, for $g_2>0$, the two order parameters $\bm{\Phi}_0$ and $\bm{\Phi}_z$ are perpendicular to each other. 
Consequently, the $C$ phase actually describes a noncollinear magnet.} 
\label{amglf1}
\end{center}
\end{figure}

By comparing the free energy densities of the four states, $N$, FM, AM, and $C$ in their respective allowed 
regions, one may find that the ground state is the N phase for $r_0,r_z>0$, and the nature of the ground state 
in the remaining region depends on the value of $g$:
\begin{itemize}
 \item For $g>\sqrt{b_1b_2}$, there are only two phases: the FM phase for $r_0<0$ and $r_z>\sqrt{b_2/b_1}r_0$
	   and the AM phase for $r_z<0,\sqrt{b_2/b_1}r_0$. The phase boundary $r_z=\sqrt{b_2/b_1}r_0$ is a first-order 
	   transition line.
 \item For $0<g<\sqrt{b_1b_2}$, there are three phases: the FM phase for $r_0<0$ and $r_z>(g_1/b_1)r_0$, the 
       AM phase for $r_z<0,(b_2/g_1)r_0$, and the C phase in the remaining region.
 \item For $g=0$, there are also three phases: the FM phase for $r_0<0<r_z$, the AM phase for $r_z<0<r_0$, and 
	   the C phase in the remaining region.
 \item For $-\sqrt{b_1b_2}<g<0$, there are three phases: the FM phase for $r_0<0$ and $r_z>(g_1/b_1)r_0$, the 
       AM phase for $(b_2/g_1)r_0<r_z<0$, and the C phase in the remaining region.
\end{itemize}
The resulting phase diagram is shown in Fig. \ref{amglf1}\cite{Landau,Bruce}. The details are left to App. 
\ref{GL0}. When $g\geq\sqrt{b_1b_2}$, the origin ($r_0=0=r_z$) is a bicritical point and becomes a 
tetracritical point in other cases at the mean-field level\cite{Fisher}. 

A few remarks are in order. First of all, the sign and strength of the mixed quartic coupling $g$ control the 
topology of the phase diagram, so that the region occupied by the $C$ phase shrinks with increasing $g$. When 
the mixed quartic coupling is strong enough, the $C$ phase eventually turns into a first-order transition line. 
Next, when $g^2<b_1b_2$, the values of $|\bm{\Phi}_0|^2$ and $|\bm{\Phi}_z|^2$ change continuously across the 
boundary between the C and FM (AM) phases. Hence, the transition between the C phase and the FM (AM) phase is 
of the second order. Finally, when $-\sqrt{b_1b_2}<g<0$, the C phase can occur in the region with $r_z>0>r_0$ 
(or $r_0>0>r_z$). This can be understood as follows. When the system is FM (AM) ordered, the FM (AM) condensate 
modifies the AM (FM) ``mass",
\begin{eqnarray*}
 r_z^{\text{eff}}=r_z+g|\bm{\Phi}_0|^2\quad(r_0^{\text{eff}}=r_0+g|\bm{\Phi}_z|^2) \ .
\end{eqnarray*}
Thus, the system becomes unstable toward the AM (FM) ordering once $r_z^{\text{eff}}<0$ ($r_0^{\text{eff}}<0$).

What is the nature of the coexistence phase? For $g_2<0$, $\bm{\Phi}_0$ is parallel to $\bm{\Phi}_z$, and thus 
$\bm{S}_A$ and $\bm{S}_B$ are parallel to each other. In this case, the C phase describes a collinear magnet 
exhibiting the FM long range order with two sublattices and the sublattice magnetization having the 
characteristics of the altermagnet. When $\bm{S}_A$ and $\bm{S}_B$ point in the same direction, it is a 
ferromagnet, while it is a ferrimagnet when $\bm{S}_A$ and $\bm{S}_B$ point in opposite directions. In contrast, 
for $g_2>0$, the C phase actually describes a noncollinear magnet, since $\bm{\Phi}_0$ is perpendicular to 
$\bm{\Phi}_z$.

\subsection{GL coefficients and the microscopic model}

Now we would like to relate the coefficients in the GL function $L$ [Eq. (\ref{amgl1})] to the model described 
by Eq. (\ref{mih11}) within a mean-field approximation. We start with the mean-field Hamiltonian
\begin{eqnarray*}
 H_{\text{mf}} &=& \! \sum_{\bm{k}}c^{\dagger}_{\bm{k}}[h_0(\bm{k})-\tau_0\bm{\Phi}_0\cdot\bm{\sigma}
 -\tau_z\bm{\Phi}_z\cdot\bm{\sigma}]c_{\bm{k}} \\
 & & -\frac{V}{2} \! \left(\frac{\bm{\Phi}_0^2}{f_0}+\frac{\bm{\Phi}_z^2}{f_z}\right) ,
\end{eqnarray*}
where $\mu$ is the chemical potential. From $H_{\text{mf}}$, the mean-field free energy density can be written 
as
\begin{eqnarray*}
 \frac{\Omega_{\Phi}}{V}=I_{\Phi}-\frac{\bm{\Phi}_0^2}{2f_0}-\frac{\bm{\Phi}_z^2}{2f_z} \ ,
\end{eqnarray*}
where 
\begin{eqnarray*}
 I_{\Phi}=-\frac{1}{V\beta} \! \sum_n \! \sum_{\bm{k}}\text{tr}\ln{\! \left[-G^{-1}_{\Phi}(K)\right]} ,
\end{eqnarray*}
$K=(i\omega_n,\bm{k})$ with $\omega_n=(2n+1)\pi T$, and
\begin{eqnarray*}
 G^{-1}_{\Phi}(K)=i\omega_n-h_0(\bm{k})+\tau_0\bm{\Phi}_0\cdot\bm{\sigma}+\tau_z\bm{\Phi}_z\cdot\bm{\sigma} \ .
\end{eqnarray*}

We would like to expand $\Omega_{\Phi}/V$ as a power series of $\bm{\Phi}_0$ and $\bm{\Phi}_z$. By symmetry 
considerations, this expansion can be written as
\begin{eqnarray*}
 \frac{\Omega_{\Phi}}{V}=\frac{\Omega_0}{V}+L \ , 
\end{eqnarray*}
where $L$ is given by Eq. (\ref{amgl1}) and 
\begin{eqnarray*}
 \frac{\Omega_0}{V}=-\frac{1}{V\beta} \! \sum_n \! \sum_{\bm{k}}\text{tr}\ln{\! \left[-G^{-1}_0(K)\right]} , 
\end{eqnarray*}
is the free energy density for noninteracting fermions, with $G_0(K)=G_{\Phi=0}(K)$. It turns out that the 
coefficients of the quadratic terms are given by
\begin{eqnarray}
 r_0=-\chi_{00}^{(0)}-\frac{1}{f_0} \ , & & r_z=-\chi_{zz}^{(0)}-\frac{1}{f_z} \ , \label{amgl2}
\end{eqnarray}
where $\chi^{(0)}_{\mu\nu}=\lim_{\bm{q}\rightarrow 0}\lim_{\Omega_n\rightarrow 0}\chi^{(0)}_{\mu\nu}(Q)$ with 
$Q=(i\Omega_n,\bm{q})$ and $\Omega_n=2n\pi T$ and
\begin{equation}
 \chi^{ab}_{\mu\nu}(Q)=\frac{1}{V} \! \int^{\beta}_0 \! d\tau e^{i\Omega_n\tau}\langle\mathcal{T}_{\tau}\{
 \hat{O}^a_{\mu}(\tau,\bm{q})\hat{O}^b_{\nu}(\tau,-\bm{q})\}\rangle_0 \ , \label{ssus12}
\end{equation}
is the spin-spin correlation function, with $\mathcal{T}_{\tau}$ being the time ordering in the imaginary-time 
formulation. Here $\langle\cdots\rangle_0$ denotes the expectation value for non-interacting fermions. On the 
other hand, the coefficients of the quartic terms can be expressed as
\begin{eqnarray}
 b_1^{(\mu)}=\chi^{(0)}_{0000} \ , & & g_1^{(\mu)}=2\chi^{(0)}_{00zz}-\chi^{(0)}_{0z0z} \ , \nonumber \\
 b_2^{(\mu)}=\chi^{(0)}_{zzzz} \ , & & g_2^{(\mu)}=2\chi^{(0)}_{0z0z} \ , \label{amgl21}
\end{eqnarray}
where the superscripts indicate that these coefficients are obtained by fixing the chemical potential and
\begin{eqnarray*}
 \chi^{(0)}_{\mu\nu\lambda\rho}\equiv\frac{2}{V\beta} \! \sum_n \! \sum_{\bm{k}}\text{tr}[A_{\mu}(K)A_{\nu}(K)
 A_{\lambda}(K)A_{\rho}(K)] \ ,
\end{eqnarray*}
with $A_{\mu}(K)=\tau_{\mu}G_0(K)$. If the electron density is fixed instead, then the quadratic coefficients 
remain intact, while the quartic coefficients become
\begin{eqnarray}
 b_1^{(n)}=b^{(\mu)}_1+\frac{(r_0^{\prime})^2}{2\kappa} \ , & & 
 g_1^{(n)}=g^{(\mu)}_1+\frac{r_0^{\prime}r_z^{\prime}}{2\kappa} \ , \nonumber \\
 b_2^{(n)}=b^{(\mu)}_2+\frac{(r_z^{\prime})^2}{2\kappa} \ , & & g_2^{(n)}=g^{(\mu)}_2 \ , \label{amgl211}
\end{eqnarray}
where $r_i^{\prime}=\partial r_i/\partial\mu$ with $i=0,z$ and $\kappa=\partial n/\partial\mu$. We list the 
expressions for the involved components of the quantities $\chi^{(0)}_{\mu\nu}$ and $\chi^{(0)}_{\mu\nu\lambda\rho}$ 
in the following and leave the details of their derivations to App. \ref{GLc}.

Actually, the coexistence phase is more stable when the electron density is fixed. For $g_2>0$, let us calculate 
the quantity $b_1b_2-g_1^2$, yielding
\begin{eqnarray*}
 b_1^{(n)}b_2^{(n)}-[g_1^{(n)}]^2=b_1^{(\mu)}b_2^{(\mu)}-[g_1^{(\mu)}]^2+\frac{1}{2\kappa}V^tAV \ ,
\end{eqnarray*}
where $V=[r_0^{\prime},r_z^{\prime}]^t$ and 
\begin{eqnarray*}
 A=\begin{pmatrix}
 b_1^{(\mu)} & -g_1^{(\mu)} \\
 -g_1^{(\mu)} & b_2^{(\mu)}
 \end{pmatrix} .
\end{eqnarray*}
The coexistence phase is allowed only when $b_1b_2-g^2>0$. Since $\kappa/n^2$ is the isothermal compressibility, 
$\kappa>0$ for a thermodynamically stable system. Thus, the above relation indicates that 
$b_1^{(\mu)}b_2^{(\mu)}-[g_1^{(\mu)}]^2>0$ implies $b_1^{(n)}b_2^{(n)}-[g_1^{(n)}]^2>0$, since in this case 
the matrix $A$ is positive definite.

In the absence of SOC, the eigenvalues of the non-interacting Hamiltonian $h_0(\bm{k})$ are
\begin{eqnarray*}
 E_{\alpha}(\bm{k})=\epsilon_0(\bm{k})-\mu+\alpha\sqrt{[t_x(\bm{k})]^2+[t_z(\bm{k})]^2} \ .
\end{eqnarray*}
At zero temperature, $\chi^{(0)}_{00}$ has a simple expression:
\begin{equation}
 \chi^{(0)}_{00}=2\sum_{\alpha}N_{\alpha}(E_F) \ , \label{amgl5}
\end{equation}
where $N_{\alpha}(E)$ is the density of states (DOS) of the band labeled by $\alpha$ for each spin species and 
$E_F$ is the Fermi energy. From Eq. (\ref{amgl2}), the FM instability occurs when $\chi_{00}^{(0)}>-1/f_0$. By 
keeping only the $U$ term in Eq. (\ref{amh18}), this criterion becomes $(\bar{v}U/4)\chi_{00}^{(0)}>1$, which 
is the usual Stoner criterion\cite{Coleman}. If we employ the mean-field relations in Eq. (\ref{amh26}), then
$r_0$ and $r_z$ can be written as
\begin{eqnarray*}
 r_0=-\chi^{(0)}_{00}+\frac{4}{\bar{v}(U+J_X)} \ , \! \! & & \! \! r_z=-\chi^{(0)}_{zz}+\frac{4}{\bar{v}(U-J_X)} 
 \ .
\end{eqnarray*}
For given $U$, by increasing $J_X$, we see that $r_0$ decreases and $r_z$ increases (provided that $J_X<U$). 
This implies that the Hund's rule coupling will enhance the FM instability, which is consistent with previous 
results in itinerant ferromagnetism\cite{Kotliar,Vollhardt}.

We see that $\chi^{(0)}_{00}$ contains only the intra-band contribution and has nothing to do with the quantum 
metric of this system. In contrast, $\chi^{(0)}_{zz}$ consists of both the intra-band and inter-band 
contributions: $\chi^{(0)}_{zz}=\chi^{(0)}_{\text{intra},zz}+\chi^{(0)}_{\text{inter},zz}$, where 
\begin{eqnarray}
 \chi^{(0)}_{\text{intra},zz} \! \! &=& \! \! \frac{2}{V} \! \sum_{\bm{k}}\cos^2{\theta_{\bm{k}}} \! 
 \sum_{\alpha}\delta[E_{\alpha}(\bm{k})] \nonumber \\
 \! \! &=& \! \! \chi^{(0)}_{00}-\frac{2}{V} \! \sum_{\bm{k}}\sin^2{\theta_{\bm{k}}} \! \sum_{\alpha}\delta
 [E_{\alpha}(\bm{k})] \ , \label{amgl51} \\
 \chi^{(0)}_{\text{inter},zz} \! \! &=& \! \! -\frac{4}{V} \! \sum_{\bm{k}}
 \frac{\Theta[-E_+(\bm{k})]-\Theta[-E_-(\bm{k})]}{E_+(\bm{k})-E_-(\bm{k})} \nonumber \\
 \! \! & & \! \! \times\sin^2{\theta_{\bm{k}}} \ , \label{amgl52}
\end{eqnarray}
and
\begin{eqnarray}
 \sin{\theta_{\bm{k}}} &=& \frac{t_x(\bm{k})}{\sqrt{[t_x(\bm{k})]^2+[t_z(\bm{k})]^2}} \ , \nonumber \\
 \cos{\theta_{\bm{k}}} &=& \frac{t_z(\bm{k})}{\sqrt{[t_x(\bm{k})]^2+[t_z(\bm{k})]^2}} \ , \label{amh17}
\end{eqnarray}
Note that 
\begin{eqnarray*}
 \cos^2{\theta_{\bm{k}}} &=& |\langle u_{\alpha}(\bm{k})|\tau_z|u_{\alpha}(\bm{k})\rangle|^2 \ , \\ 
 \sin^2{\theta_{\bm{k}}} &=& |\langle u_+(\bm{k})|\tau_z|u_-(\bm{k})\rangle|^2 \ ,
\end{eqnarray*}
where $|u_{\alpha}(\bm{k})\rangle$ is the normalized eigenvector of $h_0(\bm{k})$ associated with eigenvalue 
$E_{\alpha}(\bm{k})$. Hence, the Bloch vector $(\sin{\theta}_{\bm{k}},0,\cos{\theta_{\bm{k}}})$ determines the 
quantum metric of this two-band model\cite{Heinsdorf,Graf}. In general, we have $\chi^{(0)}_{zz}>0$, unless $E_{\alpha}(\bm{k})$ have some pathological behavior in the first Brillouin zone.

Among the relevant components of $\chi^{(0)}_{\mu\nu\lambda\rho}$, $\chi^{(0)}_{0000}$ contains only the 
intra-band contribution. At $T=0$, it takes the form
\begin{equation} 
 \chi^{(0)}_{0000}=-\frac{1}{3}\sum_{\alpha}N^{\prime\prime}_{\alpha}(E_F) \ . \label{amgl53}
\end{equation}
On the other hand, the other components take the forms
\begin{eqnarray} 
 \chi^{(0)}_{00zz} \! \! &=& \! \! -\frac{1}{3V} \! \sum_{\bm{k},\alpha}\delta^{(2)}[E_{\alpha}(\bm{k})]
 \cos^2{\theta_{\bm{k}}} \nonumber \\
 \! \! & & \! \! +\frac{2}{V} \! \sum_{\bm{k}}\frac{\delta[E_+(\bm{k})]+\delta[E_-(\bm{k})]}
 {[E_+(\bm{k})-E_-(\bm{k})]^2}\sin^2{\theta_{\bm{k}}} \nonumber \\
 \! \! & & \! \! -\frac{1}{V} \! \sum_{\bm{k}}\frac{\delta^{\prime}[E_+(\bm{k})]-\delta^{\prime}[E_-(\bm{k})]}
 {E_+(\bm{k})-E_-(\bm{k})}\sin^2{\theta_{\bm{k}}} \nonumber \\
 \! \! & & \! \! +\frac{4}{V} \! \sum_{\bm{k}}\frac{\Theta[-E_+(\bm{k})]-\Theta[-E_-(\bm{k})]}
 {[E_+(\bm{k})-E_-(\bm{k})]^3}\sin^2{\theta_{\bm{k}}} \ , ~~~~\label{amgl54}
\end{eqnarray}
\begin{eqnarray} 
 \chi^{(0)}_{0z0z} \! \! &=& \! \! -\frac{1}{3V} \! \sum_{\bm{k},\alpha}\delta^{(2)}[E_{\alpha}(\bm{k})]
 \cos^2{\theta_{\bm{k}}} \nonumber \\
 \! \! & & \! \! -\frac{4}{V} \! \sum_{\bm{k}}\frac{\delta[E_+(\bm{k})]+\delta[E_-(\bm{k})]}
 {[E_+(\bm{k})-E_-(\bm{k})]^2}\sin^2{\theta_{\bm{k}}} \nonumber \\
 \! \! & & \! \! -\frac{8}{V} \! \sum_{\bm{k}}\frac{\Theta[-E_+(\bm{k})]-\Theta[-E_-(\bm{k})]}
 {[E_+(\bm{k})-E_-(\bm{k})]^3}\sin^2{\theta_{\bm{k}}} \ , ~~~~\label{amgl55}
\end{eqnarray}
\begin{eqnarray}
 \chi^{(0)}_{zzzz} &=& -\frac{1}{3V} \! \sum_{\bm{k},\alpha}\delta^{(2)}[E_{\alpha}(\bm{k})]
 \cos^4{\theta_{\bm{k}}} \nonumber \\
 & & +\frac{4}{V} \! \sum_{\bm{k}}\frac{\delta[E_+(\bm{k})]+\delta[E_-(\bm{k})]}{[E_+(\bm{k})-E_-(\bm{k})]^2} 
 \sin^2{\theta_{\bm{k}}} \nonumber \\
 & & \times \! \left(4-5\sin^2{\theta_{\bm{k}}}\right) \nonumber \\
 & & -\frac{1}{V} \! \sum_{\bm{k}}\frac{\delta^{\prime}[E_+(\bm{k})]-\delta^{\prime}[E_-(\bm{k})]}
 {E_+(\bm{k})-E_-(\bm{k})}\sin^2{(2\theta_{\bm{k}})} \nonumber \\
 & & +\frac{8}{V} \! \sum_{\bm{k}}\frac{\Theta[-E_+(\bm{k})]-\Theta[-E_-(\bm{k})]}{[E_+(\bm{k})-E_-(\bm{k})]^3} 
 \sin^2{\theta_{\bm{k}}} \nonumber \\
 & & \times \! \left(4-5\sin^2{\theta_{\bm{k}}}\right) . \label{amgl56}
\end{eqnarray}
On the other hand,
\begin{eqnarray}
 \kappa \! \! &=& \! \! \frac{2}{V}\sum_{\bm{k},\alpha}\delta[E_{\alpha}(\bm{k})]=2\sum_{\alpha}N_{\alpha}(E_F) 
 \ , \label{amgl57} \\
 r_0^{\prime} \! \! &=& \! \! -\frac{\partial}{\partial\mu}\chi^{(0)}_{00}=-2\sum_{\alpha}
 N^{\prime}_{\alpha}(E_F) \ , \label{amgl58}
\end{eqnarray}
and
\begin{eqnarray}
 r_z^{\prime} \! \! &=& \! \! \frac{2}{V} \! \sum_{\bm{k}}\cos^2{\theta_{\bm{k}}} \! \sum_{\alpha}
 \delta^{\prime}[E_{\alpha}(\bm{k})] \nonumber \\
 \! \! & & \! \! +\frac{4}{V} \! \sum_{\bm{k}}\frac{\delta[E_+(\bm{k})]-\delta[E_-(\bm{k})]}
 {E_+(\bm{k})-E_-(\bm{k})}\sin^2{\theta_{\bm{k}}} \ . \label{amgl59}
\end{eqnarray}

From the expressions for $\chi^{(0)}_{0000}$ and $r_0^{\prime}$, $b_1^{(\mu)}$ and $b^{(n)}_1$ have only the 
Fermi-surface contributions. On the other hand, $\chi^{(0)}_{0z0z}$ contains both the Fermi-surface (the first 
two terms in Eq. (\ref{amgl55})) and Fermi-sea (the last term in Eq. (\ref{amgl55})) terms, both of which can 
be positive or negative. Therefore, the value of $g_2$ may be positive or negative. $\chi^{(0)}_{zzzz}$ has a 
similar behavior, so that $b_2$ may be positive or negative. For the latter case, the previous GL analysis 
fails. From Eq. (\ref{amgl21}), $g_1+g_2=2\chi^{(0)}_{00zz}+\chi^{(0)}_{0z0z}$, and thus we have 
\begin{eqnarray*}
 g_1+g_2 &=& -\frac{1}{V} \! \sum_{\bm{k},\alpha}\delta^{(2)}[E_{\alpha}(\bm{k})]\cos^2{\theta_{\bm{k}}} \\
 & & -\frac{2}{V} \! \sum_{\bm{k}}\frac{\delta^{\prime}[E_+(\bm{k})]-\delta^{\prime}[E_-(\bm{k})]}
 {E_+(\bm{k})-E_-(\bm{k})}\sin^2{\theta_{\bm{k}}} \ . 
\end{eqnarray*} 
Hence, $g_1+g_2$ has only the Fermi-surface contributions (no Fermi-sea term). Finally, when $t_x(\bm{k})=0$, 
$\sin{\theta_{\bm{k}}}=0$. Therefore, we have $\chi_{zz}^{(0)}=\chi_{00}^{(0)}$, 
$\chi^{(0)}_{00zz}=\chi^{(0)}_{0z0z}=\chi_{zzzz}^{(0)}=\chi^{(0)}_{0000}$, which result in $g_1=b_1=b_2$ and 
$g_2=2b_1$. This corresponds to the situation with $g_2>0$ and $g_1=\sqrt{b_1b_2}$. Hence, the existence of the 
coexistence phase requires a nonzero hopping coefficient $t_x(\bm{k})$.

\section{The Ginzburg-Landau theory at weak SOC}
\label{GLnsoc}

Now we take into account nonzero SOC. In this case, the point-group symmetry also acts on the spins, so that 
the symmetry of the normal phase becomes $P+\Theta P$ where $\Theta$ denotes time reversal. The form of the GL 
function depends on the space group symmetry of the crystal. Here we will restrict ourselves to the cases in 
which the strength of SOC is weak and discuss the following situations.

\subsection{\texorpdfstring{$i$-wave altermagnetism}{i-wave altermagnetism}}
\label{nsoc1}

For $i$-wave altermagnetism with nonzero SOC, we consider the cubic space group (SG) $223$ with $P=O_h$ and 
$S=T_h$\cite{Roig,Schiff}. In this case, $\Gamma_N=A_{2g}$ and $\bm{\sigma}\sim T_{1g}$. Since 
$T_{1g}\otimes A_{1g}=T_{1g}$ and $A_{2g}\otimes T_{1g}=T_{2g}$, we have $\bm{\Phi}_0\sim T_{1g}$ and 
$\bm{\Phi}_z\sim T_{2g}$. In this case, there are three more quartic invariants, so that the GL function 
becomes
\begin{eqnarray}
 L \! \! &=& \! \!  \frac{r_0}{2}\bm{\Phi}_0^2+\frac{b_1}{4}|\bm{\Phi}_0|^4+\frac{r_z}{2}\bm{\Phi}_z^2
 +\frac{b_2}{4}|\bm{\Phi}_z|^4+\frac{v_1}{4}\sum_a\Phi_{0a}^4 \nonumber \\
 \! \! & & \! \!  +\frac{v_2}{4}\sum_a\Phi_{za}^4+\frac{g_1}{2}\bm{\Phi}_0^2\bm{\Phi}_z^2+\frac{g_2}{2}
 (\bm{\Phi}_0\cdot\bm{\Phi}_z)^2 \nonumber \\
 \! \! & & \! \! +\frac{w}{2} \! \sum_a\Phi_{0a}^2\Phi_{za}^2 \ . \label{amgl34}
\end{eqnarray}
Since $v_1=0=v_2=w$ in the absence of the SOC, we expect their magnitudes to be small at weak SOC. As a result, 
we expect that the ground-state configuration still has $\bm{\Phi}_0\parallel\bm{\Phi}_z$ when $g_2<0$ and 
$\bm{\Phi}_0\cdot\bm{\Phi}_z=0$ when $g_2>0$.

The mean-field equations are now given by
\begin{eqnarray} 
 0 \! \! &=& \! \! r_0\Phi_{0a}+b_1|\bm{\Phi}_0|^2\Phi_{0a}+v_1\Phi_{0a}^3+g_1|\bm{\Phi}_z|^2\Phi_{0a} 
 \nonumber \\
 \! \! & & \! \! +g_2(\bm{\Phi}_0\cdot\bm{\Phi}_z)\Phi_{za}+w\Phi_{0a}\Phi_{za}^2 \ , \label{amgl35} \\
 0 \! \! &=& \! \! r_z\Phi_{za}+b_2|\bm{\Phi}_z|^2\Phi_{za}+v_2\Phi_{za}^3+g_1|\bm{\Phi}_0|^2\Phi_{za} 
 \nonumber \\
 \! \! & & \! \! +g_2(\bm{\Phi}_0\cdot\bm{\Phi}_z)\Phi_{0a}+w\Phi_{za}\Phi_{0a}^2 \ , \label{amgl36}
\end{eqnarray}
for $a=x,y,z$. In the following, we consider the situation in which $|v_1|$, $|v_2|$, and $|w|$ are much 
smaller than $b_1$ and $b_2$. 

For the FM state, Eq. (\ref{amgl35}) reduces to
\begin{eqnarray*}
	r_0+b_1|\bm{\Phi}_0|^2+v_1\Phi_{0a}^2=0 \ .
\end{eqnarray*}
When all components of $\bm{\Phi}_0$ are nonzero, the solution is
\begin{eqnarray*}
	\Phi_{0a}^2=\frac{1}{3}|\bm{\Phi}_0|^2=-\frac{r_0}{3b_1+v_1} \ .
\end{eqnarray*}
The corresponding free energy density is
\begin{eqnarray*}
 f_{\text{FM}}=-\frac{r_0^2}{4(b_1+v_1/3)} \ .
\end{eqnarray*}
This occurs when $v_1>0$, so that $\bm{\Phi}_0$ points in the direction $[1,1,1]$ or symmetry equivalents 
under $O_h$. There are $8$ such degenerate directions. On the other hand, for $v_1<0$, 
$\bm{n}_0\equiv\bm{\Phi}_0/|\bm{\Phi}_0|=[1,0,0]$ or symmetry equivalents under $O_h$. There are $6$ such 
degenerate directions. In this case,
\begin{eqnarray*}
 f_{\text{FM}}=-\frac{r_0^2}{4(b_1+v_1)} \ .
\end{eqnarray*}
To sum up, in the FM phase, $\bm{\Phi}_0$ and $f_{\text{FM}}$ take the values
\begin{eqnarray*}
 \bm{\Phi}_0^2=-\frac{r_0}{b_{1\text{eff}}} \ , & & f_{\text{FM}}=-\frac{r_0^2}{4b_{1\text{eff}}} \ ,
\end{eqnarray*}
where $b_{1\text{eff}}=b_1+v_1/3$ and $b_1+v_1$ for $v_1>0$ and $v_1<0$, respectively.

For the AM state, Eq. (\ref{amgl36}) reduces to
\begin{eqnarray*}
	r_z+b_2|\bm{\Phi}_z|^2+v_2\Phi_{za}^2=0 \ .
\end{eqnarray*}
When all components of $\bm{\Phi}_z$ are nonzero, the solution is
\begin{eqnarray*}
	\Phi_{za}^2=\frac{1}{3}|\bm{\Phi}_z|^2=-\frac{r_z}{3b_2+v_2} \ .
\end{eqnarray*}
The corresponding free energy density is
\begin{eqnarray*}
 f_{\text{AM}}=-\frac{r_z^2}{4(b_2+v_2/3)} \ .
\end{eqnarray*}
This occurs when $v_2>0$, so that $\bm{\Phi}_z$ points in the direction $[1,1,1]$ or symmetry equivalents 
under $O_h$. On the other hand, for $v_2<0$, $\bm{n}_z\equiv\bm{\Phi}_z/|\bm{\Phi}_z|=[1,0,0]$ or symmetry 
equivalents under $O_h$. In this case, 
\begin{eqnarray*}
 f_{\text{AM}}=-\frac{r_z^2}{4(b_2+v_2)} \ .
\end{eqnarray*}
To sum up, in the AM phase, $\bm{\Phi}_z$ and $f_{\text{AM}}$ take the values
\begin{eqnarray*}
 \bm{\Phi}_z^2=-\frac{r_z}{b_{2\text{eff}}} \ , & & f_{\text{AM}}=-\frac{r_z^2}{4b_{2\text{eff}}} \ ,
\end{eqnarray*}
where $b_{2\text{eff}}=b_2+v_2/3$ and $b_2+v_2$ for $v_2>0$ and $v_2<0$, respectively.

Collecting the above results, the topology of the phase diagram at weak SOC is still given by Fig. \ref{amglf1}.
The phase boundaries are still given by straight lines, but with the slope of each line having a correction of 
$O(|v_i|,|w|)$. However, the orientations of $\bm{\Phi}_0$ and $\bm{\Phi}_z$ in the coexistence phase are not
arbitrary. Instead, the anisotropic quartic couplings will restrict them to some particular directions, similar 
to the FM and AM phases. Moreover, the coexistence region may split into more phases in some parameter regimes, 
distinguished by the distinct orientations of $\bm{\Phi}_0$. The details of these are left to App. \ref{GLsoc1}.

Let us derive the phase boundaries. First of all, the first-order transition line becomes 
$r_z=\sqrt{b_{2\text{eff}}/b_{1\text{eff}}}r_0$. Next, in the FM phase, the quadratic part of the GL function 
for $\bm{\Phi}_z$ is 
\begin{eqnarray*}
 L^{(2)}_z &=& \frac{1}{2}(r_z+gu)\bm{\Phi}_z^2+\frac{wu}{2}\sum_an_{0a}^2\Phi_{za}^2 \\
 &=& \frac{1}{2}[r_z+(g+wc_0)u]\bm{\Phi}_z^2 \ ,
\end{eqnarray*}
where $u=\Phi_0^2$ and $c_0=1/3,1,0$ for $v_1>0$; $v_1<0$ and $g_2<0$; $v_1<0<g_2$, respectively. Similarly, 
in the AM phase, the quadratic part of the GL function for $\bm{\Phi}_0$ is 
\begin{eqnarray*}
 L^{(2)}_0 &=& \frac{1}{2}(r_0+gv)\bm{\Phi}_0^2+\frac{wv}{2}\sum_an_{za}^2\Phi_{0a}^2 \\
 &=& \frac{1}{2}[r_0+(g+wc_z)v]\bm{\Phi}_0^2 \ ,
\end{eqnarray*}
where $v=\Phi_z^2$ and $c_z=1/3,1,0$ for $v_2>0$; $v_2<0$ and $g_2<0$; $v_2<0<g_2$, respectively. The phase 
boundary is obtained by setting the quadratic coefficients to be zero. Hence, the boundary line between the FM 
and C phases is given by $r_z=[(g+wc_0)/b_{1\text{eff}}]r_0$, and the one between the AM and C phases is given 
by $r_z=[b_{2\text{eff}}/(g+wc_z)]r_0$.

\subsection{\texorpdfstring{$g$-wave altermagnetism}{g-wave altermagnetism}}

For $g$-wave altermagnetism with nonzero SOC, we consider the SG $194$ with point group $P=D_{6h}$, which 
describes CrSb and MnTe. The Cr and Mn atoms form a hexagonal lattice with Wyckoff position $2a$ which has 
site symmetry $S=D_{3d}$\cite{Roig,Schiff}. Thus, we have $\Gamma_N=B_{1g}$, $\sigma_z\sim A_{2g}$, and 
$(\sigma_x,\sigma_y)\sim E_{1g}$. Since $B_{1g}\otimes A_{2g}=B_{2g}$ and $B_{1g}\otimes E_{1g}=E_{2g}$, we 
find that
\begin{eqnarray*}
 \Phi_{03}\sim A_{2g} \ , & & (\Phi_{01},\Phi_{02})\sim E_{1g} \ , \\
 \Phi_{z3}\sim B_{2g} \ , & & (\Phi_{z1},\Phi_{z2})\sim E_{2g} \ .
\end{eqnarray*}
Since
\begin{eqnarray*}
 E_{1g}\otimes E_{2g}=B_{1g}+B_{2g}+E_{1g} \ ,
\end{eqnarray*}
there is no linear coupling between $\bm{\Phi}_0$ and $\bm{\Phi}_z$. We will consider the following GL function
\begin{eqnarray}
 L &=& \frac{r_0}{2}\bm{\Phi}_0^2+\frac{r_z}{2}\bm{\Phi}_z^2+\frac{\Delta r}{2}(\Phi_{03}^2+\Phi_{z3}^2) 
 \nonumber \\
 & & +\frac{b}{4}|\bm{\Phi}_0|^4+\frac{b}{4}|\bm{\Phi}_z|^4+\frac{g_1}{2}\bm{\Phi}_0^2\bm{\Phi}_z^2 \nonumber 
 \\
 & & +\frac{g_2}{2}(\bm{\Phi}_0\cdot\bm{\Phi}_z)^2 \ , \label{amgl27}
\end{eqnarray}
where $\Delta r=0$ at zero SOC. In Eq. (\ref{amgl27}), we have neglected the anisotropic quartic invariants 
produced by nonzero SOC, but kept all the anisotropic quadratic invariants. Moreover, to simplify our analysis, 
we have taken $\Delta r_0=\Delta r=\Delta r_z$ and $b_1=b=b_2$, so that the stability conditions become
\begin{eqnarray}
 b>0 \ , & & g>-b \ . \label{amgl28}
\end{eqnarray}
This is because the main features produced by the SOC are already revealed at the quadratic order. Inclusion 
of too many parameters could obscure the physics we would like to discuss. In addition, under the assumption 
that the SOC is weak, we expect that the effects arising from the anisotropy of quartic terms can be neglected
qualitatively, as shown in Sec. \ref{nsoc1}.

When $\Delta r>0$, the states with $\Phi_{03}=0=\Phi_{z3}$ are favored energetically. That is, the ordered 
states will have the order parameters lying in the $xy$-plane. By taking $\bm{\Phi}_0=(\Phi_{01},\Phi_{02},0)$ 
and $\bm{\Phi}_z=(\Phi_{z1},\Phi_{z2},0)$ in Eq. (\ref{amgl27}), the resulting phase diagram is still given by 
Fig. \ref{amglf1}, with the in-plane order parameters in the FM, AM, and C phases. 

When $\Delta r<0$, the $\Delta r$ term energetically favors configurations which have the maximum value of 
$|\Phi_{03}|$ or $|\Phi_{z3}|$. That is, the order parameter in the ordered state tends to have a nonzero $z$ 
component. To determine the phase diagram in this region, we consider the equations $\partial L/\partial\Phi_{0a}=0$ 
and $\partial L/\partial\Phi_{za}=0$, yielding
\begin{eqnarray}
 0 \! \! &=& \! \! r_0\bm{\Phi}_{0\perp}+b|\bm{\Phi}_0|^2\bm{\Phi}_{0\perp}+g_1|\bm{\Phi}_z|^2\bm{\Phi}_{0\perp} 
 \nonumber \\
 \! \! & & \! \! +g_2(\bm{\Phi}_0\cdot\bm{\Phi}_z)\bm{\Phi}_{z\perp} \ , \label{amgl3} \\
 0 \! \! &=& \! \! r_z\bm{\Phi}_{z\perp}+b|\bm{\Phi}_z|^2\bm{\Phi}_{z\perp}+g_1|\bm{\Phi}_0|^2\bm{\Phi}_{z\perp} 
 \nonumber \\
 \! \! & & \! \! +g_2(\bm{\Phi}_0\cdot\bm{\Phi}_z)\bm{\Phi}_{0\perp} \ , \label{amgl31}
\end{eqnarray}
and
\begin{eqnarray}
 0 \! \! &=& \! \! (r_0+\Delta r)\Phi_{03}+b|\bm{\Phi}_0|^2\Phi_{03}+g_1|\bm{\Phi}_z|^2\Phi_{03} \nonumber \\
 \! \! & & \! \! +g_2(\bm{\Phi}_0\cdot\bm{\Phi}_z)\Phi_{z3} \ , \label{amgl32} \\
 0 \! \! &=& \! \! (r_z+\Delta r)\Phi_{z3}+b|\bm{\Phi}_z|^2\Phi_{z3}+g_1|\bm{\Phi}_0|^2\Phi_{z3} \nonumber \\
 \! \! & & \! \! +g_2(\bm{\Phi}_0\cdot\bm{\Phi}_z)\Phi_{03} \ , \label{amgl33}
\end{eqnarray}
where the order parameters have been decomposed as $\bm{\Phi}_0=\bm{\Phi}_{0\perp}+\Phi_{03}\hat{\bm{z}}$ and 
$\bm{\Phi}_z=\bm{\Phi}_{z\perp}+\Phi_{z3}\hat{\bm{z}}$ with 
$\hat{\bm{z}}\cdot\bm{\Phi}_{0\perp}=0=\hat{\bm{z}}\cdot\bm{\Phi}_{z\perp}$.

These equations have two types of solutions corresponding to the FM states: $\bm{\Phi}_{0\perp}=0$ and 
$\Phi_{03}\neq 0$, denoted by FM$_z$, and $\bm{\Phi}_{0\perp}\neq 0$ and $\Phi_{03}=0$, denoted by FM$_{\perp}$.
The FM$_z$ state is allowed when $r_0<-\Delta r$, and the corresponding free energy density is 
\begin{eqnarray*}
 f_{\text{FM}_z}=-\frac{(r_0+\Delta r)^2}{4b} \ .
\end{eqnarray*}
The FM$_{\perp}$ state is allowed when $r_0<0$, and the corresponding free energy density is 
\begin{eqnarray*}
 f_{\text{FM}_{\perp}}=-\frac{r_0^2}{4b} \ .
\end{eqnarray*}
For $r_0<0$, we have $f_{\text{FM}_z}<f_{\text{FM}_{\perp}}$, since $(r_0+\Delta r)^2>r_0^2$.

Similarly, these equations have two types of solutions corresponding to the AM states: $\bm{\Phi}_{z\perp}=0$ 
and $\Phi_{z3}\neq 0$, denoted by AM$_z$, and $\bm{\Phi}_{z\perp}\neq 0$ and $\Phi_{z3}=0$, denoted by AM$_{\perp}$. 
The AM$_z$ state is allowed when $r_z<-\Delta r$, and the corresponding free energy density is 
\begin{eqnarray*}
 f_{\text{AM}_z}=-\frac{(r_z+\Delta r)^2}{4b} \ .
\end{eqnarray*}
The AM$_{\perp}$ state is allowed when $r_z<0$, and the corresponding free energy density is 
\begin{eqnarray*}
 f_{\text{AM}_{\perp}}=-\frac{r_z^2}{4b} \ .
\end{eqnarray*}
For $r_z<0$, we have $f_{\text{AM}_z}<f_{\text{AM}_{\perp}}$, since $(r_z+\Delta r)^2>r_z^2$.

Let us search for solutions corresponding to the C states. The ground-state configuration depends on the sign 
of $g_2$. For $g_2<0$, the states with $\bm{\Phi}_0\parallel\bm{\Phi}_z$ are favored energetically. Let us 
write the two order parameters as $\bm{\Phi}_0=\Phi_0\bm{n}$ and $\bm{\Phi}_z=\Phi_z\bm{n}$, where $\Phi_0>0$ 
and $\bm{n}$ is a unit vector. Then, $L$ can be written as
\begin{eqnarray*}
 L &=& \frac{r_0}{2}\Phi_0^2+\frac{r_z}{2}\Phi_z^2+\frac{\Delta r}{2}(\Phi_0^2+\Phi_z^2)\cos^2{\psi} \\
 & & +\frac{b}{4}\Phi_0^4+\frac{b}{4}\Phi_z^4+\frac{g_1+g_2}{2}\Phi_0^2\Phi_z^2 \ , 
\end{eqnarray*}
where $\psi$ is the angle between $\bm{n}$ and $\hat{\bm{z}}$. It is clear that for $\Delta r<0$, the states 
with $\psi=0$ or $\pi$ are energetically favored, i.e., $\bm{n}=\pm\hat{\bm{z}}$. Hence, $L$ reduces to
\begin{eqnarray*}
 L &=& \frac{r_0+\Delta r}{2}\Phi_0^2+\frac{r_z+\Delta r}{2}\Phi_z^2+\frac{b}{4}\Phi_0^4+\frac{b}{4}\Phi_z^4 \\
 & & +\frac{g_1+g_2}{2}\Phi_0^2\Phi_z^2 \ .
\end{eqnarray*}
In this case, the phase diagram is still given by Fig. \ref{amglf1} with $r_0$ and $r_z$ replaced by $r_0+\Delta r$ 
and $r_z+\Delta r$, respectively, and $g=g_1+g_2$. Moreover, the C phase can be either a ferromagnet or a ferrimagnet.

On the other hand, for $g_2>0$, the states with $\bm{\Phi}_0\cdot\bm{\Phi}_z=0$ are favored energetically\cite{foot1}. 
There are two such configurations: (I) $\bm{\Phi}_0=\bm{\Phi}_{0\perp}$, $\bm{\Phi}_z=\Phi_{z3}\hat{\bm{z}}$ and 
(II) $\bm{\Phi}_0=\Phi_{03}\hat{\bm{z}}$, $\bm{\Phi}_z=\bm{\Phi}_{z\perp}$. That is, there are two C states, 
which will be denoted by $CI$ and $CII$. Since $\bm{\Phi}_0\cdot\bm{\Phi}_z=0$, both states describe noncollinear 
magnets. Note that since $\Delta r\neq 0$, there is no solution which has nonvanishing $\bm{\Phi}_{0\perp}$ and 
$\Phi_{03}$ simultaneously (or nonvanishing $\bm{\Phi}_{z\perp}$ and $\Phi_{z3}$), if we require 
$\bm{\Phi}_0\cdot\bm{\Phi}_z=0$.

\begin{figure}
\begin{center}
\includegraphics[width=0.99\columnwidth]{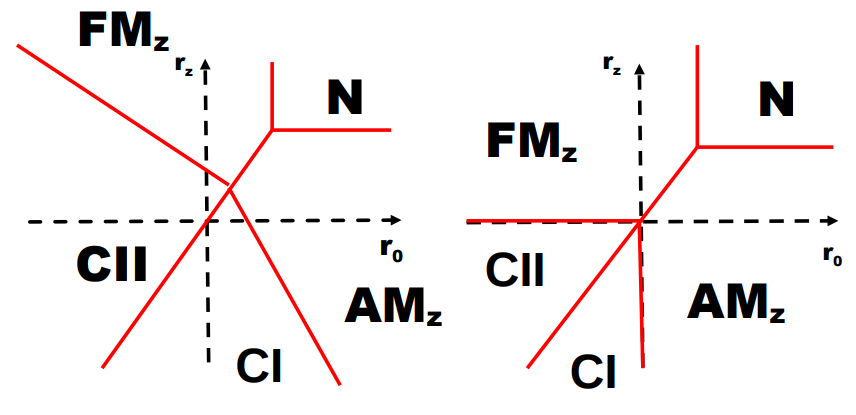}
\includegraphics[width=0.99\columnwidth]{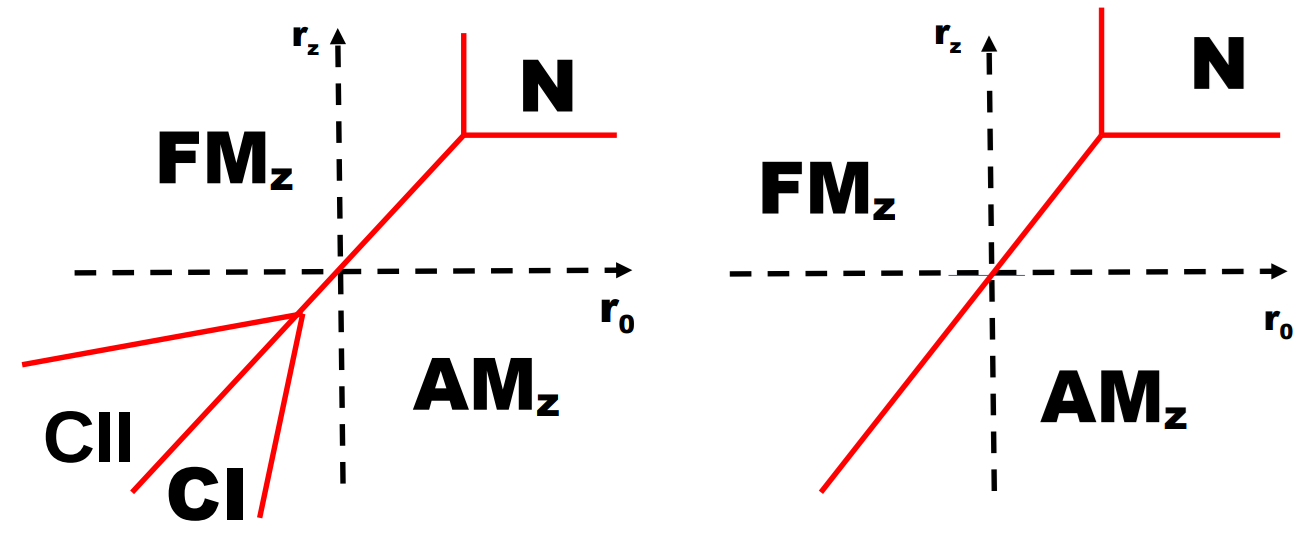}
\caption{The phase diagram at weak finite SOC with $\Delta r<0<g_2$ for $-b<g_1<0$ (upper left), $g_1=0$ (upper 
right), $0<g_1<b$ (lower left), and $g_1>b$ (lower right). The solid and dashed lines correspond to the 
phase boundaries and the coordinate axes, respectively. N denotes the normal state, FM$_z$ denotes the FM state 
with $\bm{\Phi}_0$ pointing in the $z$ direction, AM$_z$ denotes the AM state with $\bm{\Phi}_z$ pointing in 
the $z$ direction, and CI, CII denote distinct noncollinear magnets. The transitions between the FM$_z$ and CII 
phases and between the AM$_z$ and CI phases are of the second order. In contrast, the transitions between the 
CI and CII phases and between the FM$_z$ and AM$_z$ phases are of the first order.} 
\label{amglf12}
\end{center}
\end{figure}

By comparing the free energy densities of the four ordered states in their allowed regions, we obtain the phase 
diagram with $\Delta r<0<g_2$ as shown in Fig. \ref{amglf12}. Note that the tetracritical point in the case of
$-b<g_1<b$ at zero SOC splits into a bicritical and a tetracritical point. Since the values of the order 
parameters $\bm{\Phi}_0$ and $\bm{\Phi}_z$ change continuously across the phase boundary, the transitions 
between the FM$_z$ and CII phases and the one between the AM$_z$ and CI phases are of the second order. On the 
other hand, the transitions between the CI and CII phases and the one between the FM$_z$ and AM$_z$ phases are 
of the first order. In this case, the main effect of a finite SOC is to split the original noncollinear magnet 
at zero SOC into two distinct noncollinear magnets. For the details of the GL analysis, one can consult App. 
\ref{GLsoc}.

The splitting of the C phase at $\Delta r<0<g_2$ can be understood by treating the $\Delta r$ term as a 
perturbation. When $\Delta r=0$, the ground state at $g_2>0$ has the property $\bm{\Phi}_0\cdot\bm{\Phi}_z=0$. 
We write the two order parameters as
\begin{eqnarray*}
 \bm{\Phi}_{\mu}=\Phi_{\mu}\bm{n}_{\mu} \ ,
\end{eqnarray*}
where $\Phi_{\mu}=|\bm{\Phi}_{\mu}|$ and the two unit vectors $\bm{n}_0$ and $\bm{n}_z$ are perpendicular to 
each other. Let $\theta$ be the angle between $\bm{n}_0$ and $\hat{\bm{z}}$. Then, we have
\begin{eqnarray*}
 \bm{n}_0\cdot\hat{\bm{z}}=\cos{\theta} \ , & & \bm{n}_z\cdot\hat{\bm{z}}=\cos{(\theta\pm\pi/2)}=\mp\sin{\theta} 
 \ ,
\end{eqnarray*}
where the upper and lower signs in the second relation correspond to $0\leq\theta\leq\pi/2$ and 
$\pi/2<\theta\leq\pi$, respectively. Thus, the $\Delta r$ term in the GL function $L$ can be written as
\begin{eqnarray*}
 L_{\Delta r} &=& \frac{\Delta r}{2} \! \left(\Phi_0^2\cos^2{\theta}+\Phi_z^2\sin^2{\theta}\right) \\
 &=& \frac{\Delta r}{2}\Phi_0^2+\frac{|\Delta r|}{2} \! \left(\Phi_0^2-\Phi_z^2\right) \! \sin^2{\theta} \\
 &=& \frac{\Delta r}{2}\Phi_0^2+\frac{g_1+b}{2(b^2-g_1^2)}|\Delta r|(r_z-r_0)\sin^2{\theta} \ .
\end{eqnarray*}
In the last equality, we have used Eq. (\ref{amgl16}). For $|g_1|<b$, $L_{\Delta r}$ favors $\theta=0$ or $\pi$ 
when $r_z>r_0$ and $\theta=\pi/2$ when $r_z<r_0$. When $\theta=0$ or $\pi$, $\bm{\Phi}_0=\Phi_{03}\hat{\bm{z}}$ 
and $\bm{\Phi}_z=\bm{\Phi}_{z\perp}$, corresponding to the CII phase. On the other hand, when $\theta=\pi/2$, 
$\bm{\Phi}_0=\bm{\Phi}_{0\perp}$ and $\bm{\Phi}_z=\Phi_{z3}\hat{\bm{z}}$, corresponding to the CI phase. Hence, 
the region of coexistence is split into two phases: the CI phase at $r_z<r_0$ and the CII phase at $r_z>r_0$. 
Of course, the actual phase boundaries between the two phases and other phases must be determined by including 
the quartic terms.

The above analysis is based on the assumption that the $\Delta r$ term can be treated as a perturbation, since 
the strength of SOC is weak. However, this assumption fails near the phase boundary where the difference in the 
free energy densities of two competing phases is comparable to the SOC energy. Hence, the phase diagram shown 
in Fig. \ref{amglf12} is inaccurate in the region around the line $r_z=r_0$. This can also be understood from 
the competition between the $\Delta r$ and $g_2$ terms. The former favors the situation in which both 
$\Phi_{03},\Phi_{z3}\neq 0$, while the latter requires that $\bm{\Phi}_0\cdot\bm{\Phi}_z=0$. Both conditions 
cannot be satisfied simultaneously as we have discussed before, leading to a kind of frustration.

We first show that in the coexistence phase, $\bm{\Phi}_0$, $\bm{\Phi}_z$, and the $z$-axis lie in the same 
plane. To proceed, we write $\bm{\Phi}_0$ and $\bm{\Phi}_z$ as
\begin{eqnarray*}
 \bm{\Phi}_0 &=& |\bm{\Phi}_0|(\sin{\alpha}\cos{\phi_0},\sin{\alpha}\sin{\phi_0},\cos{\alpha}) \ , \\
 \bm{\Phi}_z &=& |\bm{\Phi}_z|(\sin{\beta}\cos{\phi_z},\sin{\beta}\sin{\phi_z},\cos{\beta}) \ ,
\end{eqnarray*}
Then, the term in the GL function $L$ [Eq. (\ref{amgl27})] depending on $\phi_0$ and $\phi_z$ is of the form
\begin{eqnarray*}
 L^{\prime}=\frac{g_2}{2}uvd^2 \ ,
\end{eqnarray*}
where $u=\bm{\Phi}_0^2$, $v=\bm{\Phi}_z^2$, and
\begin{eqnarray*}
 d=\sin{\alpha}\sin{\beta}\cos{(\phi_0-\phi_z)}+\cos{\alpha}\cos{\beta} \ .
\end{eqnarray*}
Hence, for the coexistence state ($u,v\neq 0$), we have
\begin{eqnarray*}
 \frac{\partial L^{\prime}}{\partial\phi_{0(z)}}=0\Rightarrow d\sin{\alpha}\sin{\beta}\sin{(\phi_0-\phi_z)}=0 
 \ ,
\end{eqnarray*}
which leads to (a) $d=0$, (b) $\sin{\alpha}=0$, (c) $\sin{\beta}=0$, and (d) $\sin{(\phi_0-\phi_z)}=0$. Since
$\bm{\Phi}_0\cdot\bm{\Phi}_z=uvd$, case (a) corresponds to the CI and CII states, not the frustrated state we 
are searching for. Case (b) indicates that $\bm{\Phi}_0$ is parallel to the $z$-axis and case (c) indicates 
that $\bm{\Phi}_z$ is parallel to the $z$-axis. Both situations are trivially consistent with our claim. The 
only nontrivial case is (d) whose solutions are $\phi_z-\phi_0=0,\pi$. Both imply that $\bm{\Phi}_0$, 
$\bm{\Phi}_z$, and the $z$-axis lie in the same plane. This completes our proof.

\begin{figure}
\begin{center}
\includegraphics[width=0.99\columnwidth]{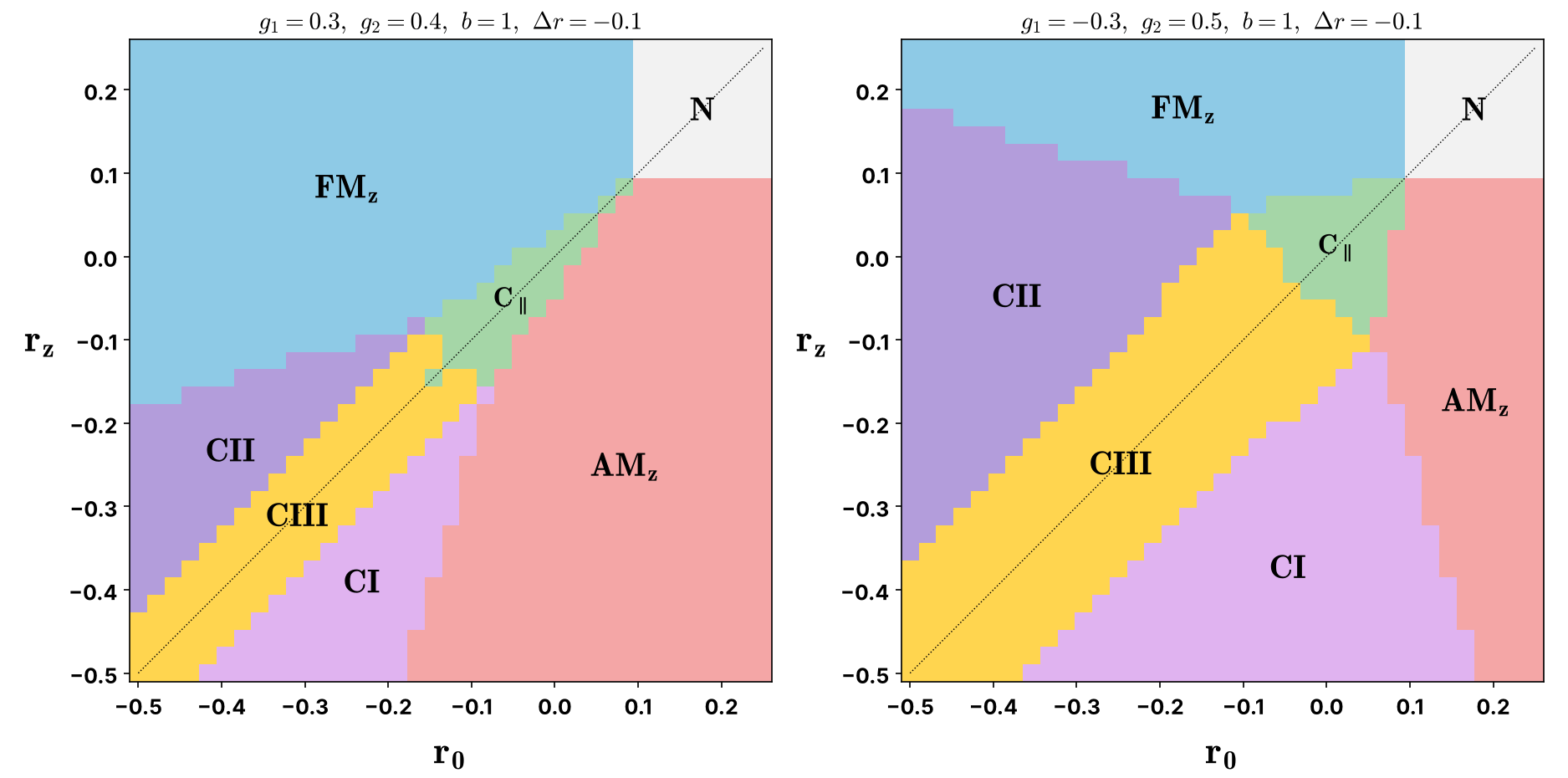}
\caption{The phase diagram for the $g$-wave case at weak finite SOC near the line $r_z=r_0$ with $\Delta r<0<g_2$ 
and $|g_1+g_2|<b$. The values of the parameters we take are $b=1$, $\Delta r=-0.1$, $(g_1,g_2)=(0.3,0.4)$ (left), 
and $(g_1,g_2)=(-0.3,0.5)$ (right). The CIII phase denotes the coexistence region of the FM and AM orders with 
$\bm{\Phi}_z\cdot\bm{\Phi}_0\neq 0$, which is also a kind of noncollinear magnets. The C$_{\parallel}$ phase 
denotes the coexistence region of the FM and AM orders with both $\bm{\Phi}_0$ and $\bm{\Phi}_z$ parallel to 
the $z$-axis, which can be either a ferromagnet or a ferrimagnet. Both regions have a width of $O(|\Delta r|)$. 
When $g_1+g_2>b$, the C$_{\parallel}$ and CIII phases shrink to the line $r_z=r_0$ and the resulting phase 
diagram becomes the one shown in Fig. \ref{amglf12}.} 
\label{amglf13}
\end{center}
\end{figure}

By means of the azimuthal symmetry of the GL function $L$ [Eq. (\ref{amgl27})], we may take $\bm{\Phi}_0$ and 
$\bm{\Phi}_z$ to lie in the $xz$-plane, i.e., $\phi_0=0$ and $\phi_z=0$ or $\pi$. Furthermore, since $L$ is 
invariant under rotation about the $x$-axis by an angle $\pi$, we may choose the $z$-axis such that 
$0\leq\alpha\leq\pi/2$. It turns out that there may be two additional coexistence phases near the line $r_z=r_0$ 
of width $O(|\Delta r|)$. The first one is the phase with $\bm{\Phi}_z\cdot\bm{\Phi}_0\neq 0$, dubbed as the 
CIII phase. On the line $r_z=r_0$, it is characterized by
\begin{eqnarray}
 \bm{\Phi}_0 &=& \sqrt{u}(\sin{\alpha},0,\cos{\alpha}) \ , \nonumber \\
 \bm{\Phi}_z &=& \sqrt{u}(-\sin{\alpha},0,\cos{\alpha}) \ , \label{amgle16}
\end{eqnarray}
where $u=\bm{\Phi}_0^2$ and 
\begin{equation}
 \cos{(2\alpha)}=\frac{|\Delta r|}{2g_2u} \ . \label{amgle1}
\end{equation}
When $|\Delta r|\ll 2g_2u$, we have $\alpha\approx(\pi/4)^-$. On the line $r_z=r=r_0$, this phase exists only 
in the parameter regime
\begin{eqnarray}
 b+g_1>0 \ , & & g_1+g_2<b \ , \label{amgle15}
\end{eqnarray}
and $r<r_c$ where $r_c=|\Delta r|[1-(b+g_1)/g_2]/2$. The second phase is the coexistence of the FM$_z$ and 
AM$_z$ states, which will be denoted by $C_{\parallel}$. On the line $r_z=r=r_0$, the $C_{\parallel}$ phase 
exists in the parameter regime
\begin{eqnarray}
 r_c<r<|\Delta r| \ , & & |g_1+g_2|<b \ . \label{amgle13}
\end{eqnarray}
The details are left to App. \ref{GLsoc2}.

To sum up, in most cases, the topology of the phase diagram is similar to Fig. \ref{amglf1}. However, the 
presence of SOC selects the preferred directions of the order parameters. For example, when $\Delta r>0$, the 
order parameters are perpendicular to the $z$-axis, while for $\Delta r<0$, the FM and AM phases at zero SOC 
become the FM$_z$ and AM$_z$ phases, respectively. Moreover, for $\Delta r<0$, the bicritical and tetracritical 
points are shifted from $(r_0,r_z)=(0,0)$ to the one $(r_0,r_z)=(|\Delta r|,|\Delta r|)$. When the mixed quartic 
coupling $g_2>0$, the C phase is split into two distinct noncollinear magnets and the tetracritical points for 
$-b<g_1<b$ splits into a bicritical and a tetracritical point, as shown in Fig. \ref{amglf12}. Moreover, when 
the quartic couplings satisfy the condition $|g_1+g_2|<b$, two more coexistence phases exist near the line 
$r_z=r_0$ with a width of $O(|\Delta r|)$, as illustrated in Fig. \ref{amglf13}.

\subsection{\texorpdfstring{$d$-wave altermagnetism}{d-wave altermagnetism}}

For $d$-wave altermagnetism with nonzero SOC, we consider the SG $136$ with $P=D_{4h}$ and $S=D_{2h}$\cite{Roig,Schiff}. 
Thus, $\Gamma_N=B_{2g}$, $\sigma_z\sim A_{2g}$, and $(\sigma_x,\sigma_y)\sim E_g$. Since $B_{2g}\otimes A_{2g}=B_{1g}$ 
and $B_{2g}\otimes E_g=E_g$, we have
\begin{eqnarray*}
 \Phi_{03}\sim A_{2g} \ , & & (\Phi_{01},\Phi_{02})\sim E_g \ , \\
 \Phi_{z3}\sim B_{1g} \ , & & (\Phi_{z2},\Phi_{z1})\sim E_g \ .
\end{eqnarray*}
Since both $\bm{\Phi}_0$ and $\bm{\Phi}_z$ are odd under time reversal, each term of the GL function must 
contain an even number of the components of $\bm{\Phi}_0$ and $\bm{\Phi}_z$. For simplicity, we consider the 
following GL function
\begin{eqnarray}
 L &=& \frac{r_0}{2}\bm{\Phi}_0^2+\frac{r_z}{2}\bm{\Phi}_z^2+\frac{\Delta r}{2}(\Phi_{03}^2+\Phi_{z3}^2) 
 \nonumber \\
 & & +\delta(\Phi_{01}\Phi_{z2}+\Phi_{02}\Phi_{z1})+\frac{b_1}{4}|\bm{\Phi}_0|^4+\frac{b_2}{4}|\bm{\Phi}_z|^4
 \nonumber \\
 & & +\frac{g_1}{2}\bm{\Phi}_0^2\bm{\Phi}_z^2+\frac{g_2}{2}(\bm{\Phi}_0\cdot\bm{\Phi}_z)^2 \ , \label{amgl4}
\end{eqnarray}
where $\Delta r=0=\delta$ at zero SOC. Again, we have neglected the anisotropic quartic invariants produced by 
nonzero SOC, but kept all the anisotropic quadratic invariants.

Due to the linear coupling between $\bm{\Phi}_{0\perp}$ and $\bm{\Phi}_{z\perp}$, $\bm{\Phi}_{0\perp}\neq 0$
implies $\bm{\Phi}_{z\perp}\neq 0$ and vice versa. The quadratic terms in $L$ can be diagonalized, yielding
\begin{eqnarray*}
 L_2=\frac{r_+}{2}\bm{\Phi}_+^2+\frac{r_-}{2}\bm{\Phi}_-^2+\frac{r_0+\Delta r}{2}\Phi_{03}^2
 +\frac{r_z+\Delta r}{2}\Phi_{z3}^2 \ ,
\end{eqnarray*}
where 
\begin{eqnarray*}
 r_{\pm}=\frac{r_0+r_z}{2}\pm\sqrt{\! \left(\frac{r_0-r_z}{2}\right)^{\! 2} \! +\delta^2} ,
\end{eqnarray*}
and $\bm{\Phi}_{\pm}=(\Phi_{\pm 1},\Phi_{\pm 2},0)^t$ with
\begin{eqnarray*}
 \Phi_{+1} &=& \frac{1}{\mathcal{N}_+}[\delta\Phi_{01}+(r_+-r_0)\Phi_{z2}] \ , \\
 \Phi_{+2} &=& \frac{1}{\mathcal{N}_+}[\delta\Phi_{02}+(r_+-r_0)\Phi_{z1}] \ ,
\end{eqnarray*}
and
\begin{eqnarray*}
 \Phi_{-1} &=& \frac{1}{\mathcal{N}_-}[(r_--r_z)\Phi_{01}+\delta\Phi_{z2}] \ , \\
 \Phi_{-2} &=& \frac{1}{\mathcal{N}_-}[(r_--r_z)\Phi_{02}+\delta\Phi_{z1}] \ .
\end{eqnarray*}
Hence, there are four possible ordered states: (a) the FM$_z$ state with only $\Phi_{03}\neq 0$, which can 
occur when $r_0<-\Delta r$, (b) the AM$_z$ state with only $\Phi_{z3}\neq 0$, which can occur when $r_z<-\Delta r$, 
(c) the M$_+$ state with only $\bm{\Phi}_+\neq 0$, which can occur when $r_+<0$, and (d) the M$_-$ state with 
only $\bm{\Phi}_-\neq 0$, which can occur when $r_-<0$. 

Both the M$_+$ and M$_-$ states themselves may describe collinear or noncollinear magnets, depending on the 
neglected quartic couplings. This can be understood as follows. For instance, in the pure $M_+$ phase (the 
phase with $\bm{\Phi}_+\neq 0$ and $\bm{\Phi}_-=0$), we may write $\bm{\Phi}_0=(p,q,0)$ and 
$\bm{\Phi}_z=\bar{k}(q,p,0)$, where $\bar{k}=(r_z-r_-)/\delta$. Since 
$\bm{\Phi}_0\times\bm{\Phi}_z=\bar{k}(p^2-q^2)\hat{\bm{z}}$, we conclude that the pure $M_+$ state is a collinear 
magnet when $q=\pm p$; otherwise it is a noncollinear magnet. By taking into account the quartic couplings, 
there may be regions with the coexistence of multiple ordered phases. Moreover, the values of $p$ and $q$ will 
be fixed by the quartic couplings.

\section{Conclusions and discussions}
\label{sec:conclusions}

In this work, we have developed a symmetry-based GL description of the nonlinear competition between uniform 
FM and orbital-staggered AM orders in itinerant two-orbital systems. The main physical result is that the 
instability of a PM state need not determine the magnetic structure selected after ordering. The effective 
mixed quartic coupling $g$ ($g=g_1$ for $g_2>0$ and $g=g_1+g_2$ for $g_2<0$) controls whether the FM and AM 
orders exclude one another across a first-order boundary or form an intermediate coexistence region, while the 
angular coupling (the $g_2$ term) selects the structure of that region. In particular, the perpendicular FM 
and AM vector order parameters produce noncollinear sublattice moments, whereas the parallel ones produce 
collinear and generally unequal sublattice moments, which can have ferromagnetic- or ferrimagnetic-like 
character. These possibilities arise even without SOC. An attractive mixed interaction can also induce a 
secondary order whose bare quadratic coefficient has not yet changed sign. Thus, beyond the ordering tendencies 
encoded in the quadratic response, nonlinear couplings provide an energetic mechanism for selecting distinct 
magnetic structures, and thus changing the topology of the phase diagram. 

The bicritical and tetracritical phase-diagram structures for two coupled order parameters have been well 
established before\cite{Landau,Bruce,Fisher}, as has the symmetry-based Landau theory of
altermagnetism\cite{McClarty,Schiff}. In addition to revealing the fact that the isolated-channel susceptibility 
criteria are insufficient to determine the topology of the phase diagram, our study in this work further 
provides the following new contributions. (i) Within the context of the competition between the FM and AM orders, 
we indicate that the coexistence phase actually describes a ferromagnet, a ferrimagnet, or a noncollinear magnet, 
depending on the sign of the mixed angular coupling $g_2$. (ii) Within the mean-field theory, we derive the GL 
coefficients through quartic orders in terms of electronic response functions [Eqs. (\ref{amgl21}) -- (\ref{amgl56})]. 
This connects the topology of the FM--AM phase diagram and the relative orientation of the two vector order 
parameters to the microscopic response of the itinerant electrons. It suggests that the former is not solely 
determined by the Fermi-surface contribution. The band structure inside the Fermi sea may affect the results. 
Moreover, once the band structure is given, one can determine the possible ground state through these expressions. 
(iii) Since the SOC is always present in real materials, we investigate the effects of a weak SOC on the topology 
of the phase diagram. In the $g$-wave case, a weak SOC can split the coexistence region into two distinct phases 
(the CI and CII phases), for suitable values of quadratic and quartic couplings. In the $i$-wave case, a weak SOC 
induces quartic anisotropies that generally preserve the phase-diagram topology, whereas in the $d$-wave case it 
permits quadratic mixing of the in-plane FM and AM components.

We note that altermagnetism can also be produced through the Pomeranchuk instability in the even-wave spin channel\cite{Wu,Wu2,Yuan}. In particular, the $\alpha$ phase in that context and the $d$-wave AM phase belong 
to the same symmetry class, which can be seen by turning on a weak periodic potential in the former\cite{Yuan2}.
One may also study the competition between the FM and AM instabilities within this context by incorporating the
interactions in the $l=0$ and $l=2$ spin channels only. In the absence of SOC, the topology of the resulting 
phase diagram restricted to the parameter regime allowing the $\alpha$ phase is identical to Fig. \ref{amglf1}\cite{Lee}.

Our aim is not to determine the complete phase diagram of the microscopic model described by Eqs. (\ref{mih14}) 
and (\ref{amh18}) quantitatively. Rather, we focus on establishing the possible topologies of the FM-AM phase 
diagram near the point $(r_0,r_z)=(0,0)$, assuming that the quadratic coefficients in the GL function associated 
with other competing orders remain positive and sufficiently large. In the present approach, the fluctuations 
of the order parameters are neglected. Furthermore, the underlying assumption of the GL approach is that the free 
energy is an analytic function of the order parameters. In itinerant electron systems, there may exist other 
soft modes which make this assumption fail. In the clean and disordered cases, these soft modes are the 
particle-hole excitations in the spin channel and diffusive modes, respectively, which may turn the phase 
transitions into first-order ones\cite{Belitz}. Given the forms of the hopping coefficients $t_x(\bm{k})$ and 
$t_z(\bm{k})$ and the filling fraction $\nu$, one way to include the fluctuation effects and map out a more 
complete phase diagram may be to employ the multiorbital multichannel fluctuating field theory developed recently 
in Ref. \onlinecite{Torchia}. Then, our Landau parameters $f_{\mu}$ and $f_{\mu}^c$ become the stiffness in that 
theory. However, near the phase boundaries, finite-size effects in numerical calculations will affect the actual 
locations and may miss the possible coexistence phases allowed by symmetries. In this respect, a GL analysis 
such as the one adopted by the present work may help. Besides, a calculation taking into account the soft modes 
mentioned above is warranted to clarify their effects on the topology of the phase diagram and the nature of the 
involved transitions. These extensions are left for future studies.

\begin{acknowledgments}
 Y.W. Lee would like to thank M.F. Yang for fruitful discussions that partially motivated the present work. Y.L. 
 Lee would like to thank M. Roig for discussions on Ref. \onlinecite{Roig} and Z. Pan for discussions on Ref. 
 \onlinecite{Yuan2}. 
 
 \textit{Use of AI tools}: The authors also acknowledge the use of Claude (Sonnet 5.5, Anthropic) for verifying 
 calculations, producing Figs. \ref{amglf13} -- \ref{amglf14}, and refining the grammar and language of the 
 manuscript. All AI-assisted content was independently checked and revised by the authors, who remain solely 
 responsible for any errors or omissions.
\end{acknowledgments}

\appendix
\section{Landau parameters within the Hartree-Fock approximation}
\label{LL}

Since the operators in $H_S$ are not those appearing in $H_{\text{int}}$, we first rewrite $\mathcal{H}_j$ in 
terms of the operators which behave like tensors under the orbital and spin transformations. These operators 
are
\begin{eqnarray*}
 \hat{N}_j=c^{\dagger}_jc_j \ , & & \bm{T}_j=c^{\dagger}_j\bm{\tau}c_j \ ,
\end{eqnarray*}
and
\begin{eqnarray*}
 \bm{O}_{\mu}(j)=\frac{1}{N} \! \sum_{\bm{q}}e^{i\bm{q}\cdot\bm{R}_j}\bm{O}_{\mu}(\bm{q})=c^{\dagger}_j
 \tau_{\mu}\otimes\bm{\sigma}c_j \ ,
\end{eqnarray*}
where $c_j=\frac{1}{\sqrt{N}}\sum_{\bm{k}}e^{i\bm{k}\cdot\bm{R}_j}c_{\bm{k}}$. $\hat{N}_j$ and $\bm{T}_j$ are 
the number and orbital operators on site $j$. These operators are not independent of each other. They satisfy
the identities:
\begin{eqnarray}
 2\hat{N}^2+\bm{T}^2+\bm{O}_0^2 &=& 8\hat{N} \ , \nonumber \\
 \hat{N}^2+2T_z^2-T_x^2-T_y^2+\bm{O}_z^2 &=& 4\hat{N} \ , \nonumber \\
 \hat{N}^2-T_z^2+2T_x^2-T_y^2+\bm{O}_x^2 &=& 4\hat{N} \ , \nonumber \\
 \hat{N}^2-T_z^2-T_x^2+2T_y^2+\bm{O}_y^2 &=& 4\hat{N} \ , \label{amh21}
\end{eqnarray}
where we have dropped the site index. Due to the four constraints in Eq. (\ref{amh21}), among the $8$ operators 
$\hat{N}^2$, $T_a^2$ with $a=x,y,z$, $\bm{O}_0^2$, and $\bm{O}_a^2$ with $a=x,y,z$, only four of them are 
independent. For our purpose, we choose these independent operators to be $\bm{O}_0^2$, and $\bm{O}_a^2$ with 
$a=x,y,z$. 

In terms of these operators, we may rewrite $\mathcal{H}_j$ as
\begin{equation}
 \mathcal{H}_j=\mathcal{H}^s_j+\delta\mu\hat{N}_j \ , \label{amh2}
\end{equation}
where $\delta\mu$ denotes the shift in the chemical potential and
\begin{eqnarray*}
 \mathcal{H}^s_j=\! \sum_{\mu}\frac{g_{\mu}}{2\bar{v}}[\bm{O}_{\mu}(j)]^2
 +\frac{\tilde{g}}{\bar{v}}[\bm{O}_0(j)\cdot\bm{O}_x(j)+\mathrm{H.c.}] \ ,
\end{eqnarray*}
with $g_{\mu}$ and $\tilde{g}$ being constants. Equation (\ref{amh2}) is a generalized Fierz identity. By 
writing $\bm{O}_{\mu}$ as linear combinations of the operators in $\mathcal{H}_j$, one may find $\tilde{g}=0$,
\begin{eqnarray}
 g_0 &=& -\frac{\bar{v}}{6}(U-U^{\prime}+2J_X) \ , \nonumber \\
 g_z &=& -\frac{\bar{v}}{6}(U+U^{\prime}-2J_X) \ , \label{amh22}
\end{eqnarray}
\begin{eqnarray}
 g_x &=& -\frac{\bar{v}}{6}(2U^{\prime}-J_X+J_P) \ , \nonumber \\
 g_y &=& -\frac{\bar{v}}{6}(2U^{\prime}-J_X-J_P) \ , \label{amh23}
\end{eqnarray}
and
\begin{eqnarray*}
 \delta\mu=\frac{3}{2\bar{v}}\! \sum_{\mu}g_{\mu}=\frac{J_X-U-2U^{\prime}}{2} \ .
\end{eqnarray*}

The Landau parameters are defined by the interaction energy between quasiparticles per site, which can be 
written as
\begin{eqnarray*}
 E_{\text{int}} &=& \frac{f^c_0}{2\bar{v}}\langle\hat{N}\rangle^2+\! \sum_a\frac{f^c_a}{2\bar{v}}
 \langle T_a\rangle^2+\! \sum_{\mu}\frac{f_{\mu}}{2\bar{v}}|\langle\bm{O}_{\mu}\rangle|^2 \\
 & & +\! \left[\frac{\tilde{f}}{\bar{v}}\langle\bm{O}_0\rangle\cdot\langle\bm{O}_x\rangle+\frac{\tilde{f}^c}
 {\bar{v}}\langle\hat{N}\rangle\langle T_x\rangle+\mathrm{C.c.}\right] ,
\end{eqnarray*}
in the present case, where $f^c_{\mu}$ and $\tilde{f}^c$ are Landau parameters in the charge channel. Now we 
calculate this energy in terms of $\mathcal{H}_j^s$ within the Hartree-Fock approximation. This can be done 
as follows. For simplicity, we will drop the site index $j$.

To proceed, we introduce the $4\times 4$ matrix $\hat{G}_{ab}\equiv\langle c^{\dagger}_bc_a\rangle$ where 
$a,b=(m,\sigma)$. The $4\times 4$ matrix $\hat{G}$ can be expanded by the $16$ $\Gamma$ matrices 
$\Gamma_X=\tau_{\mu}\otimes\sigma_r$ as
\begin{eqnarray*}
 \hat{G}=\frac{1}{4} \! \sum_X\langle O_X\rangle\Gamma_X \ ,
\end{eqnarray*}
where $X=(\mu,r)$ and $\mu,r=0,x,y,z$. Since $\text{tr}(\Gamma_X\Gamma_Y)=4\delta_{XY}$, we have
\begin{eqnarray*}
 \langle O_X\rangle=\text{tr}[\Gamma_X\hat{G}]=\langle c^{\dagger}\Gamma_Xc\rangle=\begin{cases}
		\hat{N} & X=(0,0) \\
		T_a & X=(a,0) \\
		(O_0)_a & X=(0,a) \\
		(O_a)_b & X=(a,b)
	\end{cases} ,
\end{eqnarray*}
with $a,b=x,y,z$.

By means of Wick's theorem and noting that $\Gamma_X^2=1$ and $\text{tr}[\hat{G}]=\langle\hat{N}\rangle$, we 
obtain
\begin{eqnarray*}
 \langle O_XO_X\rangle=\langle\hat{N}\rangle+(\text{tr}[\Gamma_X\hat{G}])^2-\text{tr}[\Gamma_X\hat{G}\Gamma_X\hat{G}] 
 \ . 
\end{eqnarray*}
The first, second, and last terms in the above equation correspond to the normal ordering, Hartree, and Fock 
terms, respectively. This equation leads to
\begin{widetext}
\begin{eqnarray}
	\langle\bm{O}_0^2\rangle &=& 3\langle\hat{N}\rangle+\frac{5}{4}|\langle\bm{O}_0\rangle|^2-\frac{3}{4} \! 
	\left[\langle\hat{N}\rangle^2+|\langle\bm{T}\rangle|^2\right] \! +\frac{1}{4}\sum_a|\langle\bm{O}_a\rangle|^2 
	\ , \nonumber \\
	\langle\bm{O}_x^2\rangle &=& 3\langle\hat{N}\rangle+\frac{5}{4}|\langle\bm{O}_x\rangle|^2-\frac{3}{4}
	\langle\hat{N}\rangle^2+\frac{1}{4}|\langle\bm{O}_0\rangle|^2-\frac{3}{4} \! \left[\langle T_x\rangle^2
	-\langle T_y\rangle^2-\langle T_z\rangle^2\right] \! -\frac{1}{4} \! \left[|\langle\bm{O}_y\rangle|^2
	+|\langle\bm{O}_z\rangle|^2\right] , \nonumber \\
	\langle\bm{O}_y^2\rangle &=& 3\langle\hat{N}\rangle+\frac{5}{4}|\langle\bm{O}_y\rangle|^2-\frac{3}{4}
	\langle\hat{N}\rangle^2+\frac{1}{4}|\langle\bm{O}_0\rangle|^2-\frac{3}{4} \! \left[\langle T_y\rangle^2
	-\langle T_z\rangle^2-\langle T_x\rangle^2\right] \! -\frac{1}{4} \! \left[|\langle\bm{O}_z\rangle|^2
	+|\langle\bm{O}_x\rangle|^2\right] , \nonumber \\
	\langle\bm{O}_z^2\rangle &=& 3\langle\hat{N}\rangle+\frac{5}{4}|\langle\bm{O}_z\rangle|^2-\frac{3}{4}
	\langle\hat{N}\rangle^2+\frac{1}{4}|\langle\bm{O}_0\rangle|^2 -\frac{3}{4} \! \left[\langle T_z\rangle^2
	-\langle T_x\rangle^2-\langle T_y\rangle^2\right] \! -\frac{1}{4} \! \left[|\langle\bm{O}_x\rangle|^2
	+|\langle\bm{O}_y\rangle|^2\right] . \label{amh28}
\end{eqnarray}
In terms of Eq. (\ref{amh28}), the quadratic part of the Hartree-Fock energy $E_{\text{HF}}$ is given by
\begin{eqnarray*}
 E^{(2)}_{\text{HF}} &=& -\frac{3}{8\bar{v}} \! \left(\sum_{\mu}g_{\mu}\right) \! \langle\hat{N}\rangle^2
 -\frac{3}{8\bar{v}}(g_0+g_x-g_y-g_z)\langle T_x\rangle^2-\frac{3}{8\bar{v}}(g_0-g_x+g_y-g_z)\langle T_y\rangle^2 
 \\
 & & -\frac{3}{8\bar{v}}(g_0-g_x-g_y+g_z)\langle T_z\rangle^2+\frac{1}{8\bar{v}}(5g_0+g_x+g_y+g_z)
 |\langle\bm{O}_0\rangle|^2+\frac{1}{8\bar{v}}(g_0+5g_x-g_y-g_z)|\langle\bm{O}_x\rangle|^2 \\
 & & +\frac{1}{8\bar{v}}(g_0-g_x+5g_y-g_z)|\langle\bm{O}_y\rangle|^2+\frac{1}{8\bar{v}}(g_0-g_x-g_y+5g_z)
 |\langle\bm{O}_z\rangle|^2 \ .
\end{eqnarray*}
\end{widetext}

Setting $E_{\text{int}}=E^{(2)}_{\text{HF}}$, we find that $\tilde{f}=0=\tilde{f}^c$,
\begin{eqnarray*}
 f^c_0 &=& -\frac{3}{4} \! \left(\sum_{\mu}g_{\mu}\right) , \\
 f^c_z &=& -\frac{3}{4}(g_0-g_x-g_y+g_z) \ ,
\end{eqnarray*}
\begin{eqnarray*}
 f^c_x &=& -\frac{3}{4}(g_0+g_x-g_y-g_z) \ , \\
 f^c_y &=& -\frac{3}{4}(g_0-g_x+g_y-g_z) \ ,
\end{eqnarray*}
and
\begin{eqnarray*}
 f_0=\frac{5g_0+g_x+g_y+g_z}{4} \ , \! \! & & \! \! f_x=\frac{g_0+5g_x-g_y-g_z}{4} \ , \\
 f_y=\frac{g_0-g_x+5g_y-g_z}{4} \ , \! \! & & \! \! f_z=\frac{g_0-g_x-g_y+5g_z}{4} \ .
\end{eqnarray*}
Substituting the values of $g_{\mu}$ in Eqs. (\ref{amh22}) and (\ref{amh23}), we obtain Eq. (\ref{amh26}) and
\begin{eqnarray}
 f^c_0 &=& \frac{\bar{v}}{4}(U+2U^{\prime}-J_X) \ , \nonumber \\
 f^c_z &=& \frac{\bar{v}}{4}(U-2U^{\prime}+J_X) \ , \label{amh27}
\end{eqnarray}
\begin{eqnarray}
 f^c_x &=& \frac{\bar{v}}{4}(2J_X-2U^{\prime}+J_P) \ , \nonumber \\
 f^c_y &=& \frac{\bar{v}}{4}(2J_X-2U^{\prime}-J_P) \ . \label{amh271}	
\end{eqnarray}
Note that when taking $J_X=J=J_P$ and $U^{\prime}=U-2J$, our results are identical to the stiffness in Ref. 
\onlinecite{Torchia} in the sense that $f_{\mu}=\bar{v}J^{\mu,z}$ and $f^c_{\mu}=\bar{v}J^{\mu,c}$ for $\mu=0,z$, 
although there is a staggered factor $(-1)^j$ in all the order parameters in Ref. \onlinecite{Torchia}.

\section{Details of the GL analysis at zero SOC}
\label{GL0}

Since the results for $g_2<0$ can be obtained from those for $g_2>0$ with the replacement $g_1\rightarrow g_1+g_2$, 
it suffices to study the case with $g_2>0$. We first consider the special case with $g_1=\sqrt{b_1b_2}$. In 
this case, Eqs. (\ref{amgl14}) and (\ref{amgl15}) have no solutions, so that there are only three phases: the 
N phase at $r_0,r_z>0$, the FM phase at $r_0<0<r_z$, and the AM phase at $r_z<0<r_0$. When $r_z,r_0<0$, there 
is a competition between the FM and AM phases. To determine the phase diagram, we calculate the difference in 
their free energy densities:
\begin{eqnarray*}
 f_{\text{AM}}-f_{\text{FM}}=\frac{r_0^2}{4b_1}-\frac{r_z^2}{4b_2} \ .
\end{eqnarray*}
For $r_0,r_z<0$, $f_{\text{AM}}<f_{\text{FM}}$ when $r_z<\sqrt{b_2/b_1}r_0$ and $f_{\text{AM}}>f_{\text{FM}}$ 
when $r_z>\sqrt{b_2/b_1}r_0$. Hence, the phase diagram is as follows: (a) When $r_0,r_z>0$, the ground state is 
the N phase; (b) the ground state becomes the FM phase when $r_0<0$ and $r_z>\sqrt{b_2/b_1}r_0$; and (c) the 
ground state is the AM phase when $r_z<0,\sqrt{b_2/b_1}r_0$. The boundary between the FM and AM phases is the 
line $r_z=\sqrt{b_2/b_1}r_0$. Across this transition line, the values of $\bm{\Phi}_0$ and $\bm{\Phi}_z$ have a 
finite jump, indicating a first-order phase transition.

Next, we consider the case with $g_1\neq\sqrt{b_1b_2}$. In this case, Eqs. (\ref{amgl14}) and (\ref{amgl15}) 
have a unique solution corresponding to the C state. Since $|\bm{\Phi}_0|^2,|\bm{\Phi}_z|^2>0$, we have the 
following situations. For $g_1>\sqrt{b_1b_2}$, the $C$ state is allowed only when
\begin{equation}
 \frac{g_1}{b_1}r_0<r_z<\frac{b_2}{g_1}r_0 \ . \label{amgl171}
\end{equation}
Since in this case $g_1/b_1>b_2/g_1>0$, Eq. (\ref{amgl171}) can be satisfied only for $r_0,r_z<0$. On the other 
hand, for $0<g_1<\sqrt{b_1b_2}$, the C state is allowed when
\begin{equation}
 \frac{b_2}{g_1}r_0<r_z<\frac{g_1}{b_1}r_0 \ . \label{amgl17}
\end{equation}
Since $0<g_1/b_1<b_2/g_1$, Eq. (\ref{amgl17}) can be satisfied only for $r_0,r_z<0$. For $g_1=0$, the C state 
is allowed as long as $r_0,r_z<0$. Finally, for $-\sqrt{b_1b_2}<g_1<0$, the C state is allowed when
\begin{eqnarray*}
 r_z<\frac{g_1}{b_1}r_0 \ , ~\frac{b_2}{g_1}r_0 \ .
\end{eqnarray*}
Since $b_2/g_1<g_1/b_1<0$ in this case, the above condition becomes
\begin{equation}
\begin{cases}
 r_z<\frac{g_1}{b_1}r_0 & \text{for} \quad r_0<0 \\
 & \\
 r_z<\frac{b_2}{g_1}r_0 & \text{for} \quad r_0>0
\end{cases} . \label{amgl172}
\end{equation}

We have to compare the free energy densities for the C and N states. The numerator at the R.H.S. in Eq. 
(\ref{amgl18}) can be written as
\begin{eqnarray*}
 b_2r_0^2+b_1r_z^2-2g_1r_0r_z=R^tAR \ , 
\end{eqnarray*}
where $R=(r_0,r_z)$ and 
\begin{eqnarray*}
 A=\begin{pmatrix}
		b_2 & -g_1 \\
		-g_1 & b_1
 \end{pmatrix} .
\end{eqnarray*}
For $g_1^2<b_1b_2$, $A$ is a positive-definite matrix, which leads to $b_2r_0^2+b_1r_z^2-2g_1r_0r_z>0$. Hence, 
we have $f_c<0$. On the other hand, for $g_1>\sqrt{b_1b_2}$, in order that $f_c<0$, one must require that 
$b_2r_0^2+b_1r_z^2-2g_1r_0r_z<0$ for $r_0,r_z<0$, which leads to
\begin{eqnarray*}
 \frac{g_1+\sqrt{g_1^2-b_1b_2}}{b_1}r_0<r_z<\frac{g_1-\sqrt{g_1^2-b_1b_2}}{b_1}r_0 \ .
\end{eqnarray*}
Since
\begin{eqnarray*}
 \frac{g_1-\sqrt{g_1^2-b_1b_2}}{b_1}<\frac{b_2}{g_1},\frac{g_1}{b_1}<\frac{g_1+\sqrt{g_1^2-b_1b_2}}{b_1} \ , 
\end{eqnarray*}
the above inequalities are satisfied as long as Eq. (\ref{amgl171}) is obeyed. In any case, as long as the C 
state is allowed, its free energy density is always negative.

Based on the above analysis, the ground state is the N phase when $r_0,r_z>0$. To determine the phase diagram in 
the region in which at least one of the values of $r_0$ and $r_z$ is negative, we compare the free energy densities 
for the FM, AM, and $C$ states, given by
\begin{eqnarray*}
 f_c-f_{\text{FM}} &=& -\frac{(g_1r_0-b_1r_z)^2}{4b_1(b_1b_2-g_1^2)} \ , \\
 f_c-f_{\text{AM}} &=& -\frac{(g_1r_z-b_2r_0)^2}{4b_2(b_1b_2-g_1^2)} \ .
\end{eqnarray*}
For $g_1^2<b_1b_2$, $f_c<f_{\text{FM}},f_{\text{AM}}$, and thus the ground state is the C phase as long as the 
$C$ phase is allowed. On the other hand, for $g_1>\sqrt{b_1b_2}$, $f_c>f_{\text{FM}},f_{\text{AM}}$, so that 
the ground state is either the FM or the AM phase. The criteria to tell which one is the ground state are the 
same as those for the case with $g_1=\sqrt{b_1b_2}$.

From the above results, we obtain the phase diagram presented in the main text.

\section{Derivations of the GL coefficients at zero SOC}
\label{GLc}

To obtain the GL coefficients, we have to expand $I_{\Phi}$ around the point with $\bm{\Phi}_0=0=\bm{\Phi}_z$.
This can be achieved by computing its partial derivatives at this point. Using the identity 
\begin{equation}
 \! \left.\frac{\partial G^{-1}_{\Phi}(K)}{\partial\Phi_{\mu,a}}\right|_{\bm{\Phi}_{\mu}=0} \! =\tau_{\mu}\sigma_a 
 \ , \label{gid1}
\end{equation}
we find
\begin{eqnarray*}
 \! \left.\frac{\partial I_{\Phi}}{\partial\Phi_{\mu,a}}\right|_{\bm{\Phi}_{\mu}=0} \! \! \! &=& \! \! -\frac{1}
 {V\beta} \! \sum_n \! \sum_{\bm{k}}\text{tr}[G_0(K)\tau_{\mu}\sigma_a] \\
 \! \! &=& \! \! -\frac{1}{V\beta} \! \sum_n \! \sum_{\bm{k}}\text{tr}[G_0(K)\tau_{\mu}]\text{tr}[\sigma_a]=0 \ .
\end{eqnarray*}
Hence, the terms linear in $\bm{\Phi}_0$ or $\bm{\Phi}_z$ vanish.

Next, by means of Eq. (\ref{gid1}) and the identity
\begin{equation}
 \delta G_{\Phi}=-G_{\Phi}\delta G^{-1}_{\Phi}G_{\Phi} \ , \label{gid11}
\end{equation}
we find
\begin{widetext}
\begin{eqnarray*}
\! \left.\frac{\partial^2I_{\Phi}}{\partial\Phi_{\mu,a}\partial\Phi_{\nu,b}}\right|_{\bm{\Phi}_{\mu}=0} \! 
\! \! &=& \! \! -\frac{1}{V\beta} \! \sum_n \! \sum_{\bm{k}}\text{tr} \! \left[\tau_{\nu}\sigma_b
\frac{\partial G_{\Phi}(K)}{\partial\Phi_{\mu,a}}\right]_{\bm{\Phi}_{\mu}=0} \! =\frac{1}{V\beta} \! \sum_n 
\! \sum_{\bm{k}}\text{tr}[\tau_{\mu}\sigma_aG_0(K)\tau_{\nu}\sigma_bG_0(K)] \\
\! \! &=& \! \! \frac{1}{V\beta} \! \sum_n \! \sum_{\bm{k}}\text{tr}[\tau_{\mu}G_0(K)\tau_{\nu}G_0(K)]
\text{tr}[\sigma_a\sigma_b]=\frac{2}{V\beta}\delta_{ab} \! \sum_n \! \sum_{\bm{k}}\text{tr}
[\tau_{\mu}G_0(K)\tau_{\nu}G_0(K)] \\
\! \! &=& \! \! -\chi_{\mu\nu}^{(0)}\delta_{ab} \ .
\end{eqnarray*}

To evaluate $\chi^{(0)}_{\mu\nu}$, we start with $\chi^{(0)}_{\mu\nu}(Q)$ which can be written as
\begin{eqnarray*}
 \chi^{(0)}_{\mu\nu}(Q)=-\frac{2}{V\beta} \! \sum_K\mbox{tr}[\tau_{\mu}G_0(Q+K)\tau_{\nu}G_0(K)] \ .
\end{eqnarray*}
Let $U(\bm{k})$ be the unitary operator which diagonalizes $h_0(\bm{k})$. Then, in the orbital basis, we have
\begin{equation}
 U^{\dagger}(\bm{k})h_0(\bm{k})U(\bm{k})=D(\bm{k})\equiv\begin{bmatrix}
		E_+(\bm{k}) & 0 \\
		0 & E_-(\bm{k})
 \end{bmatrix} . \label{ssus17}
\end{equation}
Hence, in the orbital basis, the elements of $U(\bm{k})$ can be written as
\begin{eqnarray}
 U_{\alpha\beta}(\bm{k})=[u^{(\beta)}(\bm{k})]_{\alpha} \ , & &
 U^{\dagger}_{\alpha\beta}(\bm{k})=[u^{(\alpha)}(\bm{k})]^*_{\beta} \ , \label{ssus18}
\end{eqnarray}
where $u^{(\alpha)}(\bm{k})$ is the representation of the state $|u_{\alpha}(\bm{k})\rangle$ in the orbital 
basis. With the help of Eq. (\ref{ssus17}), $G_0(K)$ can be written as
\begin{eqnarray*}
 G_0(K)=U(\bm{k})\frac{1}{i\omega_n-D(\bm{k})}U^{\dagger}(\bm{k}) \ .
\end{eqnarray*}

By means of this expression, we find
\begin{eqnarray*}
 \chi^{(0)}_{\mu\nu}(Q) &=& -\frac{2}{V\beta} \! \sum_K\mbox{tr}[\tau_{\mu}U(\bm{k}+\bm{q})\frac{1}
 {i(\omega_m+\Omega_n)-D(\bm{k}+\bm{q})}U^{\dagger}(\bm{k}+\bm{q})\tau_{\nu}U(\bm{k})\frac{1}
 {i\omega_m-D(\bm{k})}U^{\dagger}(\bm{k})] \\
 &=& -\frac{2}{V\beta} \! \sum_K \! \sum_{\alpha,\rho}\frac{\langle u_{\rho}(\bm{k})|
\tau_{\mu}|u_{\alpha}(\bm{k}+\bm{q})\rangle\langle u_{\alpha}(\bm{k}+\bm{q})|\tau_{\nu}|u_{\rho}(\bm{k})\rangle}
{[i(\omega_m+\Omega_n)-E_{\alpha}(\bm{k}+\bm{q})][i\omega_m-E_{\rho}(\bm{k})]} \ . 
\end{eqnarray*}
Performing the frequency summation and taking the limit $i\Omega_n\rightarrow 0$, we obtain the static 
susceptibility
\begin{equation}
 \chi^{(0)}_{\mu\nu}(\bm{q})=-\frac{2}{V} \! \sum_{\bm{k}} \! \sum_{\alpha,\rho}
 \frac{f[E_{\alpha}(\bm{k}+\bm{q})]-f[E_{\rho}(\bm{k})]}{E_{\alpha}(\bm{k}+\bm{q})-E_{\rho}(\bm{k})}
 D^{\alpha\rho}_{\mu\nu}(\bm{k};\bm{q}) \ , \label{ssus23}
\end{equation}
where $f(x)=1/[e^{\beta x}+1]$ is the Fermi-Dirac distribution and
\begin{equation}
 D^{\alpha\rho}_{\mu\nu}(\bm{k};\bm{q})\equiv\langle u_{\rho}(\bm{k})|\tau_{\mu}|u_{\alpha}(\bm{k}+\bm{q})\rangle
 \langle u_{\alpha}(\bm{k}+\bm{q})|\tau_{\nu}|u_{\rho}(\bm{k})\rangle \ . \label{ssus22}
\end{equation}

Let $\chi^{(0)}_{\mu\nu}=\chi^{(0)}_{\mu\nu}(0)$. Then, we find 
$\chi^{(0)}_{\mu\nu}=\chi^{(0)}_{\text{intra},\mu\nu}+\chi^{(0)}_{\text{inter},\mu\nu}$ where
\begin{equation}
 \chi^{(0)}_{\text{intra},\mu\nu}=-\frac{2}{V} \! \sum_{\bm{k}} \! \sum_{\alpha}
 \frac{\partial f}{\partial E}[E_{\alpha}(\bm{k})]D^{\alpha\alpha}_{\mu\nu}(\bm{k}) \ , \label{ssus28}
\end{equation}
and
\begin{equation}
 \chi^{(0)}_{\text{inter},\mu\nu}=-\frac{2}{V} \! \sum_{\bm{k}} \frac{f[E_+(\bm{k})]-f[E_-(\bm{k})]}
 {E_+(\bm{k})-E_-(\bm{k})}[D^{+-}_{\mu\nu}(\bm{k})+D^{-+}_{\mu\nu}(\bm{k})] \ , \label{ssus29}
\end{equation}
\end{widetext}
with $D_{\mu\nu}^{\alpha\beta}(\bm{k})=D_{\mu\nu}^{\alpha\beta}(\bm{k},0)$.

Note that the point-group symmetry of the crystal requires some elements of $\chi^{(0)}_{\mu\nu}$ to be zero.
These are
\begin{eqnarray*}
 \chi^{(0)}_{0y}=0=\chi^{(0)}_{0z}=\chi^{(0)}_{xy}=\chi^{(0)}_{xz} \ ,
\end{eqnarray*}
and their complex conjugates. Therefore, the $4\times 4$ Hermitian matrix $\chi^{(0)}_{\mu\nu}$ is block 
diagonal. This can also be seen from the following consideration. Since $h$ is realized as $\tau_x$ in the 
orbital space, we have
\begin{equation}
 \tau_xh_0(\bm{k})\tau_x=h_0(\tilde{\bm{k}}) \ , \label{amm18}
\end{equation}
where $\tilde{\bm{k}}=h\bm{k}$. This implies that 
\begin{eqnarray}
 E_{\alpha}(\tilde{\bm{k}})=E_{\alpha}(\bm{k}) \ , \! \! & & \! \! 
 |u_{\alpha}(\tilde{\bm{k}})\rangle=\tau_x|u_{\alpha}(\bm{k})\rangle \ . \label{amm2}
\end{eqnarray}
In terms of the second relation in Eq. (\ref{amm2}), we find
\begin{eqnarray*}
 \langle u_{\alpha}(\bm{k})|\tau_{\mu}|u_{\beta}(\bm{k})\rangle=\langle u_{\alpha}(\tilde{\bm{k}})|
 \tau_x\tau_{\mu}\tau_x|u_{\beta}(\tilde{\bm{k}})\rangle \ .
\end{eqnarray*}
Since
\begin{eqnarray*}
 \tau_x\tau_{\mu}\tau_x=\eta_{\mu}\tau_{\mu} \ ,
\end{eqnarray*}
where $\eta_{\mu}=+1$ for $\mu=0,x$ and $-1$ for $\mu=y,z$, we get
\begin{eqnarray*}
 \langle u_{\alpha}(\bm{k})|\tau_{\mu}|u_{\beta}(\bm{k})\rangle=\eta_{\mu}\langle u_{\alpha}(\tilde{\bm{k}})
 |\tau_{\mu}|u_{\beta}(\tilde{\bm{k}})\rangle \ ,
\end{eqnarray*}
which results in
\begin{equation}
 D_{\mu\nu}^{\alpha\beta}(\bm{k})=\eta_{\mu}\eta_{\nu}D_{\mu\nu}^{\alpha\beta}(\tilde{\bm{k}}) \ . \label{amm22}
\end{equation}
By means of Eq. (\ref{amm22}), $\chi^{(0)}_{\text{intra},\mu\nu}$ and $\chi^{(0)}_{\text{inter},\mu\nu}$ can be 
written as
\begin{eqnarray*}
 \chi^{(0)}_{\text{intra},\mu\nu} &=& -\frac{2}{V}\eta_{\mu}\eta_{\nu} \! \sum_{\bm{k}} \! \sum_{\alpha}
 \frac{\partial f}{\partial E}[E_{\alpha}(\bm{k})]D^{\alpha\alpha}_{\mu\nu}(\tilde{\bm{k}}) \\
 &=& -\frac{2}{V}\eta_{\mu}\eta_{\nu} \! \sum_{\bm{k}} \! \sum_{\alpha}\frac{\partial f}{\partial E}
 [E_{\alpha}(\tilde{\bm{k}})]D^{\alpha\alpha}_{\mu\nu}(\bm{k}) \\
 &=& \eta_{\mu}\eta_{\nu}\chi^{(0)}_{\text{intra},\mu\nu} \ ,
\end{eqnarray*}
and
\begin{eqnarray*}
 \chi^{(0)}_{\text{inter},\mu\nu} &=& -\frac{2}{V}\eta_{\mu}\eta_{\nu} \! \sum_{\bm{k}} \frac{f[E_+(\bm{k})]-f[E_-(\bm{k})]}{E_+(\bm{k})-E_-(\bm{k})} \\
 & & \times [D^{+-}_{\mu\nu}(\tilde{\bm{k}})+D^{-+}_{\mu\nu}(\tilde{\bm{k}})] \\
 &=& -\frac{2}{V}\eta_{\mu}\eta_{\nu} \! \sum_{\bm{k}}\frac{f[E_+(\tilde{\bm{k}})]-f[E_-(\tilde{\bm{k}})]}
 {E_+(\tilde{\bm{k}})-E_-(\tilde{\bm{k}})} \\
 & & \times [D^{+-}_{\mu\nu}(\bm{k})+D^{-+}_{\mu\nu}(\bm{k})] \\
 &=& \eta_{\mu}\eta_{\nu}\chi^{(0)}_{\text{inter},\mu\nu} \ .
\end{eqnarray*}
In the last equalities, we have used the first relation in Eq. (\ref{amm2}). Consequently, we get
\begin{equation}
 \chi^{(0)}_{\mu\nu}=\eta_{\mu}\eta_{\nu}\chi^{(0)}_{\mu\nu} \ . \label{ssus31}
\end{equation}
Hence, $\chi^{(0)}_{\mu\nu}=0$ when $\eta_{\mu}\eta_{\nu}=-1$.

Collecting the above results, there is no linear coupling between $\bm{\Phi}_0$ and $\bm{\Phi}_z$ and we obtain 
Eq. (\ref{amgl2}). 

Among these susceptibilities, $\chi^{(0)}_{00}$ has a simple expression. Since
\begin{eqnarray*}
 D_{00}^{\alpha\beta}(\bm{k})=|\langle u_{\beta}(\bm{k})|u_{\alpha}(\bm{k})\rangle|^2=\delta_{\alpha\beta} \ ,
\end{eqnarray*}
$\chi^{(0)}_{00}$ has only the intraband contribution, which can be written as
\begin{eqnarray*}
 \chi^{(0)}_{00} &=& -\frac{2}{V} \! \sum_{\bm{k}} \! \sum_{\alpha}\frac{\partial f}{\partial E}[E_{\alpha}(\bm{k})]
 \\
 &=& -2 \! \sum_{\alpha} \! \int \! \! dEN_{\alpha}(E+E_F)\frac{\partial f}{\partial E} \ ,
\end{eqnarray*}
where $E$ is measured relative to the Fermi energy $E_F$ and $N_{\alpha}(E)$ is the DOS of the band labeled by 
$\alpha$ for each spin species. As $T\ll T_F$, $\partial f/\partial E\approx -\delta(E)$, and we obtain Eq. 
(\ref{amgl5}).

As $T\ll T_F$, the intra- and inter-band contributions to $\chi^{(0)}_{zz}$ can be written as
\begin{eqnarray*}
 \chi^{(0)}_{\text{intra},zz} \! \! &=& \! \! \frac{2}{V} \! \sum_{\bm{k}} \! \sum_{\alpha}\delta
 [E_{\alpha}(\bm{k})]D_{zz}^{\alpha\alpha}(\bm{k}) \ , \\
 \chi^{(0)}_{\text{inter},zz} \! \! &=& \! \! -\frac{4}{V} \! \sum_{\bm{k}}
 \frac{\Theta[-E_+(\bm{k})]-\Theta[-E_-(\bm{k})]}{E_+(\bm{k})-E_-(\bm{k})}D_{zz}^{+-}(\bm{k}) \ .
\end{eqnarray*}
Since the normalized eigenstates $|u_{\alpha}(\bm{k})\rangle$ can be expressed as
\begin{eqnarray*}
 |u_{\alpha}(\bm{k})\rangle=\frac{1}{\sqrt{2(1-\alpha\cos{\theta_{\bm{k}}})}} \! \begin{pmatrix}
		\sin{\theta_{\bm{k}}} \\
		\alpha-\cos{\theta_{\bm{k}}}
 \end{pmatrix} ,
\end{eqnarray*}
we have
\begin{eqnarray*}
 D_{zz}^{\alpha\alpha}(\bm{k}) \! \! &=& \! \! |\langle u_{\alpha}(\bm{k})|\tau_z|u_{\alpha}(\bm{k})\rangle|^2
 =\cos^2{\theta_{\bm{k}}} \ , \\
 D_{zz}^{+-}(\bm{k}) \! \! &=& \! \! |\langle u_+(\bm{k})|\tau_z|u_-(\bm{k})\rangle|^2=\sin^2{\theta_{\bm{k}}} 
 \ .
\end{eqnarray*}
Substituting these expressions into the above equations for $\chi^{(0)}_{\text{intra},zz}$ and 
$\chi^{(0)}_{\text{inter},zz}$, we get Eqs. (\ref{amgl51}) and (\ref{amgl52}). Equations (\ref{amgl58}) and 
(\ref{amgl59}) can be obtained by differentiating Eqs. (\ref{amgl5}) -- (\ref{amgl52}) with respect to the 
Fermi energy and noting that $\partial E_{\alpha}(\bm{k})/\partial\mu=-1$. As for Eq. (\ref{amgl57}), it can 
be derived by differentiating the number equation
\begin{eqnarray*}
 n=\frac{2}{V}\sum_{\bm{k},\alpha}f[E_{\alpha}(\bm{k})] \ ,
\end{eqnarray*}
with respect to the chemical potential and then taking the $T\rightarrow 0$ limit.

The third-order partial derivatives of $I_{\Phi}$ are given by
\begin{widetext}
\begin{eqnarray*}
 & & \! \! \! \left.\frac{\partial^3I_{\Phi}}{\partial\Phi_{\mu,a}\partial\Phi_{\nu,b}\partial\Phi_{\lambda,c}}
 \right|_{\bm{\Phi}_{\mu}=0} \! =-\frac{1}{V\beta} \! \sum_n \! \sum_{\bm{k}}\text{tr} \! \left[\tau_{\lambda}
 \sigma_c\frac{\partial^2G_{\Phi}(K)}{\partial\Phi_{\mu,a}\partial\Phi_{\nu,b}}\right]_{\bm{\Phi}_{\mu}=0} \\
 & & \! \! =\frac{1}{V\beta} \! \sum_n \! \sum_{\bm{k}} \! \left\{\text{tr} \! \left[\tau_{\lambda}\sigma_c
 \frac{\partial G_{\Phi}(K)}{\partial\Phi_{\mu,a}}\tau_{\nu}\sigma_bG_{\Phi}(K)\right]_{\bm{\Phi}_{\mu}=0} 
 \! +\text{tr} \! \left[\tau_{\lambda}\sigma_cG_{\Phi}(K)\tau_{\nu}\sigma_b\frac{\partial G_{\Phi}(K)}
 {\partial\Phi_{\mu,a}}\right]_{\bm{\Phi}_{\mu}=0} \! \right\} \\
 & & \! \! =-\frac{1}{2} \! \left(\chi^{(0)}_{\mu\nu\lambda}\mbox{tr}[\sigma_a\sigma_b\sigma_c]
 +\chi^{(0)}_{\nu\mu\lambda}\mbox{tr}[\sigma_b\sigma_a\sigma_c]\right) \! =-i\epsilon_{abc} \! \left[
 \chi^{(0)}_{\mu\nu\lambda}-\chi^{(0)}_{\nu\mu\lambda}\right] ,
\end{eqnarray*}
where
\begin{eqnarray*}
	\chi^{(0)}_{\mu\nu\lambda} &\equiv& \frac{2}{V\beta} \! \sum_n \! \sum_{\bm{k}}\text{tr}[\tau_{\mu}G_0(K)
	\tau_{\nu}G_0(K)\tau_{\lambda}G_0(K)] \\
	&=& \frac{2}{V\beta} \! \sum_n \! \sum_{\bm{k}}\frac{D_{\mu\nu\lambda}^{\alpha\beta\gamma}(\bm{k})}
	{[i\omega_n-E_{\alpha}(\bm{k})][i\omega_n-E_{\beta}(\bm{k})][i\omega_n-E_{\gamma}(\bm{k})]} \ ,
\end{eqnarray*}
and
\begin{eqnarray*}
	D_{\mu\nu\lambda}^{\alpha\beta\gamma}(\bm{k})=\langle u_{\alpha}(\bm{k})|\tau_{\mu}|u_{\beta}(\bm{k})\rangle
	\langle u_{\beta}(\bm{k})|\tau_{\nu}|u_{\gamma}(\bm{k})\rangle\langle u_{\gamma}(\bm{k})|\tau_{\lambda}
	|u_{\alpha}(\bm{k})\rangle \ .
\end{eqnarray*}
This results in the following term in $L$:
\begin{eqnarray*}
	L_3=-\frac{i}{3!} \! \left[\chi^{(0)}_{\mu\nu\lambda}-\chi^{(0)}_{\nu\mu\lambda}\right] \! \bm{\Phi}_{\mu}\cdot
	(\bm{\Phi}_{\nu}\times\bm{\Phi}_{\lambda})=-\frac{i}{3}\chi^{(0)}_{\mu\nu\lambda}\bm{\Phi}_{\mu}\cdot
	(\bm{\Phi}_{\nu}\times\bm{\Phi}_{\lambda}) \ ,
\end{eqnarray*}
which vanishes unless $\mu$, $\nu$, and $\lambda$ are all different. Since 
$\chi^{(0)}_{\mu\nu\lambda}=\eta_{\mu}\eta_{\nu}\eta_{\lambda}\chi^{(0)}_{\mu\nu\lambda}$, 
$\chi^{(0)}_{\mu\nu\lambda}\neq0$ only when there is an even number of $\eta_{\mu}=-1$. The terms which satisfy 
the two conditions are
\begin{eqnarray*}
	-\frac{i}{3}\chi^{(0)}_{0yz}\bm{\Phi}_0\cdot(\bm{\Phi}_y\times\bm{\Phi}_z) \ , & & 
	-\frac{i}{3}\chi^{(0)}_{xyz}\bm{\Phi}_x\cdot(\bm{\Phi}_y\times\bm{\Phi}_z) \ .
\end{eqnarray*}
Since there are no terms in $I_{\Phi}$ containing $\bm{\Phi}_y$, the cubic terms in $I_{\Phi}$ vanish.

Finally, the fourth-order partial derivatives of $I_{\Phi}$ are given by
\begin{eqnarray*}
	& & \! \! \! \left.\frac{\partial^4I_{\Phi}}
	{\partial\Phi_{\mu,a}\partial\Phi_{\nu,b}\partial\Phi_{\lambda,c}\partial\Phi_{\rho,d}}\right|_{\bm{\Phi}_{\mu}=0}
	\! =-\frac{1}{V\beta} \! \sum_n \! \sum_{\bm{k}}\text{tr} \! \left[\tau_{\rho}\sigma_d\frac{\partial^3G_{\Phi}(K)}
	{\partial\Phi_{\mu,a}\partial\Phi_{\nu,b}\partial\Phi_{\lambda,c}}\right]_{\bm{\Phi}_{\mu}=0} \\
	& & \! \! =\frac{1}{V\beta} \! \sum_n \! \sum_{\bm{k}}\frac{\partial}{\partial\Phi_{\mu a}} \! \left\{\text{tr} 
	\! \left[\tau_{\rho}\sigma_d\frac{\partial G_{\Phi}(K)}{\partial\Phi_{\nu,b}}\tau_{\lambda}\sigma_cG_{\Phi}(K)
	\right] \! +\text{tr} \! \left[\tau_{\rho}\sigma_dG_{\Phi}(K)\tau_{\lambda}\sigma_c\frac{\partial G_{\Phi}(K)}
	{\partial\Phi_{\nu,b}}\right] \! \right\}_{\bm{\Phi}_{\mu}=0} \\
	& & \! \! =-\frac{1}{V\beta} \! \sum_n \! \sum_{\bm{k}} \! \left\{\text{tr} \! \left[\tau_{\rho}\sigma_d
	\frac{\partial G_{\Phi}(K)}{\partial\Phi_{\mu,a}}\tau_{\nu}\sigma_bG_{\Phi}(K)\tau_{\lambda}\sigma_cG_{\Phi}(K)
	\right] \! +\text{tr} \! \left[\tau_{\rho}\sigma_dG_{\Phi}(K)\tau_{\nu}\sigma_b\frac{\partial G_{\Phi}(K)}
	{\partial\Phi_{\mu,a}}\tau_{\lambda}\sigma_cG_{\Phi}(K)\right] \! \right\}_{\bm{\Phi}_{\mu}=0} \\
	& & ~~-\frac{1}{V\beta} \! \sum_n \! \sum_{\bm{k}} \! \left\{\text{tr} \! \left[\tau_{\rho}\sigma_dG_{\Phi}(K)
	\tau_{\nu}\sigma_bG_{\Phi}(K)\tau_{\lambda}\sigma_c\frac{\partial G_{\Phi}(K)}{\partial\Phi_{\mu,a}}\right] \! 
	+\text{tr} \! \left[\tau_{\rho}\sigma_d\frac{\partial G_{\Phi}(K)}{\partial\Phi_{\mu,a}}\tau_{\lambda}\sigma_c
	G_{\Phi}(K)\tau_{\nu}\sigma_bG_{\Phi}(K)\right] \! \right\}_{\bm{\Phi}_{\mu}=0} \\
	& & ~~-\frac{1}{V\beta} \! \sum_n \! \sum_{\bm{k}} \! \left\{\text{tr} \! \left[\tau_{\rho}\sigma_dG_{\Phi}(K)
	\tau_{\lambda}\sigma_c\frac{\partial G_{\Phi}(K)}{\partial\Phi_{\mu,a}}\tau_{\nu}\sigma_bG_{\Phi}(K)\right] \! 
	+\text{tr} \! \left[\tau_{\rho}\sigma_dG_{\Phi}(K)\tau_{\lambda}\sigma_cG_{\Phi}(K)\tau_{\nu}\sigma_b
	\frac{\partial G_{\Phi}(K)}{\partial\Phi_{\mu,a}}\right] \! \right\}_{\bm{\Phi}_{\mu}=0} \\
	& & \! \! =\frac{1}{2} \! \left\{\chi^{(0)}_{\mu\nu\lambda\rho}\text{tr}[\sigma_a\sigma_b\sigma_c\sigma_d]
	+\chi^{(0)}_{\nu\mu\lambda\rho}\text{tr}[\sigma_b\sigma_a\sigma_c\sigma_d]+\chi^{(0)}_{\mu\rho\nu\lambda}
	\text{tr}[\sigma_a\sigma_d\sigma_b\sigma_c]+\chi^{(0)}_{\nu\rho\mu\lambda}\text{tr}[\sigma_b\sigma_d\sigma_a\sigma_c]
	+\chi^{(0)}_{\mu\nu\rho\lambda}\text{tr}[\sigma_a\sigma_b\sigma_d\sigma_c]\right. \\
	& & ~~\left.+\chi^{(0)}_{\nu\mu\rho\lambda}\text{tr}[\sigma_b\sigma_a\sigma_d\sigma_c]\right\} \\
	& & \! \! = \! \left[\chi^{(0)}_{\mu\nu\lambda\rho}+\chi^{(0)}_{\nu\mu\rho\lambda}\right] \! 
	(\delta_{ab}\delta_{cd}-\delta_{ac}\delta_{bd}+\delta_{ad}\delta_{bc})+ \! \left[\chi^{(0)}_{\mu\rho\nu\lambda}
	+\chi^{(0)}_{\nu\rho\mu\lambda}\right] \! (\delta_{ad}\delta_{bc}-\delta_{ab}\delta_{cd}+\delta_{ac}\delta_{bd}) 
	\\
	& & ~~+\! \left[\chi^{(0)}_{\nu\mu\lambda\rho}+\chi^{(0)}_{\mu\nu\rho\lambda}\right] \! (\delta_{ab}\delta_{cd}
	+\delta_{ac}\delta_{bd}-\delta_{ad}\delta_{bc}) \\
	& & \! \! = \! \left[\chi^{(0)}_{\mu\nu\lambda\rho}+\chi^{(0)}_{\nu\mu\rho\lambda}+\chi^{(0)}_{\nu\mu\lambda\rho}
	+\chi^{(0)}_{\mu\nu\rho\lambda}-\chi^{(0)}_{\mu\rho\nu\lambda}-\chi^{(0)}_{\nu\rho\mu\lambda}\right] \! 
	\delta_{ab}\delta_{cd} \\
	& & ~~+\! \left[\chi^{(0)}_{\mu\nu\lambda\rho}+\chi^{(0)}_{\nu\mu\rho\lambda}+\chi^{(0)}_{\mu\rho\nu\lambda}
	+\chi^{(0)}_{\nu\rho\mu\lambda}-\chi^{(0)}_{\nu\mu\lambda\rho}-\chi^{(0)}_{\mu\nu\rho\lambda}\right] \! 
	\delta_{ad}\delta_{bc} \\
	& & ~~+\! \left[\chi^{(0)}_{\mu\rho\nu\lambda}+\chi^{(0)}_{\nu\rho\mu\lambda}+\chi^{(0)}_{\nu\mu\lambda\rho}
	+\chi^{(0)}_{\mu\nu\rho\lambda}-\chi^{(0)}_{\mu\nu\lambda\rho}-\chi^{(0)}_{\nu\mu\rho\lambda}\right] \! \delta_{ac}\delta_{bd} \ ,
\end{eqnarray*}
where
\begin{eqnarray*}
	\chi^{(0)}_{\mu\nu\lambda\rho} &\equiv& \frac{2}{V\beta} \! \sum_n \! \sum_{\bm{k}}\text{tr}[\tau_{\mu}G_0(K)
	\tau_{\nu}G_0(K)\tau_{\lambda}G_0(K)\tau_{\rho}G_0(K)] \\
	&=& \frac{2}{V\beta} \! \sum_{\bm{k}}\frac{D_{\mu\nu\lambda\rho}^{\alpha\beta rs}(\bm{k})}
	{[i\omega_n-E_{\alpha}(\bm{k})][i\omega_n-E_{\beta}(\bm{k})][i\omega_n-E_r(\bm{k})][i\omega_n-E_s(\bm{k})]} 
	\ ,
\end{eqnarray*}
and
\begin{eqnarray*}
	D_{\mu\nu\lambda\rho}^{\alpha\beta rs}(\bm{k})=\langle u_{\alpha}(\bm{k})|\tau_{\mu}|u_{\beta}(\bm{k})\rangle
	\langle u_{\beta}(\bm{k})|\tau_{\nu}|u_r(\bm{k})\rangle\langle u_r(\bm{k})|\tau_{\lambda}|u_s(\bm{k})\rangle
	\langle u_s(\bm{k})|\tau_{\rho}|u_{\alpha}(\bm{k})\rangle \ .
\end{eqnarray*}
This results in the following terms in $L$:
\begin{eqnarray*}
	L_4 &=& \frac{1}{4!} \! \left[\chi^{(0)}_{\mu\nu\lambda\rho}+\chi^{(0)}_{\nu\mu\rho\lambda}
	+\chi^{(0)}_{\nu\mu\lambda\rho}+\chi^{(0)}_{\mu\nu\rho\lambda}-\chi^{(0)}_{\mu\rho\nu\lambda}
	-\chi^{(0)}_{\nu\rho\mu\lambda}\right] \! (\bm{\Phi}_{\mu}\cdot\bm{\Phi}_{\nu})
	(\bm{\Phi}_{\lambda}\cdot\bm{\Phi}_{\rho}) \\
	& & +\frac{1}{4!} \! \left[\chi^{(0)}_{\mu\nu\lambda\rho}+\chi^{(0)}_{\nu\mu\rho\lambda}
	+\chi^{(0)}_{\mu\rho\nu\lambda}+\chi^{(0)}_{\nu\rho\mu\lambda}-\chi^{(0)}_{\nu\mu\lambda\rho}
	-\chi^{(0)}_{\mu\nu\rho\lambda}\right] \! (\bm{\Phi}_{\mu}\cdot\bm{\Phi}_{\rho})
	(\bm{\Phi}_{\nu}\cdot\bm{\Phi}_{\lambda}) \\
	& & +\frac{1}{4!} \! \left[\chi^{(0)}_{\mu\rho\nu\lambda}+\chi^{(0)}_{\nu\rho\mu\lambda}
	+\chi^{(0)}_{\nu\mu\lambda\rho}+\chi^{(0)}_{\mu\nu\rho\lambda}-\chi^{(0)}_{\mu\nu\lambda\rho}
	-\chi^{(0)}_{\nu\mu\rho\lambda}\right] \! (\bm{\Phi}_{\mu}\cdot\bm{\Phi}_{\lambda})
	(\bm{\Phi}_{\nu}\cdot\bm{\Phi}_{\rho}) \\
	&=& \frac{1}{4}\chi^{(0)}_{\mu\nu\lambda\rho}[(\bm{\Phi}_{\mu}\cdot\bm{\Phi}_{\nu})
	(\bm{\Phi}_{\lambda}\cdot\bm{\Phi}_{\rho})+(\bm{\Phi}_{\mu}\cdot\bm{\Phi}_{\rho})
	(\bm{\Phi}_{\nu}\cdot\bm{\Phi}_{\lambda})-(\bm{\Phi}_{\mu}\cdot\bm{\Phi}_{\lambda})
	(\bm{\Phi}_{\nu}\cdot\bm{\Phi}_{\rho})] \ .
\end{eqnarray*}
Since $\chi^{(0)}_{\mu\nu\lambda\rho}=\eta_{\mu}\eta_{\nu}\eta_{\lambda}\eta_{\rho}\chi^{(0)}_{\mu\nu\lambda\rho}$,
$\chi^{(0)}_{\mu\nu\lambda\rho}\neq 0$ only in the following situations: (a) $\mu,\nu,\lambda,\rho\in\{0,x\}$, (b)
$\mu,\nu,\lambda,\rho\in\{y,z\}$, and (c) two of $\mu,\nu,\lambda,\rho$ belong to $\{0,x\}$ and the remaining 
two belong to $\{y,z\}$. In the present case, $L_4$ can be written as
\begin{eqnarray*}
	L_4 &=& \frac{1}{4}\chi^{(0)}_{0000}|\bm{\Phi}_0|^4+\frac{1}{4}\chi^{(0)}_{zzzz}|\bm{\Phi}_z|^4+\frac{1}{2} 
	\! \left[\chi^{(0)}_{0z0z}+\chi^{(0)}_{z0z0}\right] \! (\bm{\Phi}_0\cdot\bm{\Phi}_z)^2 \\
	& & +\frac{1}{4} \! \left[\chi^{(0)}_{00zz}-\chi^{(0)}_{0z0z}+\chi^{(0)}_{0zz0}+\chi^{(0)}_{z00z}
	-\chi^{(0)}_{z0z0}+\chi^{(0)}_{zz00}\right] \! |\bm{\Phi}_0|^2|\bm{\Phi}_z|^2 \ .
\end{eqnarray*}
\end{widetext}
Since the value of $\chi^{(0)}_{\mu\nu\lambda\rho}$ is invariant under the permutation 
$(\mu,\nu,\lambda,\rho)\rightarrow(\nu,\lambda,\rho,\mu)$, the above expression can be simplified as
\begin{eqnarray*}
	L_4 \! \! &=& \! \! \frac{1}{4}\chi^{(0)}_{0000}|\bm{\Phi}_0|^4+\frac{1}{4}\chi^{(0)}_{zzzz}|\bm{\Phi}_z|^4
	+\chi^{(0)}_{0z0z}(\bm{\Phi}_0\cdot\bm{\Phi}_z)^2 \\
	\! \! & & \! \! +\frac{1}{2} \! \left[2\chi^{(0)}_{00zz}-\chi^{(0)}_{0z0z}\right] \! |\bm{\Phi}_0|^2
	|\bm{\Phi}_z|^2 \ .
\end{eqnarray*}
Hence, we obtain Eq. (\ref{amgl21}).

The above derivation is based on the grand potential $\Omega$ and thus it is the chemical potential which is 
fixed. To obtain the GL function with fixed electron density, we have to perform the Legendre transformation:
\begin{eqnarray*}
 \frac{F(n,\bm{\Phi})}{V}=\frac{\Omega(\mu,\bm{\Phi})}{V}+\mu n=\frac{\Omega_0(\mu)}{V}+L(\mu,\bm{\Phi})+\mu n 
 \ .
\end{eqnarray*}
Let $\mu_0$ be the chemical potential at $\bm{\Phi}_0=0=\bm{\Phi}_z$. Then, $\mu=\mu_0+\delta\mu$ and we
expect that $\delta\mu=O(\bm{\Phi}^2)$ by the SO($3$)$_s$ symmetry. Now we expand the R.H.S. about $\mu_0$, 
yielding
\begin{eqnarray*}
 F=F_0+L(\mu_0,\bm{\Phi})+\frac{1}{2\kappa} \! \left[\frac{\partial L}{\partial\mu}(\mu_0)\right]^{\! 2} \! 
 +\cdots \ .
\end{eqnarray*}
Using the expansion of $L$ at fixed chemical potential, we have
\begin{eqnarray*}
 \frac{\partial L}{\partial\mu}=\frac{r_0^{\prime}}{2}\bm{\Phi}_0^2+\frac{r_z^{\prime}}{2}\bm{\Phi}_z^2
 +\cdots \ ,
\end{eqnarray*}
where $r_i^{\prime}=\partial r_i/\partial\mu$ with $i=0,z$ and $\cdots$ denotes the higher order terms in 
$\bm{\Phi}_0$ and $\bm{\Phi}_z$. From the above equation, we arrive at Eq. (\ref{amgl211}).

Now let us evaluate the relevant four-point functions $\chi^{(0)}_{\mu\nu\lambda\rho}$. Note that
\begin{eqnarray*}
	D_{0000}^{\alpha\beta rs} &=& \delta_{\alpha\beta}\delta_{\beta r}\delta_{rs}\delta_{s\alpha} \ , \\
	D_{00zz}^{\alpha\beta rs} &=& \delta_{\alpha\beta}\delta_{\beta r}D_{zz}^{\alpha s}(\bm{k}) \ , \\
	D_{0z0z}^{\alpha\beta rs} &=& \delta_{\alpha\beta}\delta_{rs}D_{zz}^{\alpha r}(\bm{k}) \ .
\end{eqnarray*}
Hence, we have
\begin{eqnarray*} 
	\chi^{(0)}_{0000}=\frac{2}{V\beta} \! \sum_n \! \sum_{\bm{k},\alpha}\frac{1}{[i\omega_n-E_{\alpha}(\bm{k})]^4} 
	\ ,
\end{eqnarray*}
\begin{eqnarray*}
	\chi^{(0)}_{00zz} &=& \frac{2}{V\beta} \! \sum_n \! \sum_{\bm{k}}\frac{D_{zz}^{\alpha\beta}(\bm{k})}
	{[i\omega_n-E_{\alpha}(\bm{k})]^3[i\omega_n-E_{\beta}(\bm{k})]} \\
	&=& \frac{2}{V\beta} \! \sum_n \! \sum_{\bm{k},\alpha}\frac{D_{zz}^{\alpha\alpha}(\bm{k})}
	{[i\omega_n-E_{\alpha}(\bm{k})]^4} \\
	& & +\frac{2}{V\beta} \! \sum_n \! \sum_{\bm{k}}\frac{D_{zz}^{+-}(\bm{k})}
	{[i\omega_n-E_+(\bm{k})]^3[i\omega_n-E_-(\bm{k})]} \\
	& & +\frac{2}{V\beta} \! \sum_n \! \sum_{\bm{k}}\frac{D_{zz}^{-+}(\bm{k})}
	{[i\omega_n-E_-(\bm{k})]^3[i\omega_n-E_+(\bm{k})]} \ ,
\end{eqnarray*}
\begin{eqnarray*}
	\chi^{(0)}_{0z0z} &=& \frac{2}{V\beta} \! \sum_n \! \sum_{\bm{k}}\frac{D_{zz}^{\alpha\beta}(\bm{k})}
	{[i\omega_n-E_{\alpha}(\bm{k})]^2[i\omega_n-E_{\beta}(\bm{k})]^2} \\
	&=& \frac{2}{V\beta} \! \sum_n \! \sum_{\bm{k},\alpha}\frac{D_{zz}^{\alpha\alpha}(\bm{k})}
	{[i\omega_n-E_{\alpha}(\bm{k})]^4} \\
	& & +\frac{4}{V\beta} \! \sum_n \! \sum_{\bm{k}}\frac{D_{zz}^{+-}(\bm{k})}
	{[i\omega_n-E_+(\bm{k})]^2[i\omega_n-E_-(\bm{k})]^2} \ ,
\end{eqnarray*}
and
\begin{eqnarray*}
	\chi^{(0)}_{zzzz} &=& \frac{2}{V\beta} \! \sum_n \! \sum_{\bm{k},\alpha}\frac{|D_{zz}^{\alpha\alpha}(\bm{k})|^2}
	{[i\omega_n-E_{\alpha}(\bm{k})]^4} \\
	& & +\frac{8}{V\beta} \! \sum_n \! \sum_{\bm{k}}\frac{D_{zz}^{+-}(\bm{k})D_{zz}^{++}(\bm{k})}
	{[i\omega_n-E_+(\bm{k})]^3[i\omega_n-E_-(\bm{k})]} \\
	& & +\frac{8}{V\beta} \! \sum_n \! \sum_{\bm{k}}\frac{D_{zz}^{+-}(\bm{k})D_{zz}^{--}(\bm{k})}
	{[i\omega_n-E_-(\bm{k})]^3[i\omega_n-E_+(\bm{k})]} \\
	& & +\frac{4}{V\beta} \! \sum_n \! \sum_{\bm{k}}
	\frac{D_{zz}^{+-}(\bm{k})+2A_{++}(\bm{k})A_{--}(\bm{k})}
	{[i\omega_n-E_+(\bm{k})]^2[i\omega_n-E_-(\bm{k})]^2} \\
	& & \times D_{zz}^{+-}(\bm{k}) \ ,
\end{eqnarray*}
where $A_{\alpha\alpha}(\bm{k})=\langle u_{\alpha}(\bm{k})|\tau_z|u_{\alpha}(\bm{k})\rangle=\alpha\cos{\theta_{\bm{k}}}$. 
Note that $D_{zz}^{-+}(\bm{k})=D_{zz}^{+-}(\bm{k})$.

Performing the frequency summation, the above equations can be expressed as
\begin{eqnarray*} 
	\chi^{(0)}_{0000}=\frac{1}{3V} \! \sum_{\bm{k},\alpha}f^{(3)}[E_{\alpha}(\bm{k})] \ ,
\end{eqnarray*}
\begin{widetext}
\begin{eqnarray*} 
 \chi^{(0)}_{00zz} &=& \frac{1}{3V} \! \sum_{\bm{k},\alpha}f^{(3)}[E_{\alpha}(\bm{k})]D_{zz}^{\alpha\alpha}
 (\bm{k})+\frac{4}{V} \! \sum_{\bm{k}}\frac{f[E_+(\bm{k})]-f[E_-(\bm{k})]}{[E_+(\bm{k})-E_-(\bm{k})]^3}
 D_{zz}^{+-}(\bm{k}) \\
 & & -\frac{2}{V} \! \sum_{\bm{k}}\frac{f^{\prime}[E_+(\bm{k})]+f^{\prime}[E_-(\bm{k})]}
 {[E_+(\bm{k})-E_-(\bm{k})]^2}D_{zz}^{+-}(\bm{k})+\frac{1}{V} \! \sum_{\bm{k}}
 \frac{f^{\prime\prime}[E_+(\bm{k})]-f^{\prime\prime}[E_-(\bm{k})]}{E_+(\bm{k})-E_-(\bm{k})}D_{zz}^{+-}(\bm{k}) 
 \ ,
\end{eqnarray*}
\begin{eqnarray*} 
 \chi^{(0)}_{0z0z} &=& \frac{1}{3V} \! \sum_{\bm{k},\alpha}f^{(3)}[E_{\alpha}(\bm{k})]D_{zz}^{\alpha\alpha}
 (\bm{k})-\frac{8}{V} \! \sum_{\bm{k}}\frac{f[E_+(\bm{k})]-f[E_-(\bm{k})]}{[E_+(\bm{k})-E_-(\bm{k})]^3}
 D_{zz}^{+-}(\bm{k}) \\
 & & +\frac{4}{V} \! \sum_{\bm{k}}\frac{f^{\prime}[E_+(\bm{k})]+f^{\prime}[E_-(\bm{k})]}
 {[E_+(\bm{k})-E_-(\bm{k})]^2}D_{zz}^{+-}(\bm{k}) \ ,
\end{eqnarray*}
and
	\begin{eqnarray*} 
		\chi^{(0)}_{zzzz} &=& \frac{1}{3V} \! \sum_{\bm{k},\alpha}f^{(3)}[E_{\alpha}(\bm{k})]|D_{zz}^{\alpha\alpha}
		(\bm{k})|^2+\frac{4}{V} \! \sum_{\bm{k}}\frac{f^{\prime\prime}[E_+(\bm{k})]D_{zz}^{++}(\bm{k})-(+\rightarrow -)}
		{E_+(\bm{k})-E_-(\bm{k})}D_{zz}^{+-}(\bm{k}) \\
		& & +\frac{8}{V} \! \sum_{\bm{k}}\frac{f[E_+(\bm{k})]-f[E_-(\bm{k})]}{[E_+(\bm{k})-E_-(\bm{k})]^3}
		D_{zz}^{+-}(\bm{k})[D_{zz}^{++}(\bm{k})+D_{zz}^{--}(\bm{k})-D_{zz}^{+-}(\bm{k})-2A_{++}(\bm{k})A_{--}(\bm{k})] 
		\\
		& & +\frac{4}{V} \! \sum_{\bm{k}}\frac{f^{\prime}[E_+(\bm{k})]}{[E_+(\bm{k})-E_-(\bm{k})]^2}D_{zz}^{+-}(\bm{k})
		[D_{zz}^{+-}(\bm{k})+2A_{++}(\bm{k})A_{--}(\bm{k})-2D_{zz}^{++}(\bm{k})]+(+\rightarrow -) \ .
	\end{eqnarray*}
\end{widetext}
At $T=0$, these expressions reduce to Eqs. (\ref{amgl53}) -- (\ref{amgl56}).

\section{\texorpdfstring{Orientations of the order parameters in the coexistence phase for $i$-wave altermagnetism}{Orientations of the order parameters in the coexistence phase for i-wave altermagnetism}}
\label{GLsoc1}

Now we determine the orientations of the order parameters in the coexistence region for $i$-wave altermagnetism. 
Let $\bm{\Phi}_{\mu}=|\bm{\Phi}_{\mu}|\bm{n}_{\mu}$ with $\mu=0,z$. The directions of $\bm{n}_0$ and $\bm{n}_z$ 
are determined by the anisotropic quartic terms. The corresponding energy is of the form
\begin{eqnarray*}
 E_{\text{an}}=\frac{\alpha}{4}\sum_an_{0a}^4+\frac{\beta}{4}\sum_an_{za}^4
 +\frac{\gamma}{2}\sum_an_{0a}^2n_{za}^2 \ ,
\end{eqnarray*}
where $\alpha=v_1u^2$, $\beta=v_2v^2$, and $\gamma=wuv$ with $u=\Phi_0^2$ and $v=\Phi_z^2$. For $g_2<0$, with 
the anisotropic quartic terms as perturbations, the ground-state configurations still have $\bm{n}_z=\pm\bm{n}_0$. 
In this case, $E_{\text{an}}$ becomes
\begin{eqnarray*}
 E_{\text{an}}=\frac{v_1u^2+v_2v^2+2wuv}{4}\sum_an_{0a}^4 \ .
\end{eqnarray*}
Hence, $\bm{n}_0$ points in the direction $[1,1,1]$ or symmetry equivalents under $O_h$ when the function 
$A\equiv v_1u^2+v_2v^2+2wuv$ is positive; otherwise, it points in the direction $[1,0,0]$ or symmetry 
equivalents under $O_h$. That is, the allowed directions of $\bm{n}_0$ are either $[1,1,1]$ or $[1,0,0]$.

\begin{figure}
	\begin{center}
		\includegraphics[width=0.9\columnwidth]{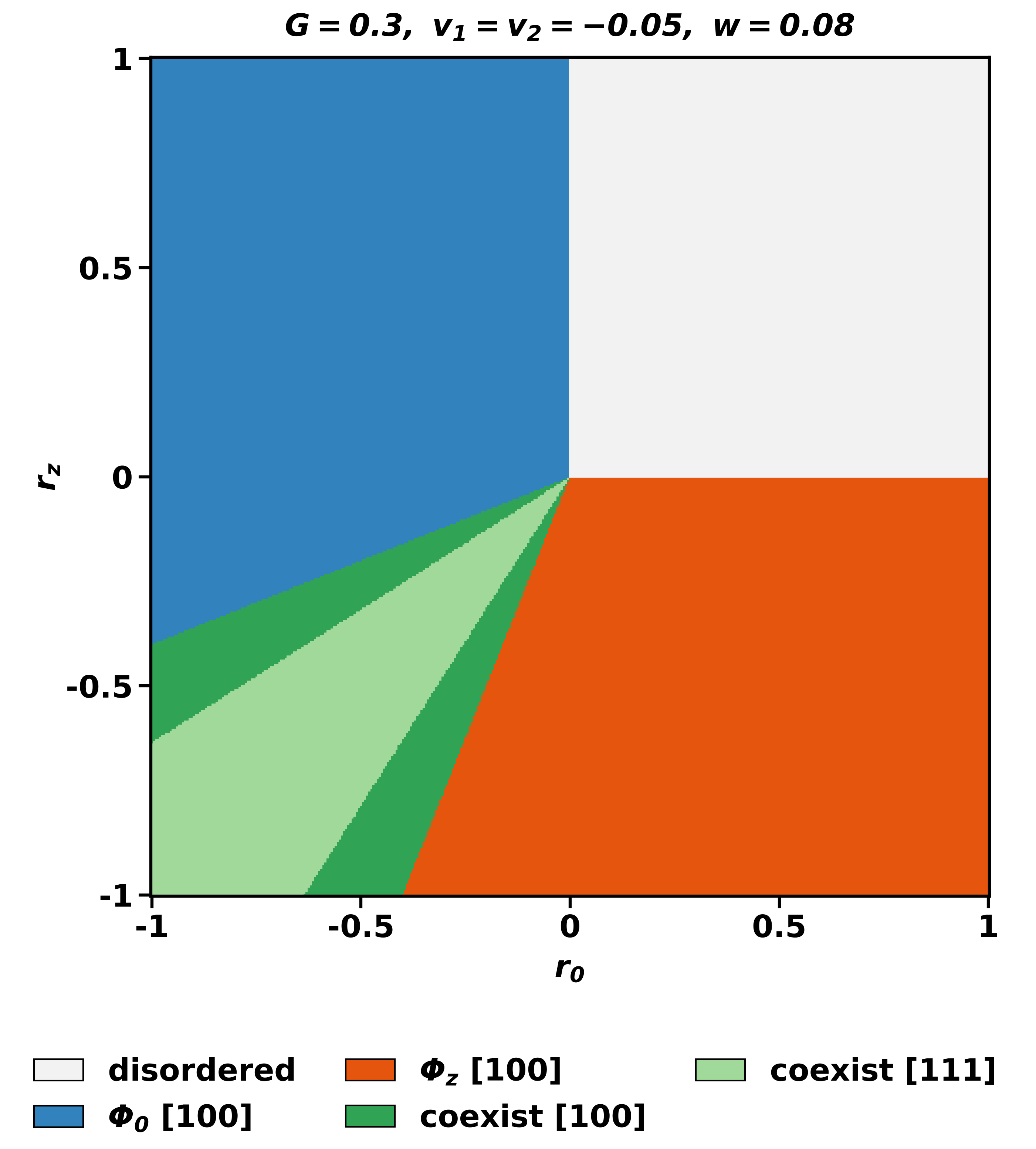}
		\caption{The phase diagram at $g_2<0$ with $b_1=1=b_2$, $v_1=-0.05=v_2$, $G=0.3$, and $w=0.08$, when both 
			orientations of $\bm{\Phi}_0$ are allowed in the coexistence region.} 
		\label{amglf15}
	\end{center}
\end{figure}

There may be a phase transition between the coexistence state with $\bm{n}_0\parallel[1,1,1]$ and the one with 
$\bm{n}_0\parallel[1,0,0]$. To evaluate this possibility, we note that the GL function can be written as
\begin{eqnarray*}
 L=\frac{r_0}{2}u+\frac{r_z}{2}v+\frac{\tilde{b}^{(s)}_1}{4}u^2+\frac{\tilde{b}^{(s)}_2}{4}v^2
 +\frac{G_s}{2}uv \ ,
\end{eqnarray*}
where $\tilde{b}^{(s)}_i=b_i+v_is$ with $i=1,2$, $G_s=g_1+g_2+ws$, and $s=\sum_an_{0a}^4$. Note that $s=1/3$ 
and $1$ when $\bm{n}_0\parallel[1,1,1]$ and $\bm{n}_0\parallel[1,0,0]$, respectively. Hence, the free energy 
density for the coexistence phase is of the form
\begin{eqnarray*}
 f_s=-\frac{\tilde{b}^{(s)}_2r_0^2+\tilde{b}^{(s)}_1r_z^2-2G_sr_0r_z}{4\Delta_s} \ ,
\end{eqnarray*}
where $\Delta_s=\tilde{b}^{(s)}_1\tilde{b}^{(s)}_2-G_s^2$. The boundary between the coexistence phases for 
$s=1$ and $s=1/3$ is given by $f_1=f_{1/3}$, leading to
\begin{eqnarray*}
 & & \! \! \Delta_{1/3} \! \left[\tilde{b}^{(1)}_1t^2-2G_1t+\tilde{b}^{(1)}_2\right] \\
 & & \! \! =\Delta_1 \! \left[\tilde{b}^{(1/3)}_1t^2-2G_{1/3}t+\tilde{b}^{(1/3)}_2\right] ,
\end{eqnarray*}
where $t=r_z/r_0$. This is a quadratic equation for $t$. Hence, if the two phases are allowed, then there 
can be at most two phase boundaries between them, and the phase boundaries must be straight lines through the 
origin $(r_0,r_z)=0$, as illustrated in Fig. \ref{amglf15}.

For $g_2>0$, the ground-state configurations still have $\bm{n}_0\cdot\bm{n}_z=0$ with the correction of 
$O(|v_i|,|w|)$. The coexistence region may split into different phases, depending on the values of $\alpha$, 
$\beta$ and $\gamma$. Let us discuss them in the following. 

The first type is the high-symmetry states, i.e., the states in which $\bm{n}_0$ and $\bm{n}_z$ point in the 
high-symmetry directions. Consider the following representative high-symmetry directions $A=[1,0,0]$ and 
$D=[1,1,0]$. The results are shown in Table \ref{amglt1}. The phase boundaries can be obtained by comparing 
the energies of the various states, leading to
\begin{eqnarray*}
 \text{AA/AD}:~\beta=0 \ , & & \text{AA/DA}:~\alpha=0 \ , \\
 \text{AD/DA}:~\beta=\alpha \ , & & \text{AA/DD}:~\gamma=\frac{\alpha+\beta}{2} \ .
\end{eqnarray*}

\begin{table}
	\begin{center}
		\begin{tabular}{ccc} \hline \hline
			States & orientations & $E_{\text{an}}$ \\ \hline
			AA & $\bm{n}_0=(0,0,1)$ $\bm{n}_z=(1,0,0)$ & $\frac{\alpha+\beta}{4}$ \\
			AD & $\bm{n}_0=(0,0,1)$ $\bm{n}_z=\frac{1}{\sqrt{2}}(1,1,0)$ & $\frac{2\alpha+\beta}{8}$ \\
			DA & $\bm{n}_0=\frac{1}{\sqrt{2}}(1,1,0)$ $\bm{n}_z=(0,0,1)$ & $\frac{\alpha+2\beta}{8}$ \\
			DD & $\bm{n}_0=\frac{1}{\sqrt{2}}(1,1,0)$ $\bm{n}_z=\frac{1}{\sqrt{2}}(1,-1,0)$ & $\frac{\alpha+\beta+2\gamma}{8}$ \\
			\hline
		\end{tabular}
		\caption{The possible high-symmetry orientations of $\bm{n}_0$ and $\bm{n}_z$ and the corresponding values of 
			$E_{\text{an}}$. In the first column, the first and second letters correspond to $\bm{n}_0$ and $\bm{n}_z$, 
			respectively.}
		\label{amglt1}
	\end{center}
\end{table}

The second type is the canted states, i.e., the states in which $\bm{n}_0$ and $\bm{n}_z$ do not point in the 
high-symmetry directions. There are mainly three such states: 

(a) Canted state I: Let $\bm{e}_1=\frac{1}{\sqrt{2}}(1,0,-1)$ and $\bm{e}_2=(0,1,0)$. Then, $\bm{n}_0$ and 
$\bm{n}_z$ are given by
\begin{eqnarray*}
	\bm{n}_0=\cos{\phi}\bm{e}_1+\sin{\phi}\bm{e}_2 \ , & & \bm{n}_z=-\sin{\phi}\bm{e}_1+\cos{\phi}\bm{e}_2 \ ,
\end{eqnarray*}
so that $\bm{n}_0\times\bm{n}_z=\frac{1}{\sqrt{2}}(1,0,1)$. Note that this state reduces to the DA state when 
$\phi=0,\pi$ and the AD state when $\phi=\pi/2$. That is, this state is an interpolation between the DA and AD 
states. The energy of this type of states is 
\begin{eqnarray*}
	E_I=\frac{3}{32}(\alpha+\beta+2\gamma)+\frac{\beta-\alpha}{16}t+\frac{3}{32}(\alpha+\beta-2\gamma)t^2 \ ,
\end{eqnarray*}
where $t=\cos{(2\phi)}$. When $\alpha+\beta>2\gamma$, $E_I$ has a minimum at $t=t_*$ where
\begin{eqnarray*}
	t_*=\frac{\alpha-\beta}{3(\alpha+\beta-2\gamma)} \ ,
\end{eqnarray*}
and the minimum value of $E_I$ is
\begin{eqnarray*}
	E_I^*=\frac{3}{32}(\alpha+\beta+2\gamma)-\frac{(\alpha-\beta)^2}{96(\alpha+\beta-2\gamma)} \ .
\end{eqnarray*}
If we require $|t_*|<1$, then $\gamma<\text{min}[(2\alpha+\beta)/3,(\alpha+2\beta)/3]$. This is the canted 
state I.

\begin{figure}
\begin{center}
\includegraphics[width=0.99\columnwidth]{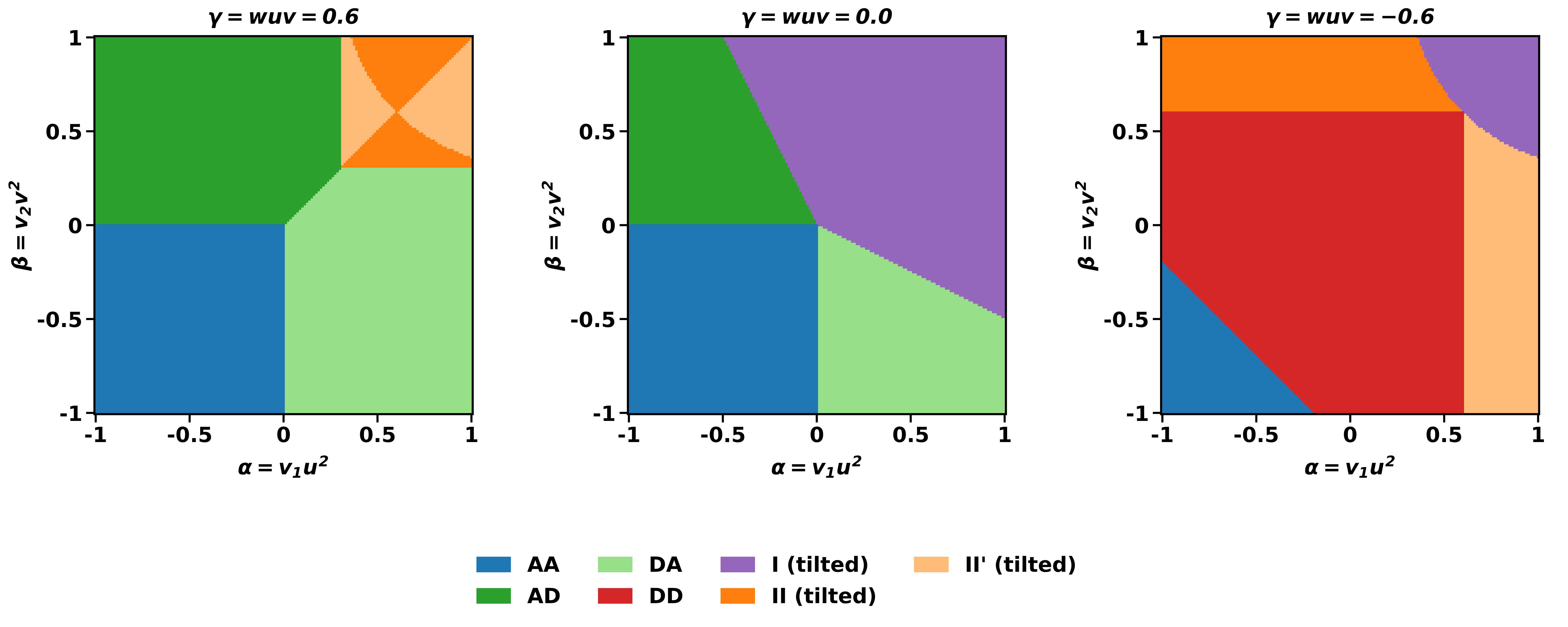}
\caption{The phase diagram in the coexistence region at $g_2>0$ with three different values of $\gamma$. When  
$\gamma>0$ (left diagram), the actual ground state in the crossing region of canted state II and II$^{\prime}$ 
is a canted state with less symmetry than these states, which is not considered here.} 
\label{amglf14}
\end{center}
\end{figure}

(b) Canted states II and II$^{\prime}$: Let us choose
\begin{eqnarray*}
	\bm{n}_0=\frac{1}{\sqrt{2}}(1,1,0) \ , & & \bm{n}_z=\frac{1}{\sqrt{2}}(\cos{\phi},-\cos{\phi},\sqrt{2}\sin{\phi}) 
	\ .
\end{eqnarray*} 
This state reduces to the DD state when $\phi=0,\pi$ and the DA state when $\phi=\pi/2$. That is, this state 
is an interpolation between the DD and DA states. The energy of this type of states is 
\begin{eqnarray*}
	E_{II}=\frac{\alpha}{8}+\frac{\beta}{4}+\frac{\gamma-2\beta}{4}\eta+\frac{3\beta}{8}\eta^2 \ ,
\end{eqnarray*}
where $\eta=\cos^2{\phi}$. When $\beta>0$, $E_{II}$ has a minimum at $\eta=\eta_*$ where
\begin{eqnarray*}
	\eta_*=\frac{2\beta-\gamma}{3\beta} \ ,
\end{eqnarray*}
and the minimum value of $E_{II}$ is
\begin{eqnarray*}
	E_{II}^*=\frac{\alpha}{8}+\frac{\beta}{4}-\frac{(\gamma-2\beta)^2}{24\beta} \ .
\end{eqnarray*}
If we require that $0<\eta_*<1$, then $-\beta<\gamma<2\beta$. This is the canted state II. Canted state II$^{\prime}$ 
is obtained by the interchange $\bm{n}_0\leftrightarrow\bm{n}_z$ and $\alpha\leftrightarrow\beta$.

Figure \ref{amglf14} plots the phase diagram in the coexistence region with three different values of $\gamma$.
It is obtained by comparing the energies of the previous states. The above-mentioned states account for nearly 
all phases in the coexistence region, except near the crossing region of canted state II and II$^{\prime}$ at
$\gamma>0$.

\section{\texorpdfstring{Details of the GL analysis for $g$-wave altermagnetism}{Details of the GL analysis for g-wave altermagnetism}}
\subsection{\texorpdfstring{Phases away from the line $r_z=r_0$}{Phases away from the line r\_z=r\_0}}
\label{GLsoc}

Here we present the GL analysis for the $g$-wave case with $\Delta r<0<g_2$. In this case, there are two 
configurations exhibiting the coexistence of the FM and AM orders: (I) $\bm{\Phi}_0=\bm{\Phi}_{0\perp}$, 
$\bm{\Phi}_z=\Phi_{z3}\hat{\bm{z}}$ and (II) $\bm{\Phi}_0=\Phi_{03}\hat{\bm{z}}$, $\bm{\Phi}_z=\bm{\Phi}_{z\perp}$.

For case I, Eqs. (\ref{amgl3}) -- (\ref{amgl33}) reduce to
\begin{eqnarray*}
	0 &=& r_0+b|\bm{\Phi}_{0\perp}|^2+g_1|\Phi_{z3}|^2 \ , \\
	0 &=& (r_z+\Delta r)+b|\Phi_{z3}|^2+g_1|\bm{\Phi}_{0\perp}|^2 \ .
\end{eqnarray*}
For $g_1\neq b$, this set of linear equations has a unique solution given by
\begin{eqnarray*}
	|\bm{\Phi}_{0\perp}|^2 &=& \frac{g_1(r_z+\Delta r)-br_0}{b^2-g_1^2} \ , \\
	|\Phi_{z3}|^2 &=& \frac{g_1r_0-b(r_z+\Delta r)}{b^2-g_1^2} \ .
\end{eqnarray*}
The corresponding free energy density is
\begin{eqnarray*}
	f_{cI}=-\frac{br_0^2+b(r_z+\Delta r)^2-2g_1r_0(r_z+\Delta r)}{4(b^2-g_1^2)} \ ,
\end{eqnarray*}
which can be obtained from $f_c$ with $r_z$ replaced by $r_z+\Delta r$. Similarly, when $g_1\neq b$, the 
solution for case II is
\begin{eqnarray*}
	|\Phi_{03}|^2 &=& \frac{g_1r_z-b(r_0+\Delta r)}{b^2-g_1^2} \ , \\
	|\bm{\Phi}_{z\perp}|^2 &=& \frac{g_1(r_0+\Delta r)-br_z}{b^2-g_1^2} \ .
\end{eqnarray*}
The corresponding free energy density is
\begin{eqnarray*}
	f_{cII}=-\frac{b(r_0+\Delta r)^2+br_z^2-2g_1r_z(r_0+\Delta r)}{4(b^2-g_1^2)} \ .
\end{eqnarray*}

Now for $g_2>0$, there are four ordered states: FM$_z$, AM$_z$, CI and CII. To determine which one has the 
lower free energy in the region in which at least one of $r_0+\Delta r$ and $r_z+\Delta r$ is negative, we 
have to calculate the differences in their free energy densities. First of all, we have
\begin{eqnarray*}
	f_{\text{AM}_z}-f_{\text{FM}_z}=\frac{(r_0+\Delta r)^2}{4b}-\frac{(r_z+\Delta r)^2}{4b} \ .
\end{eqnarray*}
Hence, the FM$_z$ state has a lower free energy when $r_z>r_0$, while for $r_z<r_0$, it is the AM$_z$ state 
which has a lower free energy.

For $g_1\neq b$, both the CI and CII states are allowed. Hence, it suffices to consider the FM$_z$, CI and 
CII states in the region with $r_0<-\Delta r,r_z$, whereas in the region with $r_z<-\Delta r,r_0$, we need to 
consider the AM$_z$, CI and CII states. We first calculate the difference in the free energy densities of the 
CI and CII states, which is given by
\begin{eqnarray*}
	f_{cI}-f_{cII}=\frac{\Delta r(b+g_1)(r_0-r_z)}{2(b^2-g_1^2)} \ .
\end{eqnarray*}
Since $\Delta r<0<b+g_1$, we conclude that 
\begin{eqnarray*}
	r_z>r_0:~f_{cI}>f_{cII} \ , & & r_z<r_0:~f_{cI}<f_{cII} \ ,
\end{eqnarray*}
when $-b<g_1<b$ and
\begin{eqnarray*}
	r_z>r_0:~f_{cI}<f_{cII} \ , & & r_z<r_0:~f_{cI}>f_{cII} \ ,
\end{eqnarray*}
when $g_1>b$. Let us consider the cases with $g_1>b$ and $-b<g_1<b$ separately.

(a) $g_1>b$: Since in this case, $f_{cI}$ is allowed only in the region with $r_0,r_z+\Delta r<0$ and $f_{cII}$ 
is allowed only in the region with $r_0+\Delta r,r_z<0$, it suffices to consider the competition between the 
FM$_z$ and CI states when $r_0,r_z+\Delta r<0$ and the competition between the AM$_z$ and CII states when 
$r_0+\Delta r,r_z<0$.

We find 
\begin{eqnarray*}
	f_{\text{FM}_z}-f_{cI} &=& \frac{[b(r_z+\Delta r)-g_1r_0]^2}{4b(b^2-g_1^2)} \\
	& & -\frac{\Delta r(2r_0+\Delta r)}{4b} \ ,
\end{eqnarray*}
and
\begin{eqnarray*}
	f_{\text{AM}_z}-f_{cII} &=& \frac{[b(r_0+\Delta r)-g_1r_z]^2}{4b(b^2-g_1^2)} \\
	& & -\frac{\Delta r(2r_z+\Delta r)}{4b} \ .
\end{eqnarray*}
It is clear that $f_{\text{FM}_z}<f_{cI}$ when $r_0,r_z+\Delta r<0$ and $f_{\text{AM}_z}<f_{cII}$ when 
$r_0+\Delta r,r_z<0$. Thus, we conclude that for $g_1>b$, the ground state is the FM$_z$ state when $r_0<-\Delta r,r_z$, 
and it becomes the AM$_z$ state when $r_z<r_0,-\Delta r$. The phase boundary $r_z=r_0$ with $r_0<-\Delta r$ 
corresponds to a first-order transition line.

(b) $-b<g_1<b$: For $r_z>r_0$, we need to consider the competition between the FM$_z$ and CII states. Since
\begin{eqnarray*}
 f_{\text{FM}_z}-f_{cII}=\frac{[g_1(r_0+\Delta r)-br_z]^2}{4b(b^2-g_1^2)} \ ,
\end{eqnarray*}
we have $f_{\text{FM}_z}>f_{cII}$. Thus, as long as the CII state is allowed, it is the ground state. Following 
the previous analysis, this corresponds to the following regions: 
\begin{eqnarray*}
 0<g_1<b: & & \frac{b}{g_1}(r_0+\Delta r)<r_z<\frac{g_1}{b}(r_0+\Delta r) \ , \\
 g_1=0: & & r_0+\Delta r,r_z<0 \ , 
\end{eqnarray*}
and
\begin{eqnarray*}
 r_z<\frac{g_1}{b}(r_0+\Delta r) & & \text{for}~r_0+\Delta r<0 \ , \\
 r_z<\frac{b}{g_1}(r_0+\Delta r) & & \text{for}~r_0+\Delta r>0 \ ,
\end{eqnarray*}
where $-b<g_1<0$. The boundary between the FM$_z$ and CII phases is determined as follows. In the FM$_z$ phase, 
the quadratic part of the GL function for $\bm{\Phi}_{z\perp}$ is
\begin{eqnarray*}
 \frac{1}{2} \! \left(r_z+g_1\Phi_{03}^2\right) \! \bm{\Phi}_{z\perp}^2 \ .
\end{eqnarray*}
Hence, the phase boundary is given by
\begin{eqnarray*}
 r_z=-g_1\Phi_{03}^2=\frac{g_1}{b}(r_0+\Delta r) \ .
\end{eqnarray*}

For $r_z<r_0$, we need to consider the competition between the AM$_z$ and CI states. Since
\begin{eqnarray*}
 f_{\text{AM}_z}-f_{cI}=\frac{[g_1(r_z+\Delta r)-br_0]^2}{4b(b^2-g_1^2)} \ ,
\end{eqnarray*}
we have $f_{\text{AM}_z}>f_{cI}$. Thus, as long as the CI state is allowed, it is the ground state. Following 
the previous analysis, this corresponds to the following regions: 
\begin{eqnarray*}
 0<g_1<b: & & \frac{b}{g_1}r_0<r_z+\Delta r<\frac{g_1}{b}r_0 \ , \\
 g_1=0: & & r_0,r_z+\Delta r<0 \ , 
\end{eqnarray*}
and
\begin{eqnarray*}
 r_z+\Delta r<\frac{g_1}{b}r_0 & & \text{for}~r_0<0 \ , \\
 r_z+\Delta r<\frac{b}{g_1}r_0 & & \text{for}~r_0>0 \ ,
\end{eqnarray*}
where $-b<g_1<0$. The boundary between the AM$_z$ and CII phases is determined as follows. In the AM$_z$ phase, 
the quadratic part of the GL function for $\bm{\Phi}_{0\perp}$ is
\begin{eqnarray*}
 \frac{1}{2} \! \left(r_0+g_1\Phi_{z3}^2\right) \! \bm{\Phi}_{0\perp}^2 \ .
\end{eqnarray*}
Hence, the phase boundary is given by
\begin{eqnarray*}
 r_0=-g_1\Phi_{z3}^2=\frac{g_1}{b}(r_z+\Delta r) \ .
\end{eqnarray*}

Collecting the above results, we obtain the phase diagram with $\Delta r<0<g_2$ as shown in Fig. \ref{amglf12}.

\subsection{\texorpdfstring{Phases near the line $r_z=r_0$}{Phases near the line r\_z=r\_0}}
\label{GLsoc2}

Now we consider the additional coexistence phases near the line $r_z=r_0$ due to the competition between the 
$\Delta r$ and $g_2$ terms. The terms in the GL function $L$ which depend on the angles $\alpha$ and $\beta$ 
are
\begin{eqnarray*}
 L_{\text{ang}} \! \! &=& \! \! -\frac{K}{2}(u\cos^2{\alpha}+v\cos^2{\beta})+\frac{g_2}{2}uv\cos^2{(\alpha\mp\beta)} 
 \\
 \! \! &=& \! \! L_0+\frac{1}{4}E \ ,
\end{eqnarray*}
where $K=|\Delta r|$, $L_0=-\frac{K}{4}(u+v)+\frac{g_2}{4}uv$,
\begin{eqnarray*}
 E=-Ku\cos{A}-Kv\cos{B}+J\cos{(A\mp B)} \ ,
\end{eqnarray*}
$A=2\alpha$, $B=2\beta$, and $J=g_2uv$. The upper and lower signs correspond to $\phi_z=0$ and $\pi$, respectively. 
The $Ku$ and $Kv$ terms favor $A,B=0$ or $\pi$, while the $J$ term favors $A\mp B=\pi$. Hence, we first consider 
the four critical points: 
\begin{itemize}
 \item $(A,B)=(0,0)$: This is the state with $\bm{\Phi}_0=\Phi_0\hat{\bm{z}}$, $\bm{\Phi}_z=\Phi_z\hat{\bm{z}}$,
	   and ``energy" $E=-Ku-Kv+J$, which corresponds to the coexistence of the FM$_z$ and AM$_z$ states.
 \item $(A,B)=(0,\pi)$: This is the state with $\bm{\Phi}_0=\Phi_0\hat{\bm{z}}$, $\bm{\Phi}_z=\bm{\Phi}_{z\perp}$,
	   and ``energy" $E=-Ku+Kv-J$, which corresponds to the CII state. 
 \item $(A,B)=(\pi,0)$: This is the state with $\bm{\Phi}_0=\bm{\Phi}_{0\perp}$, $\bm{\Phi}_z=\Phi_z\hat{\bm{z}}$,
	   and ``energy" $E=Ku-Kv-J$, which corresponds to the CI state.
 \item $(A,B)=(\pi,\pi)$: This is the state with $\bm{\Phi}_0=\bm{\Phi}_{0\perp}$, $\bm{\Phi}_z=\bm{\Phi}_{z\perp}$,
	   and ``energy" $E=Ku+Kv+J$.
\end{itemize}
It is clear that the last state has the largest energy among the four considered states and we will not consider 
it in the following.

We still have to examine the stability of the remaining three states. Since
\begin{eqnarray*}
 \frac{\partial^2E}{\partial A^2} &=& Ku\cos{A}-J\cos{(A\mp B)} \ , \\
 \frac{\partial^2E}{\partial B^2} &=& Kv\cos{B}-J\cos{(A\mp B)} \ , \\
 \frac{\partial^2E}{\partial A\partial B} &=& \pm J\cos{(A\mp B)} \ ,
\end{eqnarray*}
the Hessians for the remaining three states are
\begin{eqnarray*}
	(0,0): & & \begin{pmatrix}
		Ku-J & J \\
		J & Kv-J
	\end{pmatrix} , \\
	(0,\pi): & & \begin{pmatrix}
		Ku+J & -J \\
		-J & -Kv+J
	\end{pmatrix} , \\
	(\pi,0): & & \begin{pmatrix}
		-Ku+J & -J \\
		-J & Kv+J
	\end{pmatrix} .
\end{eqnarray*}
The point $(0,0)$ is a local minimum of $E$ if and only if
\begin{eqnarray*}
	K(u+v)>2J \ , & & Kuv>J(u+v) \ ,
\end{eqnarray*}
or
\begin{eqnarray*}
	\frac{2g_2uv}{K}<u+v<\frac{K}{g_2} \ .
\end{eqnarray*}
The point $(0,\pi)$ is a local minimum of $E$ if and only if
\begin{eqnarray*}
	K(u-v)+2J>0 \ , & & J(u-v)>Kuv \ ,
\end{eqnarray*}
or 
\begin{eqnarray*}
	u-v>\frac{K}{g_2} \ .
\end{eqnarray*}
The point $(\pi,0)$ is a local minimum of $E$ if and only if
\begin{eqnarray*}
	K(v-u)+2J>0 \ , & & J(v-u)>Kuv \ ,
\end{eqnarray*}
or 
\begin{eqnarray*}
	v-u>\frac{K}{g_2} \ .
\end{eqnarray*}
Hence, in the region with $|u-v|<K/g_2<u+v$, the ground state must be the canted state, which also exhibits 
the coexistence of the FM and AM orders and will be denoted by the CIII state. This region is centered at the 
line $u=v$. Since $u=v$ can occur only when $r_z=r_0$, the CIII state is allowed in a region centered at the 
line $r_z=r_0$ and of width $O(|\Delta r|)$.

When $u=v$, the critical points of $E$ satisfy the equations
\begin{eqnarray*}
 Ku\sin{A}-J\sin{(A\mp B)} &=& 0 \ , \\
 Ku\sin{B}\pm J\sin{(A\mp B)} &=& 0 \ ,
\end{eqnarray*}
which lead to $\sin{B}=-\sin{A}$ and $\sin{B}=\sin{A}$ for $\phi_z=0$ and $\pi$, respectively. For $\phi_z=0$, 
the solutions are $B=2\pi-A$ and $A\pm\pi$, and the solutions become $B=A$ and $B=\pi-A$ for $\phi_z=\pi$.

We first consider $\phi_z=0$. For $B=2\pi-A$, the above two equations give Eq. (\ref{amgle1}) (provided that 
$\sin{A}\neq 0$). This is the CIII state. For $B=A\pm\pi$, the above two equations give $\sin{A}=0$, leading 
to $(A,B)=(0,\pi)$ and $(\pi,0)$. The former leads to $\alpha=0$ and $\beta=\pi/2$, which is the 
CII state. On the other hand, the latter results in $\alpha=\pi/2$ and $\beta=0$, which is the CI state. Next, 
we turn to the case with $\phi_z=\pi$. For $B=A$, we also obtain Eq. (\ref{amgle1}) (provided that $\sin{A}\neq 0$). 
For $B=\pi-A$, we find $\sin{A}=0$ which results in the CI and CII states.

Based on the above analysis, the CIII state is characterized by Eq. (\ref{amgle16}). To determine the region 
in which the CIII state is allowed, we first examine the complete stability conditions for the CIII phase. To 
do so, we write the GL function on the line $r_z=r=r_0$ as
\begin{eqnarray*}
 L &=& \frac{1}{2}(r-K\cos^2{\alpha})u+\frac{1}{2}(r-K\cos^2{\beta})v \\
 & & +\frac{b}{4}(u^2+v^2)+\frac{1}{2}[g_1+g_2\cos^2{(\alpha-\beta)}]uv \ .
\end{eqnarray*}
Let $\delta u$, $\delta v$, $\delta\alpha$, and $\delta\beta$ be the deviations of $u$, $v$, $\alpha$, and 
$\beta$ from the CIII state. In the space of $(\delta u,\delta v,\delta\alpha,\delta\beta)^t$, the Hessian for 
the CIII state is of the form
\begin{eqnarray*}
	\mathcal{H}=\frac{1}{2} \! \begin{bmatrix}
		b & g_1+g_2s^2 & 0 & K\sin{A} \\
		g_1+g_2s^2 & b & -K\sin{A} & 0 \\
		0 & -K\sin{A} & 2g_2u^2 & 2g_2u^2x \\
		K\sin{A} & 0 & 2g_2u^2x & 2g_2u^2
	\end{bmatrix} ,
\end{eqnarray*}
where $s=\cos{A}$ and $x=\cos{(2A)}=2s^2-1$ with $A$ and $u$ given by Eqs. (\ref{amgle1}) and (\ref{amgle11}), 
respectively. The stability of the CIII state requires that $\mathcal{H}$ is positive definite. This leads to
Eq. (\ref{amgle15}).

Next, we compute the value of $u$ on the line $r_z=r=r_0$. It is determined by the equation
\begin{eqnarray*}
	(b+g_1+g_2\cos^2{A})u=\frac{K}{2}-r+\frac{K}{2}\cos{A} \ .
\end{eqnarray*}
Substituting the value of $\cos{A}$ given by Eq. (\ref{amgle1}), we find
\begin{equation}
	u=\frac{K/2-r}{b+g_1} \ . \label{amgle11}
\end{equation}
Since $u>0,b+g_1>0$, the CIII state is allowed only when $r<K/2$. On the other hand, $\cos{A}\leq 1$ requires 
that 
\begin{eqnarray*}
	u\geq\frac{K}{2g_2} \ .
\end{eqnarray*}
Substituting Eq. (\ref{amgle11}) into the above equation gives
\begin{equation}
	r\leq r_c\equiv\frac{K}{2} \! \left(1-\frac{b+g_1}{g_2}\right) . \label{amgle12}
\end{equation}
Since $r_c<K/2$, the CIII state on the line $r_z=r=r_0$ is allowed only when $r<r_c$. This implies that when 
Eq. (\ref{amgle15}) is satisfied, the ground state becomes the CIII phase near the half-line $r_z=r_0$ with 
$r_0<r_c$.

The previous analysis also suggests that when $|g_1|<b$ and $g_2>0$, there is another phase which can exist 
around the line $r_z=r_0$ -- the phase with the coexistence of the FM$_z$ and AM$_z$ states, which will be 
denoted by $C_{\parallel}$. Let us examine the region in which this phase is allowed on the line $r_z=r_0$.

First of all, we have to examine the stability condition for this case. With the requirement of $\alpha=0=\beta$, 
the GL function becomes
\begin{eqnarray*}
	L_{\parallel} &=& \frac{r_0+\Delta r}{2}u+\frac{r_z+\Delta r}{2}v+\frac{b}{4}(u^2+v^2) \\
	& & +\frac{g_1+g_2}{2}uv \ .
\end{eqnarray*}
The Hessian for this state is then 
\begin{eqnarray*}
	\frac{1}{2}\begin{pmatrix}
		b & g_1+g_2 \\
		g_1+g_2 & b
	\end{pmatrix} .
\end{eqnarray*}
Hence, this state is a local minimum only when $|g_1+g_2|<b$. Next, on the line $r_z=r=r_0$, the value of $u$ 
is given by $u=(K-r)/(b+g_1+g_2)$. Since $u,b+g_1+g_2>0$, this phase is allowed when $r<K$. Moreover, this 
state is a minimum of $L$ only when $u<K/(2g_2)$. This results in $r>r_c$. Based on this analysis, the parameter 
regime in which the ground state on the line $r_z=r_0$ is the C$_{\parallel}$ phase is given by Eq. (\ref{amgle13}).



\begin{thebibliography}{99}
\bibitem{foot2} For $g_1=\sqrt{b_1b_2}$, Eqs. (\ref{amgl14}) and (\ref{amgl15}) can have solutions when 
$r_0/\sqrt{b_1}=r_z/\sqrt{b_2}$ and $r_0<0$. The solutions are given by $x+y=-r_0/\sqrt{b_1}$ and $x,y\geq 0$ 
where $x=\sqrt{b_1}\bm{\Phi}_0^2$ and $y=\sqrt{b_2}\bm{\Phi}_z^2$. These solutions form a continuum of 
degenerate minima of $L$, and the two ends of this continuum are the FM and AM states. We do not consider such 
a special case.
\bibitem{foot1} When $|\Delta r|$ is large enough, say $|\Delta r/r_0|=O(1)$, the states with 
$\bm{\Phi}_0\cdot\bm{\Phi}_z\neq 0$ may be favored energetically. Under the assumption of weak SOC, both
$|\Delta r/r_0|$ and $|\Delta r/r_z|$ are small, and thus we do not consider this possibility.
\end{thebibliography}
\end{document}